\documentclass[font=modern,mono=courier]{linkup}
\usepackage{xspace}
\usepackage[T1]{fontenc}
\usepackage{XCharter}
\usepackage[xcharter,vvarbb]{newtxmath}
\usepackage[scaled=0.92]{helvet}
\usepackage{enumitem}
\usepackage{booktabs}
\usepackage{adjustbox}
\usepackage{amsmath,amsfonts}
\usepackage[noend]{algorithmic}
\usepackage[ruled]{algorithm2e}
\usepackage{array}
\usepackage{textcomp}
\usepackage{xcolor}
\usepackage{microtype} % for letter-spacing
\definecolor{alertorange}{HTML}{7FBD9C}
\usepackage{nicematrix}
\usepackage{stfloats}
\usepackage{url}
\usepackage{verbatim}
\usepackage{graphicx}
\usepackage{xcolor}
\usepackage{xspace}
\usepackage[acronym]{glossaries}
\usepackage{bbm}
\usepackage{multirow}
\usepackage{tikz}
\usepackage{placeins}
\usepackage{hyperref}
\usepackage{bbm}
\usepackage{xspace}
\usepackage{amsthm}

\theoremstyle{plain} % Upright body text

\newcommand{\msmarco}{MS MARCO\xspace}

\newcommand{\nq}{NQ\xspace}
\newcommand{\beir}{BEIR\xspace}
\newcommand{\beirthirteen}{BEIR-13\xspace}
\newcommand{\hotpotqa}{HotpotQA\xspace}
\newcommand{\beirfifteen}{BEIR-15\xspace}
\newcommand{\lotte}{LoTTE\xspace}
\newcommand{\bright}{BRIGHT\xspace}
\newcommand{\brightpro}{BRIGHT-Pro\xspace}
\newcommand{\cure}{CURE\xspace}
\newcommand{\cureen}{CURE-en\xspace}
\newcommand{\chemteb}{ChemTEB\xspace}
\newcommand{\aila}{AILA\xspace}
\newcommand{\legalpincite}{LegalPinCite\xspace}
\newcommand{\legalpincitepar}{LegalPinCite-par\xspace}
\newcommand{\stackexchange}{StackExchange\xspace}
\newcommand{\freshstack}{FreshStack\xspace}
\newcommand{\finqa}{FinQA\xspace}
\newcommand{\convfinqa}{ConvFinQA\xspace}
\newcommand{\tatdqa}{TAT-DQA\xspace}
\newcommand{\financebench}{FinanceBench\xspace}
\newcommand{\ttragbench}{T2-RAGBench\xspace}
\newcommand{\miracl}{MIRACL\xspace}
\newcommand{\miraclen}{MIRACL-en\xspace}
\newcommand{\mldr}{MLDR\xspace}
\newcommand{\mldren}{MLDR-en\xspace}
\newcommand{\limitbench}{LIMIT\xspace}
\newcommand{\relever}{RELEVER\xspace}
\newcommand{\mteb}{MTEB\xspace}
\newcommand{\scifact}{SciFact\xspace}
\newcommand{\nfcorpus}{NFCorpus\xspace}
\newcommand{\fiqa}{FiQA\xspace}

\newcommand{\lateon}{\textsc{LateOn}\xspace}
\newcommand{\denseon}{\textsc{DenseOn}\xspace}

\newcommand{\modernbert}{\textsc{ModernBERT}\xspace}
\newcommand{\sparseup}{\textsc{SPARSEUP}\xspace}
\newcommand{\sparseupvtwo}{\textsc{SPARSEUP}-v2\xspace}

\newcommand{\ettin}{\textsc{Ettin}\xspace}

\newacronym{nns}{\textsc{Nns}}{Nearest Neighbor Search}
\newacronym{anns}{\textsc{Anns}}{Approximate Nearest Neighbor Search}
\newacronym{smips}{Sparse \textsc{Mips}}{Sparse Maximum Inner Product Search}
\newacronym{ts}{\textsc{TS}}{Threshold Sampling}
\newacronym{knn}{\textsc{$\kappa$-nn} graph}{$\kappa$-Nearest Neighbor graph}
\newacronym{sketch}{$\alpha$-MSS}{$\alpha$-Mass Subvector Sketch}
\newacronym{setsketch}{Set $\alpha$-MSS}{Set $\alpha$-Mass Subvector Sketch}
\newacronym{nir}{\textsc{Nir}}{Neural Information Retrieval}
\newacronym[plural=\textsc{Sae}s,firstplural=Sparse Autoencoders (\textsc{Sae}s)]{sae}{\textsc{Sae}}{Sparse Autoencoder}
\newacronym[plural=\textsc{Llm}s,firstplural=Large Language Models (\textsc{Llm}s)]{llm}{\textsc{Llm}}{Large Language Model}

\definecolor{colNzero}{HTML}{4477AA}  % blue
\definecolor{colNone}{HTML}{66CCEE}   % cyan
\definecolor{colNtwo}{HTML}{228833}   % green
\definecolor{colNthree}{HTML}{CCBB44} % yellow
\definecolor{colNfour}{HTML}{AA3377}  % purple
\definecolor{colNfive}{HTML}{EE6677}  % red
\newcommand{\Nzero}{\textbf{\textcolor{colNzero}{N0}}\xspace}
\newcommand{\None}{\textbf{\textcolor{colNone}{N1}}\xspace}
\newcommand{\Ntwo}{\textbf{\textcolor{colNtwo}{N2}}\xspace}
\newcommand{\Nthree}{\textbf{\textcolor{colNthree}{N3}}\xspace}
\newcommand{\Nfour}{\textbf{\textcolor{colNfour}{N4}}\xspace}
\newcommand{\Nfive}{\textbf{\textcolor{colNfive}{N5}}\xspace}
\newcommand{\racine}{\textsc{Racine}\xspace}
\newcommand{\racinexs}{\textsc{Racine-xs}\xspace}
\newcommand{\racinedense}{\textsc{Racine-dense}\xspace}        % 150M
\newcommand{\racinelate}{\textsc{Racine-late}\xspace}          % 150M
\newcommand{\racinesparse}{\textsc{Racine-sparse}\xspace}      % 150M
\newcommand{\racinelatexs}{\textsc{Racine-late-xs}\xspace}     % 17M
\newcommand{\racinesparsexs}{\textsc{Racine-sparse-xs}\xspace} % 17M
\usepackage{soul}
\usepackage{xcolor}

\definecolor{lightgreen}{HTML}{7FBD9C}
\definecolor{linkup-green-dark}{HTML}{3D6650}
\hypersetup{
  colorlinks=true,
  linkcolor=lightgreen,   % internal links (sections, figures)
  urlcolor=cyan!65!black,    % \url and \href
  citecolor=lightgreen    % citations
}
\definecolor{linkup-green}{HTML}{7FBD9C}
\newlength{\lknumwd}
\newcommand{\lknumband}[3]{%
  \settowidth{\lknumwd}{\textbf{00.0}}%
  \tikz \fill[linkup-green!25, rounded corners=3pt]
        ([xshift=-\tabcolsep-\lknumwd-3pt]#1-|\inteval{#3+1}) rectangle
        ([xshift=-\tabcolsep+3pt]\inteval{#2+1}-|\inteval{#3+1});}
\newcommand{\lkcolbest}[2]{%
  \settowidth{\lknumwd}{\textbf{00.0}}%
  \tikz \fill[linkup-green!70, rounded corners=2pt]
        ([xshift=-\tabcolsep-\lknumwd-2pt,yshift=-1pt]#1-|\inteval{#2+1}) rectangle
        ([xshift=-\tabcolsep+2pt,yshift=1pt]\inteval{#1+1}-|\inteval{#2+1});}

\newtcbox{\tok}{
  on line,
  colback=lightgreen!35!white,
  colframe=lightgreen!35!white,
  boxrule=0pt, arc=3.5pt,
  left=0.0pt, right=0.0pt, top=0pt, bottom=0pt,
  boxsep=1.0pt,
  fontupper=\ttfamily\small
}
\newcommand{\normto}{\,$\rightarrow$\,}
\newtcolorbox{takeaway}[1][Takeaway]{
  enhanced, breakable,
  colback=lightgreen!15!white,
  colframe=lightgreen!15!white,
  borderline west={2pt}{0pt}{lightgreen},
  coltitle=lightgreen!80!black,
  fonttitle=\bfseries\large,
  title=#1,
  boxrule=0pt, arc=0pt,
  left=6pt, right=4pt, top=3pt, bottom=3pt,
  fontupper=\normalsize
}

\newtcolorbox[use counter=hypothesis]{hypothesis}[2][]{
  enhanced, breakable,
  colback=white,
  colframe=lightgreen,
  boxrule=0.7pt,
  arc=2pt,
  top=10pt, bottom=8pt, left=10pt, right=10pt,
  before skip=12pt, after skip=10pt,
  attach boxed title to top left={yshift=-\tcboxedtitleheight/2, xshift=10pt},
  boxed title style={
    colback=lightgreen,
    colframe=lightgreen,
    arc=1.5pt,
    boxrule=0pt,
    left=6pt, right=6pt, top=1.5pt, bottom=1.5pt,
  },
  coltitle=white,
  fonttitle=\bfseries\footnotesize\sffamily,
  title={HYPOTHESIS~\thetcbcounter\if\relax\detokenize{#1}\relax\else\enspace---\enspace #1\fi},
  label={#2},
  fontupper=\itshape\normalsize,
}

\setcitestyle{numbers,square,comma}

\title[]{Design Debt in Neural Retrieval: Encoders Should Read Like BM25}
\reporttypelabel{Technical Report}

\author[]{Pierre Erbacher}
\author[]{Thibault Formal}
\author[]{Paulo Roberto Moura Junior}
\author[]{Cosimo Rulli}
\author[]{Sebastian Bruch}
\affiliation[]{Linkup, Paris}

\DeclareRobustCommand{\nameicon}{%
  \raisebox{-0.2em}{\includegraphics[height=1.5em]{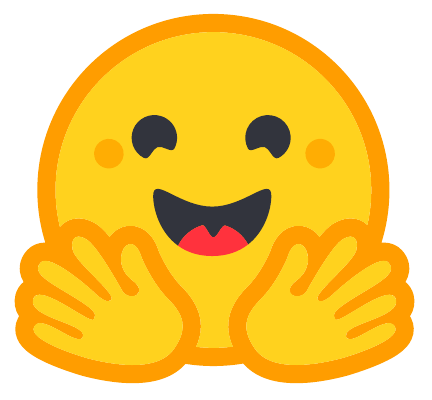}}%
}

\abstract{Neural retrievers are typically fine-tuned from general-purpose encoders, thereby inheriting design choices that were not made with retrieval in mind---what we call \emph{design debt}. Whereas text generation depends on fine-grained linguistic features, we hypothesize that retrieval relies mainly on coarse-grained matching between queries and documents, so that encoders trained on raw text spend capacity modeling linguistic variation that retrieval does not need. We test that hypothesis by bringing the text normalization of classical lexical retrievers---case folding, stemming, and stopword and punctuation removal---to the neural retrieval stack. In a controlled setting, we apply it across the entire modeling pipeline: tokenizer training, encoder pretraining at three parameter scales (17M, 68M, and 150M), and fine-tuning as dense, late-interaction, and sparse retrievers. Beyond the efficiency gains from shorter input sequences, normalization makes encoders more effective at retrieval, as they operate on units better suited to matching. We then scale up this approach with modern pretraining data and retrieval training recipes, and release two encoders, \racinexs at 17M parameters and \racine at 150M parameters, which reach state-of-the-art or very competitive results at their respective scales for all three retrieval architectures. In particular, the \racinelate late-interaction retriever reaches 58.7 nDCG@10 on \beirfifteen, 1.5 points above the comparable \modernbert-based \lateon model. Our results suggest that what an encoder reads matters as much as how it is trained, and that foundation models for retrieval should not simply inherit the design choices of general-purpose models.}

\metadata[\nameicon]{\texttt{\href{https://huggingface.co/collections/Linkup-Platform/racine}{$\blacksquare$ \racine \textsc{Collection}}}}
\date{}

\begin{document}
\maketitle

\section{Introduction}
\label{sec:intro}

Pretrained text encoders~\citep{devlin2019bert,warner2024modernbert,park2026ultrabertlimitbertpretraining,weller2025ettin,boizard2026eurobertscalingmultilingualencoders,mmbert}
are general-purpose by design: a single model, pretrained once on raw text, can be fine-tuned for classification, sequence labeling, extractive question answering, or retrieval. This generality is largely a matter of cost: pretraining requires processing trillions of tokens, expertise in architecture and optimization, and a large compute budget. 
To amortize this cost, encoders are trained for all tasks rather than tailored to one, leaving practitioners to adapt a potentially suboptimal generalist instead of pretraining a dedicated model.

Neural retrievers are no exception. State-of-the-art
dense~\citep{karpukhin2020dpr,reimers2019sbert,eslami2026diffusionpretraineddensecontextualembeddings},
late-interaction~\citep{khattab2020colbert,santhanam2022colbertv2,krimmel2026pplxembed},
and learned sparse retrievers~\citep{formal2021splade,formal2022distillation,formal2026sparseupbetterrecipestraining} are almost all obtained by fine-tuning a general-purpose encoder, whether for general search or for specific domains. Only a few works have explored retrieval-oriented pretraining~\citep{gao2021condenser,xiao2022retromae,lassance2023scratch,park2026ultrabertlimitbertpretraining} by way of changing the pretraining objective or architecture. Neural retrievers thus inherit rich contextualized representations, but also suboptimal design
choices, from the tokenizer to the pretraining data and the architecture. For instance, \modernbert~\citep{warner2024modernbert} or \ettin~\citep{weller2025ettin}, which have been widely adopted
as backbones for retrieval~\citep{sourty2026denseonlateonfullyopen,formal2026sparseupbetterrecipestraining,moura2026slideon,aarsen2026ettin-reranker,takehi2025fantasticsmallretrieverstrain,chaffin2026colbertzeropretrainpretraincolbert}, use a \emph{cased} tokenizer, which \emph{rarely} matters for retrieval---this choice alone measurably hurts
retrieval effectiveness as demonstrated in Section~\ref{sec:results}. We refer to such inherited decisions as
\emph{design debt}.

\subsection{The Tokenization Debt}
In this work, we focus on the most basic of these debts: what text the model \emph{reads}. Pretrained encoders consume raw text through subword tokenizers~\citep{sennrich2016bpe,wu2016gnmt} trained
on that same text, preserving case, inflection, stopwords, and punctuation that
classical lexical retrievers have long discarded as noise. That makes sense because general-purpose models must serve tasks that depend on the surface form of the input: sequence labeling and extractive question answering predict labels or spans aligned with the original text; case and punctuation are informative cues for named entity recognition; and generative models must reproduce arbitrary strings, which requires a lossless tokenizer. 

A retriever, on the other hand, only scores documents against a query: it never reproduces or labels its input, and the documents it returns are passed on in their original form to the user or downstream components. Its encoding of an input text is therefore purely an internal representation for matching purposes. This raises a natural question: is matching driven by the fine-grained linguistic detail that general-purpose encoders excel at, or mostly by coarser signals?

\subsection{The Racine Hypothesis}
\label{sec:racinehypothesis}
Classical lexical retrieval hints at the latter being the answer. Standard BM25 pipelines~\citep{robertson1994okapi,robertson2009bm25} normalize text through lowercasing, stemming~\citep{porter1980}, and stopword removal~\citep{fox1989stoplist}, so that morphological variants such as \textit{hospitalized} and \textit{hospitalization} collapse into a single index entry~\citep{manning2008ir}, greatly reducing the effective vocabulary. This normalization is lossy, and its impact on effectiveness has been examined in detail~\citep{harman1991,krovetz1993,hull1996}, yet it remains the default in standard BM25 toolkits~\citep{yang2017anserini,lu2024bm25s}.
We formalize this observation as the \emph{Racine Hypothesis}:\footnote{From the French for ``root''---stripping relevance down to its lexical roots, with a nod to the 17$th$-century playwright and contemporary of \textsc{ColBERT}~\citep{khattab2020colbert}.}

\begin{hypothesis}[The Racine Hypothesis]{hypothesis:racine}
    Matching in neural retrievers is driven largely by coarse signals.
    
\end{hypothesis}

While there may be queries that hinge on finer distinctions such as negation, our hypothesis implies that a normalized view of the text is sufficient for matching, and that encoders trained on it can spend their capacity on what matters for matching. This is all the more relevant given how retrievers are deployed in practice: as multi-stage pipelines~\citep{Matveeva2006,nogueira2019multistage}.

In a modern search system, a first-stage retriever scans the full corpus and returns a candidate set of a few hundred to a few thousand documents. A cross-encoder~\citep{nogueira2019passage} then reranks these candidates by attending jointly to the query and each candidate. The two stages have different objectives. The reranker sees the full text of both sides and models fine-grained token-level interactions, so it is responsible for precision at the top of the ranking, as measured by metrics such as nDCG@10. The first stage only has to ensure that relevant documents \emph{make it into} the candidate set: its recall at a given depth (e.g., Recall@100) bounds the quality of the whole pipeline, since a document it misses cannot be recovered downstream.

A first-stage retriever should therefore not spend capacity on the fine distinctions that decide whether a document ranks 3rd or 8th. These are exactly the cases that the Racine Hypothesis concedes, such as negation, word order and subtle morphological contrasts. What matters at this stage is coarse topical and conceptual coverage, the kind of signal that survives normalization. For this reason, we report recall alongside nDCG@10 and treat it as a first-class metric in this work.

\subsection{Costs}

Let us suppose that Hypothesis~\ref{hypothesis:racine} holds and that fine-grained linguistic signals are unnecessary for matching. What are the costs of using general-purpose models in that regime?

Preserving the surface form of text has a cost, both in efficiency and in effectiveness. On the {\bf efficiency} side, stopwords, punctuation, and other tokens that carry little information for matching, or even add noise to it, are encoded at training and inference time and, in the case of late-interaction and sparse retrievers, stored in
the index.

Several methods counter this cost by removing unnecessary terms before or after the forward pass. ColBERT discards the embeddings of punctuation tokens from the
index~\citep{khattab2020colbert}, and more recent methods prune or pool token representations~\citep{BenjaminClavié2026}. ColBERTer~\cite{10.1145/3511808.3557367} also learns unique whole-word representations to reduce storage cost of late interaction. Some sparse retrievers remove
stopwords and other uninformative terms from the output vectors~\citep{lassance2022efficiency}, while others fold predicted term weights onto a canonical form~\citep{mallia2021deepimpact}. That so much effort goes into discarding this information downstream suggests that it could be discarded earlier, before the model ever sees it.

The cost in {\bf effectiveness} partly stems from the vocabulary itself. A large share of a raw-text tokenizer's vocabulary goes to surface variants of the same term: casing (\textit{Running} and \textit{running}), word-initial and continuation duplicates (\tok{\textvisiblespace{}run} and \tok{run}), inflections, and spelling variants.
Since vocabularies are limited to a few tens of thousands of entries, many words are also split into subword pieces, and two variants of the same word may be split
differently. For example, a tokenizer trained on raw text splits \textit{Organisations} into \tok{\textvisiblespace{}Organ} and \tok{isations} but
keeps \textit{organization} as a single token, so the two words share no token---Figure~\ref{fig:token-examples} shows further examples.

The model must therefore learn from data that \textit{Running}, \textit{running}, and \textit{runs} denote the same concept, and redundant tokens dilute both the embedding table and the pretraining signal. A pretrained encoder can learn contextual representations that bridge such mismatches, but only if each equivalence is observed often enough, which requires more pretraining data. Rare terms likely suffer the most, as they are heavily split and seldom appear in all their variants. We expect this to matter especially for queries, which are short and offer little context from which to recover these equivalences, and for smaller models, which have less capacity to learn them. Our results confirm the latter
(Section~\ref{sec:results}).

This token mismatch can be quantified without training any models. In a preliminary study on nine retrieval collections, we find that standard byte-pair encoding (BPE) tokenizers handle term variants poorly: for a given query word, only 52\% of the documents that contain a variant of it (i.e., a word with the same stem) also contain \emph{all of its tokens}. A larger vocabulary does not fix this: the proportion remains flat from 8K to 131K entries (Figure~\ref{fig:tokenizer-metrics}). Moreover, about half of the tokens that represent whole words in a 50K vocabulary are variants of a term already represented by another token (Figure~\ref{fig:vocab-terms}). We hypothesize that this can lead to harmful mismatches when it comes to correctly aligning query and document representations, and we analyze this effect in Section~\ref{sec:normalization}.

\subsection{Testing the Hypothesis}
We test Hypothesis~\ref{hypothesis:racine} by modifying the encoder to \emph{read} like BM25. In other words, we seek to measure the impact on retrieval quality of training the tokenizer and encoder on normalized text. As we set out to conduct that study, we note that prior work on tokenization for retrieval either adapts or expands the vocabulary of an already pretrained model~\citep{nguyen2024dyvo,zhuang2022characterbert}, or evaluates tokenizers through compression and language modeling quality~\citep{bostrom2020bpe,zouhar2023tokenization,schmidt2024tokenization}. To our knowledge, no prior work controls input normalization \emph{across the entire pipeline}, from tokenizer training through encoder pretraining to retrieval fine-tuning. This normalization affects not only the tokenizer, but also the term statistics it induces, such as document frequency, and the interactions between tokens that the
transformer learns to model relevance.
This paper provides such a study, in two parts. 

First, we show how normalization affects learned tokenizers (Section~\ref{sec:normalization}). We train BPE tokenizers on six increasingly aggressive normalization levels, from raw text to a full BM25 pipeline, and evaluate them with intrinsic metrics targeting lexical matching. Normalization raises the proportion reported above from 52\% to 98\% with no loss in precision, and a stemmed 16K vocabulary is as compact and specific as a raw 50K one. Second, we integrate normalization into the full pipeline (Sections~\ref{sec:setup} and~\ref{sec:results}). On raw and on BM25-normalized text, we pretrain encoders at three scales (17M, 68M, and 150M parameters) with the same
architecture, recipe, and budget, then fine-tune them as dense, late-interaction, and
sparse retrievers on general-purpose and domain-specific benchmarks.  Our main findings are:
\begin{itemize}[leftmargin=*,itemsep=2pt,topsep=2pt,label=\textbullet]
  \item {\bf Normalization improves effectiveness:} normalized encoders outperform their raw-text counterparts across all three retrieval paradigms (dense, late interaction, and sparse) and at every scale, improving Recall@100 in all settings (+2.6 on average) and nDCG@10 by +2.1 on average.
  \item {\bf Normalization improves efficiency:} normalized models encode the same
  text with 45\% fewer tokens, making document encoding up to $2.3\times$ faster.
  \item {\bf Normalization is especially effective at lower scale:} at 17M parameters, it improves \beirthirteen nDCG@10 by 4.0 points on average, against 0.6 at 150M. The resulting late-interaction model, \racinelatexs, reaches 54.8 nDCG@10 on \beirfifteen, outperforming every small baseline we compare against.
  \item {\bf Normalization reduces storage:} late-interaction indexes are at least $2\times$ smaller.
\end{itemize}

Finally, we scale up the approach and obtain \racine and \racinexs, with 150M and 17M parameters, respectively, two encoders pretrained on BM25-normalized text drawn from a large pretraining mixture. We turn each into dense, sparse, and late-interaction retrievers using a strong recent recipe: large-scale contrastive pretraining, then fine-tuning on a carefully curated mixture~\citep{sourty2026denseonlateonfullyopen}. \racine is competitive with the strongest sparse retrievers and achieves state-of-the-art results at its scale for dense and late-interaction retrieval. Our \racinelate model reaches 58.7 nDCG@10 on \beirfifteen (see Section~\ref{sec:evaluation}), 1.5 points above the comparable \modernbert-based \lateon model. Our results suggest that encoders intended for retrieval should be designed and pretrained for it from the start, rather than adapted from general-purpose models. To support further research, we release 14 open models in total: the base encoders, the checkpoints after contrastive pretraining, and the final fine-tuned dense, sparse, and late-interaction retrievers along with our curated fine-tuning data.

\section{Impact of Normalization on Tokenization}
\label{sec:normalization}

Tokenizers determine how input text is compressed into a sequence of discrete units, thereby shaping both the representations the model learns and the cost of training it.
%Usually, when the number of these discrete units---the vocabulary size---is between 50$k$ and 250$k$, one obtains a good compromise between inference cost and memory constraints~\cite{tao2024scaling}. 
Existing tokenizers are learned from raw text using frequency-based algorithms such as BPE~\citep{sennrich2016bpe} or WordPiece~\citep{Schuster2012,wu2016gnmt}. As a result, many vocabulary entries---those discrete units---are surface variants of the same word, such as cased variants and plurals. These variants keep the text intact, but often carry little extra information for the downstream retrieval task. In this section, we study how normalizing text before
tokenization changes the way language is compressed and represented.

\subsection{Normalization Levels}
We consider six levels of \emph{additive} text normalization, from \Nzero to \Nfive.

\begin{itemize}[leftmargin=*,itemsep=2pt,topsep=2pt,label=\textbullet]
    \item \Nzero corresponds to raw text without any processing, as it is usually processed by standard encoders like \modernbert~\citep{warner2024modernbert}, \ettin~\citep{weller2025ettin}, or UltraBERT~\citep{park2026ultrabertlimitbertpretraining}. 
    \item \None applies a \emph{surface} normalization: Unicode NFKC normalization, unification of quotes and dashes, accent stripping, and case folding, so that \emph{CAPITAL}, \emph{Capital}, and \emph{capital} are all mapped to the same word \emph{capital}. Punctuation is also split into separate words.
    \item  \Ntwo adds a \emph{lexical} normalization: contractions are expanded and possessives are dropped; hyphenated words are split (\emph{state-of-the-art} $\rightarrow$ \emph{state of the art}); repeated letters are capped at two (\emph{sooo} $\rightarrow$ \emph{soo});\footnote{This step is a form of denoising: raw text contains many units that carry no information for matching. For instance, the Qwen3 tokenizer~\citep{yang2025qwen3technicalreport} dedicates separate entries to runs of punctuation such as \tok{.}, \tok{..}, and \tok{...}.} and British spellings are mapped to their American equivalents.
    \item  \Nthree further applies the Snowball English (Porter2) stemmer, as implemented in \citep{pystemmer} and used by \textsc{bm25s}~\cite{lu2024bm25s}.
    \item \Nfour additionally removes the 33 English stopwords of \texttt{bm25s} (from Lucene \citep{lucene} except for the negations \emph{no} and \emph{not}).
    \item  \Nfive additionally removes punctuation and therefore matches closely the preprocessing of a standard BM25 pipeline.
    
\end{itemize}
 
Normalization is a deterministic, rule-based function of the text that runs cheaply on CPU. It is applied before tokenization, identically to queries and documents, at
every stage: tokenizer training, pretraining, fine-tuning, and inference. In our implementation, it is directly built into the tokenizer, so a normalized model is used exactly like any other model.

\subsection{Tokenizers and Data}
\label{sec:tokenizers}

\begin{figure}
    \centering
    \includegraphics[width=0.7\linewidth]{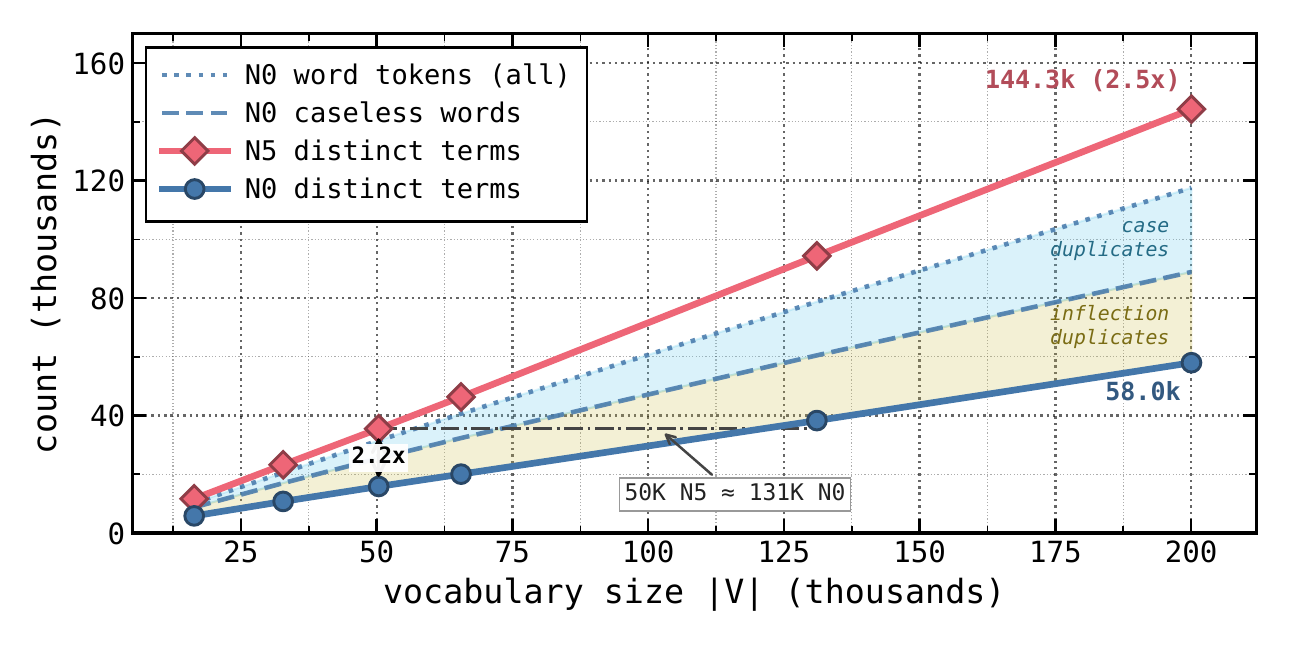}
     \caption{Number of distinct terms represented by word tokens as the vocabulary size $|V|$ grows from 16K to 200K. A \emph{word token} decodes to a leading space followed only by letters, and its \emph{term} is its casefolded and stemmed form. Under \Nzero, roughly half of the word tokens are redundant surface variants, either case duplicates (blue) or inflection duplicates (yellow). Under \Nfive, nearly every word token adds a distinct term: at 50K, the \Nfive vocabulary holds $2.2\times$ more terms than \Nzero (36K vs.\ 16K), nearly as many as \Nzero at 131K. The gap widens to $2.5\times$ at 200K (144K vs.\ 58K).}
    \label{fig:vocab-terms}
\end{figure}

For each normalization level (\Nzero to \Nfive), we train a byte-level BPE tokenizer~\citep{sennrich2016bpe}.  We use a 5\,GB sample of the \ettin pretraining corpus~\citep{weller2025ettin} (about 1B words), drawn from each source in proportion to its published token count. For each normalization level, we train a single tokenizer with 200K entries and truncate it to 8{,}192, 16{,}384, 32{,}768, 50{,}368, 65{,}536 and 131{,}072 entries by keeping the earliest merges, so that the vocabularies of a given level are nested
(Figure~\ref{fig:vocab-terms}). We compare against two existing tokenizers: the cased BPE tokenizer of \modernbert (50{,}368 entries) and the WordPiece tokenizer of uncased BERT (30{,}522 entries), which lowercases text and strips accents.

\subsection{Intrinsic Metrics}

Tokenizers are typically evaluated with compression statistics such as fertility. We complement these with metrics targeting retrieval, namely match precision and match recall between queries and documents. We evaluate all tokenizers on 9 retrieval
collections: eight \beir datasets~\citep{thakur2021beir} (\nfcorpus, \scifact, ArguAna, SCIDOCS, \fiqa, TREC-COVID, Quora, and Touch\'e-2020) and \limitbench~\citep{weller2025limit}. Each collection is capped at 50K documents and 5K queries, and all metrics are
averaged over the 9 collections.

\paragraph{Fertility.}
Fertility is the average number of tokens per raw word. It is defined as the ratio of input tokens to words. As shown in Figure~\ref{fig:tokenizer-metrics}, it decreases as normalization increases: at the \modernbert vocabulary size (50K), it drops from 1.4 at \Nzero to below 0.8 at \Nfive, because most tokens are full words. Note that the fertility can go below 1.0 because stopwords and punctuation are removed.

\paragraph{Match Precision and Recall.}
We define the \emph{term} (or \emph{root}) of a word as its \Nfive form, i.e., after casefolding,
lexical normalization, and stemming. This is the unit a BM25 index would store, and
most surface variants of a word share the same term (e.g., \textit{Running} and
\textit{runs} both map to \textit{run}). For a query word $w$, let $S(w)$ be the set of tokens the tokenizer produces for $w$, $D_{\mathrm{tok}}(w)$ the documents whose tokens include all of $S(w)$, and $D_{\mathrm{term}}(w)$ the documents that contain a word with the same term as $w$. We define: 
\begin{equation}
\mathrm{precision}(w) = \frac{|D_{\mathrm{tok}}(w) \cap D_{\mathrm{term}}(w)|}{|D_{\mathrm{tok}}(w)|},
\qquad
\mathrm{recall}(w) = \frac{|D_{\mathrm{tok}}(w) \cap D_{\mathrm{term}}(w)|}{|D_{\mathrm{term}}(w)|}.
\end{equation}
Both are averaged over the distinct query words of a collection, stopwords excluded. The example from the introduction illustrates the two ways in which a tokenizer can
``fail'' at aligning query and document representations for retrieval. The term of the query word \textit{Organisations} is \textit{organiz}, and the \Nzero tokenizer splits the word into $S=\{\tok{\textvisiblespace{}Organ}, \tok{isations}\}$. The document \textit{``The Organ donor programs of ancient civilisations''} contains both tokens, but they come from two unrelated words (\textit{Organ} and \textit{civil}$\cdot$\textit{isations}).
This is a false match, which lowers match precision: words split into generic pieces
can match unrelated documents when contextualization is insufficient, as is often the
case for short queries or documents. The document \textit{``The organization signed the deal''} contains the term, but \textit{organization} is represented by the single token \tok{\textvisiblespace{}organization}, which is not in $S$. This document is missed, which lowers match recall: variants of a word that are tokenized differently share no token and cannot be matched lexically. At \Nfive, \textit{Organisations} and \textit{organization} are both normalized to \textit{organiz} and receive the same token \tok{\textvisiblespace{}organiz}. The second document is now matched, while the first, normalized to \textit{organ donor program ancient civil}, no longer is.

\paragraph{Token Specificity.}
A token is very specific if all its occurrences come from words that fold to the same term, and generic if it is spread across many terms.
To measure this, for each token $v$ we compute $p(t \mid v)$, the fraction of its occurrences that fall in words of term $t$, and define its \emph{token-to-term entropy} as:
\[
H(v) = -\sum_t p(t \mid v) \log p(t \mid v).
\]
$H(v)$ is zero for a token that always belongs to the same term, and high for a generic piece such as \tok{isations}.
We report its average over tokens, weighted by token frequency.

\subsection{Results}
\label{sec:intrinsic-results}

\begin{figure}[!h]
    \centering
    \includegraphics[width=1.0\linewidth]{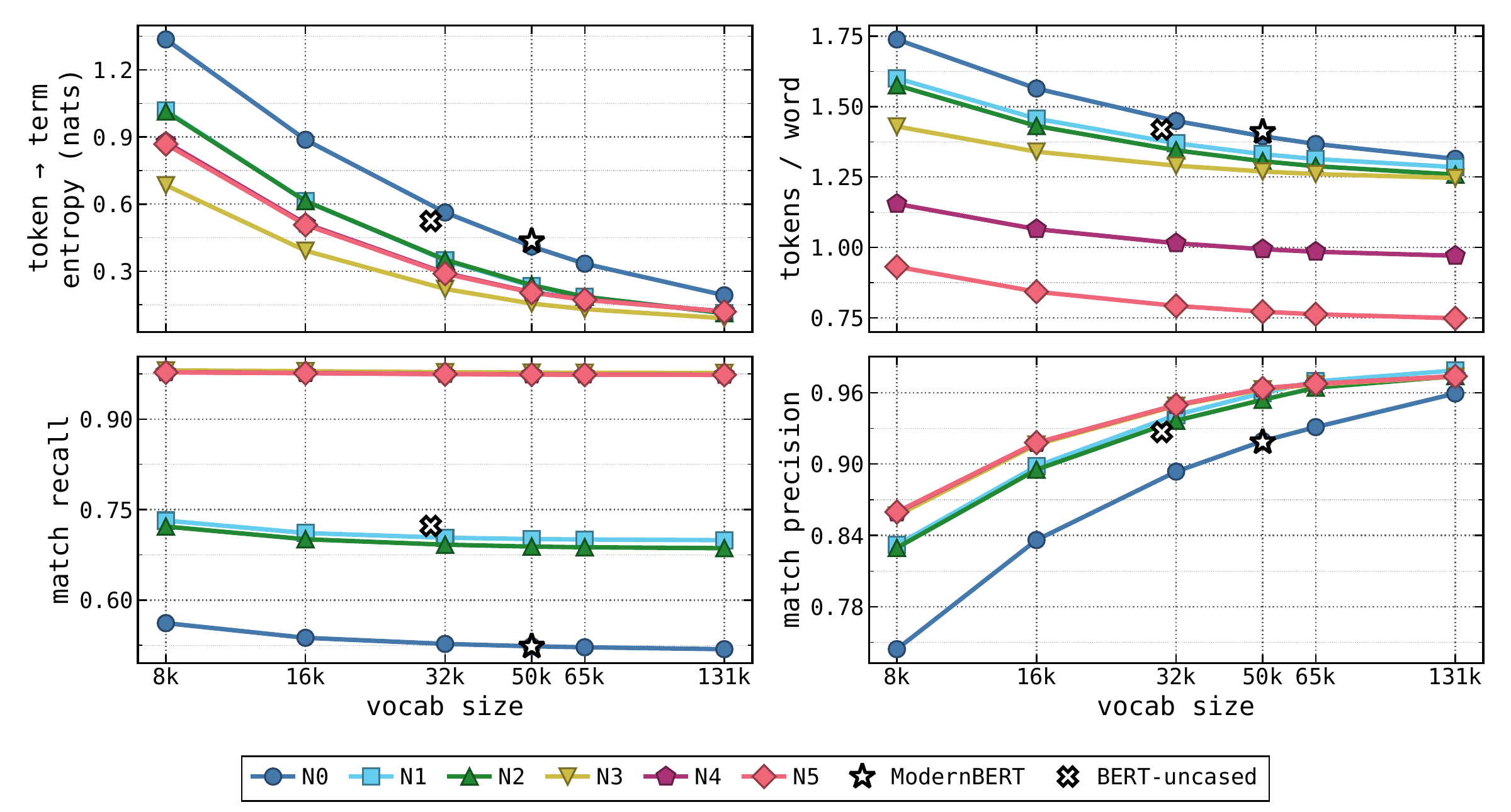}
    \caption{Intrinsic tokenizer metrics as a function of vocabulary size (8K to
131K) for each normalization level. \textit{(Bottom)} Match recall and match precision.
\textit{(Top)} Term entropy and fertility.}
    \label{fig:tokenizer-metrics}
\end{figure}

\begin{figure}[ht!]
  \centering
  \includegraphics[width=\textwidth]{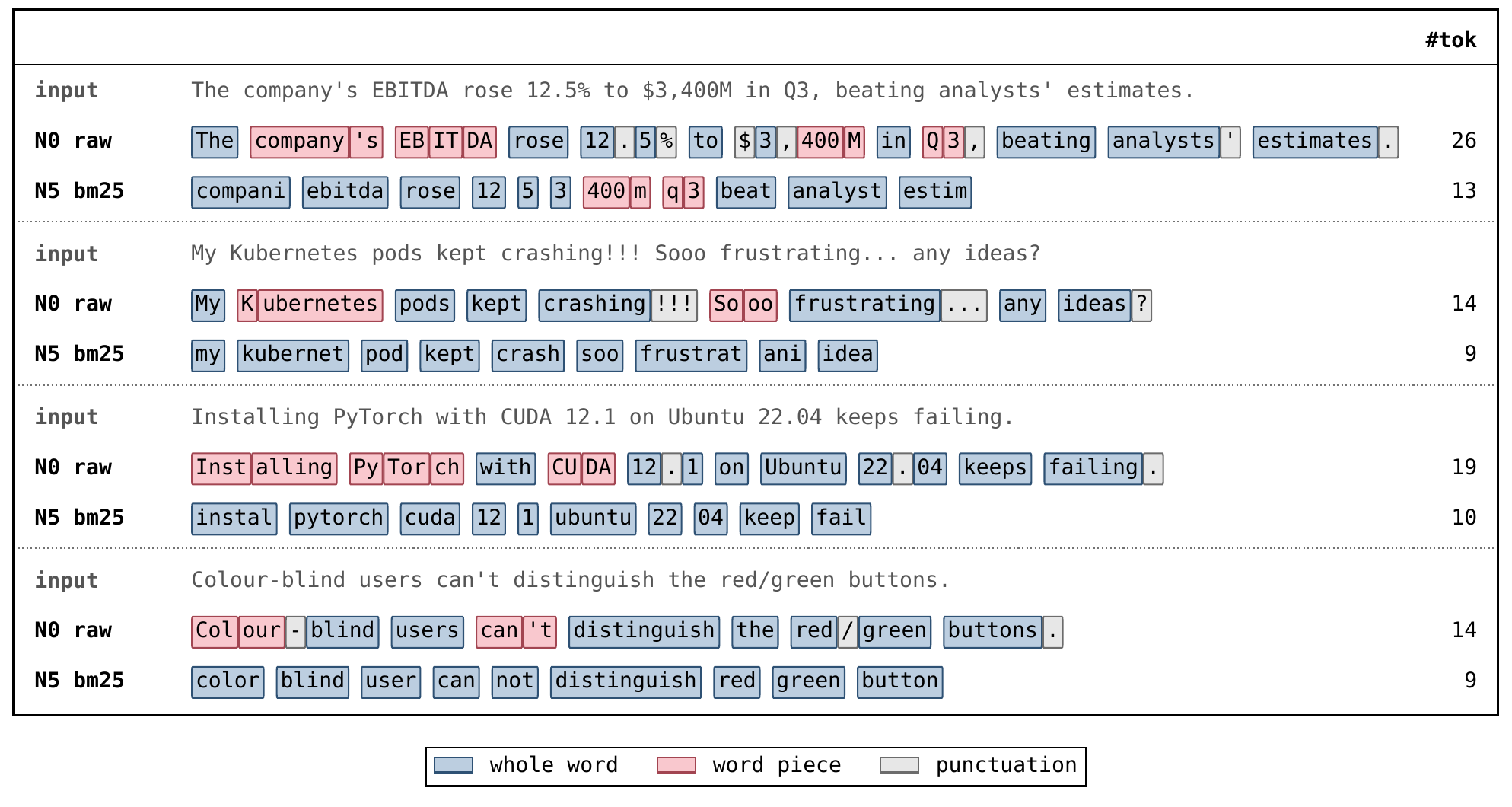}
  \caption{The same sentences tokenized by BPE tokenizers trained on raw text (\Nzero) and on BM25-normalized text (\Nfive), each with a 50K-entry vocabulary. Blue: word kept as a single token; orange: piece of a word split into several tokens; grey: punctuation. The number of tokens in each sentence is shown on the right.}
  \label{fig:token-examples}
\end{figure}

Figure~\ref{fig:tokenizer-metrics} reports the four metrics for every normalization
level and vocabulary size; unless stated otherwise, the numbers below are for the
50K vocabulary. Our \Nzero tokenizer closely matches the \modernbert tokenizer on all four metrics (e.g., fertility of 1.40 vs.\ 1.41, and the same match recall of 0.52), making it representative of the tokenizers used by current encoders. Figure~\ref{fig:token-examples} shows examples of text tokenized at \Nzero and \Nfive. \Nfive sequences are shorter and their tokens are more specific: for instance, \textit{CUDA} is split into \tok{CU} and \tok{DA} at \Nzero but is a single token, \tok{cuda}, at \Nfive. Such examples suggest why \Nfive suits retrieval, especially late interaction, where MaxSim matches each query token to its most similar document token~\citep{khattab2020colbert}. At \Nzero, \textit{CUDA} yields two generic pieces that must each find a match, and \textit{Organisations} two pieces that must align
with the single token of \textit{organization}. At \Nfive, each term is a single token shared by queries and documents, so MaxSim behaves more like term matching.

\paragraph{A Larger Vocabulary Does Not Fix Recall.}
With a raw-text tokenizer, match recall is only 0.52: almost half of the documents that contain a variant of a query word do not contain all of that word's tokens. A larger vocabulary does not close this gap; recall even decreases slightly, from 0.56
at 8K entries to 0.52 at 131K, as more surface variants receive a token of their own and thus share fewer tokens with each other. Recall depends instead on the normalization level: it rises to 0.70 with casefolding (\None), close to the BERT-uncased tokenizer (0.72), and to 0.98 from \Nthree onward. The gap is widest on scientific collections, where \Nzero recall is 0.37 on \nfcorpus and 0.31 on SCIDOCS, and casefolding alone doubles it. Since terms are defined by stemming, recall close to 1 from \Nthree onward is expected by construction; what the metric quantifies is how far raw-text tokenizers are from this reference, and that this distance does not shrink as the vocabulary grows.

\paragraph{Precision and Specificity Improve at Every Vocabulary Size.}
Precision, in contrast, is not fixed by the definition of a term, since stemmed words can still be split into subwords, and it does benefit from a larger vocabulary: at \Nzero, it grows from 0.74 at 8K entries to 0.96 at 131K. Normalization improves it further at every size; at 50K, precision rises from 0.92 at \Nzero to 0.96 at \None and above. Tokens also become more specific: token-to-term entropy, where lower is better, falls from 0.41 at \Nzero to 0.23 at \None and 0.16 at \Nthree. It rises slightly at \Nfour and \Nfive (0.20), as removing stopwords, which have near-zero entropy, raises the average over the remaining tokens. Taken together, these metrics show that normalization is worth a threefold increase in vocabulary size: the \Nthree tokenizer with 16K entries matches the fertility (1.34 vs.\ 1.40), precision (0.92 vs.\ 0.92), and entropy (0.39 vs.\ 0.41) of the \Nzero tokenizer with 50K entries.

\paragraph{Sequences Are Shorter.}
Fertility decreases at every level: 1.40 at \Nzero, 1.33 at \None, 1.27 at \Nthree, 0.99 at \Nfour, and 0.77 at \Nfive. An \Nfive sequence is thus 45\% shorter than the \Nzero sequence of the same text, with each token covering 8.3 characters of raw text instead of 4.7. Folding variants (\Nzero to \Nthree) accounts for about 20\% of this reduction, and removing stopwords and punctuation for the rest.

\paragraph{The Vocabulary Holds More Terms.}
Finally, we examine the composition of the vocabulary itself.
Figure~\ref{fig:vocab-terms} counts the \emph{word tokens} of each vocabulary, i.e., tokens made of a leading space followed only by letters, and the number of distinct terms they represent. At \Nzero, about half of the word tokens are surface variants of a term already represented by another token, and this share grows with the vocabulary, from 42.9\% at 16K to 51.4\% at 131K. Accordingly, the share of the vocabulary that contributes a new term falls from 35.5\% at 16K to 29.0\% at 200K. At \Nfive, this share stays around 71\% and redundancy remains below 3.1\%, so nearly every word token adds a term. With 50K entries, the \Nfive vocabulary thus represents 35{,}495 distinct terms against 15{,}828 for \Nzero, 2.2 times more for the same embedding table size.

\begin{takeaway}
A tokenizer trained on raw text spends about half of its word tokens on variants of terms it already represents, and no vocabulary size between 8K and 131K brings the match recall of variants above 0.56. Normalizing the text before tokenizer training addresses both problems: query words and their variants in documents map to the same tokens, tokens become more specific, the same vocabulary holds 2.2 times more terms,
and sequences are 45\% shorter. The cost is the loss of surface information: case, inflection, function words, and punctuation. In the rest of the paper, we study whether this trade-off pays off for retrieval models trained end to end on normalized text.
\end{takeaway}

% \begin{table}[t]
%     \centering
%   \caption{Text normalization levels. \None--\Nfive are cumulative}
%   \label{tab:norm-levels}
%   \small
%   \begin{tabular}{llp{0.62\columnwidth}}
%     \toprule
%     Level & Name & Operations added \\
%     \midrule
%     \Nzero & raw       & none (\modernbert baseline) \\
%     \None & surface   & \Nzero + NFKC, unified quotes/dashes, case folding, accent stripping, punctuation split \\
%     \Ntwo & lexical   & \None + contraction expansion, possessive removal, dehyphenation, separators removed, $US \rightarrow UK$ \\
%     \Nthree & stem      & \Ntwo + Snowball (Porter2) stemming \\
%     \Nfour & stopwords & \Nthree + stopwords removal \\
%     \Nfive & racine      & \Nfour + punctuation removal \\
%     \bottomrule
%   \end{tabular}
% \end{table}

\section{Experimental Design}
\label{sec:setup}

%  We design a controlled experiment setting, where we carefully compared operating on raw text (\Nzero) against on BM25-normalized text (\Nfive)---the highest normalization level studied in this works---all other things being equal. Each setting has its own tokenizer (Section~\ref{sec:tokenizers}, 50{,}368 entries), its own pretrained encoders at three sizes (17M, 68M, 150M), and its own fine-tuned retrievers for three paradigms --- dense, sparse, and late interaction. In the \Nfive setting, queries and documents are normalized before tokenization at every stage, including inference.

The intrinsic study describes how normalization affects tokenizers, but not whether models trained on the resulting tokens retrieve better. To answer this question, we apply normalization to the whole pipeline and measure its impact on downstream retrieval. This section describes our general experimental design, from model
architecture to retrieval fine-tuning. In Section~\ref{sec:results}, we compare raw text
(\Nzero) and BM25-normalized text (\Nfive) in a controlled setting, at every step of the pipeline, at three scales, and for dense, sparse, and late-interaction retrievers.
In Section~\ref{sec::scaling}, we further scale up pretraining and introduce \racine, a family of encoders at 17M and 150M parameters operating on normalized text. We train
them with modern retrieval recipes, including contrastive pretraining and supervised fine-tuning on a curated mixture, reaching state-of-the-art results for all three
architectures.

\subsection{Pretraining}
\label{sec:pretraining}

For pretraining, we follow the \ettin recipe~\citep{weller2025ettin}, itself based on \modernbert~\citep{warner2024modernbert}. We train encoders at three scales: 7 layers of width 256 (17M parameters), 19 layers of width 512 (68M), and 22 layers of width 768 (150M). All use rotary position embeddings \citep{su2024roformer}, pre-normalization, GeGLU feed-forward layers~\citep{shazeer2020glu}, and alternating attention, with global attention every third layer and local attention over a 128-token window elsewhere. Models are trained with masked language modeling on sequences of up to 512 tokens, using StableAdamW~\citep{wortsman2023stableadamw} and a warmup-stable-decay learning rate schedule with linear decay~\citep{hu2024minicpm}. All our models of a given scale share the same architecture, hyperparameters, and vocabulary size (50{,}368), and differ only in the normalization applied to their input text and tokenizer. Table~\ref{tab:pretrain-hparams} in the appendix lists all hyperparameters. We pretrain models on a sample of the \ettin pretraining corpus,\footnote{\url{https://huggingface.co/datasets/jhu-clsp/ettin-pretraining-data}} which mixes web text (DCLM~\citep{li2024dclm} and Dolmino~\citep{olmo2024olmo2}), scientific papers (peS2o~\citep{soldaini2023pes2o} and arXiv), books, news (CC-News~\citep{mackenzie2020ccnews}), and Wikipedia. Details are in Table~\ref{tab:pretrain-corpus}.

\subsection{Fine-Tuning}
\label{sec:finetuning}

We fine-tune every backbone as a dense, sparse, and late-interaction retriever. For the controlled experiments of Section~\ref{sec:results}, we use the curated fine-tuning
mixture of~\citet{sourty2026denseonlateonfullyopen},\footnote{\url{https://huggingface.co/datasets/lightonai/nv-embed-supervised-distill-dedup}}
which contains 1.69M queries with mined hard negatives from
\msmarco~\citep{bajaj2016msmarco}, Natural Questions~\citep{kwiatkowski2019nq},
HotpotQA~\citep{yang2018hotpotqa}, TriviaQA~\citep{joshi2017triviaqa},
FEVER~\citep{thorne2018fever}, SQuAD~2.0~\citep{rajpurkar2018squad2}, and
FiQA~\citep{maia2018fiqa}. Each model is trained for one epoch with a contrastive InfoNCE loss~\citep{oord2018cpc}, using batches of 64 queries, each with 7 hard negatives sampled from the
top 50, as well as in-batch negatives. For the \racine models (Section~\ref{sec::scaling}), we extend this mixture and additionally distill from a cross-encoder. All models, whether dense, sparse, or late-interaction, prepend a \textsc{[Q]} or \textsc{[D]} marker to queries and documents, respectively.

\paragraph{Dense.}
For dense retrieval, we represent each query and document by the final hidden state
of its \textsc{[CLS]} token and score each pair with the cosine similarity between
these representations~\citep{reimers2019sbert,karpukhin2020dpr}.

\paragraph{Late Interaction.}
We train ColBERT-style late-interaction models~\citep{khattab2020colbert,sourty2026denseonlateonfullyopen}, which score
a document by summing, over query tokens, their maximum cosine similarity with any document token (MaxSim). As in the original ColBERT, we discard the vectors of punctuation tokens from documents for all backbones; this is a no-op at \Nfive, where punctuation is already removed by design. Token representations are projected to 128 dimensions, except for the \racinelate and \racinelatexs models
(Section~\ref{sec::scaling}), which use 64 dimensions for a more efficient storage-effectiveness trade-off.

\paragraph{Sparse.}
We train SPLADE-style sparse models~\citep{formal2021splade,formal2026sparseupbetterrecipestraining}. Following the \sparseup recipe~\citep{formal2026sparseupbetterrecipestraining}, we keep only the 12 largest logits at each position, and rely on logit shift. Since logit scales differ across backbones and determine how sparse the vectors are at the start of training, we calibrate the shift once per backbone so that 99.9\% of its pretrained logits are zeroed (Appendix~\ref{app:hyper}; values in Table~\ref{tab:logit-shift}). Note that the representation space of a sparse model is the vocabulary of its tokenizer: the index terms of an \Nfive model are tokens of normalized text, much like the terms of a BM25 index. For the final scaled-up models in Section~\ref{sec::scaling}, we use Matryoshka-style sparse training following \sparseupvtwo.

\subsection{Evaluation}
\label{sec:evaluation}

We focus our evaluation on 14 public \beir datasets~\citep{thakur2021beir}: we report \msmarco~\citep{bajaj2016msmarco} separately and the average over the 13 others, which we refer to as
\beirthirteen. When comparing with published models (Section~\ref{sec::scaling}), we instead report \beirfifteen, the average over all 15 public \beir datasets, i.e., these 14 and CQADupStack. To cover more domains, Table~\ref{tab:domains} in the appendix reports results on additional benchmarks. Two cover general domains: the Forum and Search queries of the five \lotte domains~\citep{santhanam2022colbertv2}, and the seven StackExchange domains of \brightpro~\citep{zhao2026brightpro}, which builds on the reasoning-intensive benchmark \bright~\citep{su2025bright}. The others target specialized domains: clinical retrieval with the English queries of \cure~\citep{sheikh2025cure} (10 medical specialties), chemistry with the HotpotQA and \nq subsets of \chemteb~\citep{kasmaee2024chemteb}, legal retrieval with \aila~\citep{bhattacharya2019aila} and \legalpincite~\citep{rampisela-etal-2026-legalpincite}, and technical documentation with \freshstack~\citep{thakur2026freshstack}. For finance, we report the average of \finqa~\citep{chen2021finqa} and \financebench~\citep{islam2023financebench} as \emph{Finance}, and \ttragbench~\citep{strich2026t2ragbench}, whose three tasks
retrieve long financial reports mixing text and tables. We report Recall@100, the most relevant metric for first-stage retrieval, and nDCG@10, since some models may also be used for ranking. All metrics are multiplied by 100.

\section{Controlled Comparison of Text Normalization}
\label{sec:results}

In this section, we measure the impact of normalization, applied to the whole pipeline---from tokenizer training to fine-tuning---on downstream retrieval. In a controlled setting, we compare raw text (\Nzero) with BM25-normalized text (\Nfive), the highest normalization level we study, all else being equal.

\paragraph{Settings.} We compare two settings, \Nzero (raw text) and \Nfive (BM25-normalized text). Each has its own tokenizer (50{,}368 entries; Section~\ref{sec:tokenizers}), its own encoders pretrained at three scales (17M, 68M, and 150M parameters), and its own retrievers fine-tuned for three paradigms: dense, sparse, and late interaction. In the \Nfive setting, queries and documents are
normalized before tokenization at every stage, including inference. All other hyperparameters are shared between the two settings for a given scale and paradigm, with the few exceptions listed in Appendix~\ref{app:hyper}.

\paragraph{Pretraining Budget.} The 17M, 68M, and 150M encoders are pretrained on 20B, 40B, and 96B tokens, respectively. Both settings are matched on the number of pretraining \emph{tokens}, and thus on training steps and compute. We consider equal
compute the fair comparison for a method whose purpose is to make better use of each token. However, since \Nfive sequences are shorter by design, the \Nfive encoders read about 1.8 times more raw text for the same token budget: 168\,G against 91\,G characters at 20B tokens, and 768\,G against 436\,G at 96B tokens. A gain of \Nfive over \Nzero could therefore stem from exposure to more text rather than from normalization itself.

\paragraph{\ettin as a Reference.} To address this, we also fine-tune the public \ettin encoders~\citep{weller2025ettin} at the same three scales. \ettin shares our
architecture, pretraining data source, and vocabulary size, but uses a raw-text
tokenizer and was pretrained on about 2T tokens, i.e., 100, 50, and 20 times our
budgets at 17M, 68M, and 150M parameters. This reference serves two purposes. First, it validates our training setup: if \Nzero fell far below \ettin at the same scale, our raw-text baseline would likely be undertrained, and comparisons against it would be unreliable. Second, it controls for the amount of text seen: \ettin shows what a raw-text encoder reaches when neither text volume nor the number of updates is
a constraint. If the advantage of \Nfive came only from reading more text, \ettin, which reads far more, should outperform it.

We study effectiveness in Section~\ref{sec:main-results}, efficiency in
Section~\ref{sec:cost}, and provide a qualitative analysis in
Section~\ref{sec:qualitative}. Table~\ref{tab:main} summarizes the main results;
per-dataset \beir results are given in Tables~\ref{tab:beir-ndcg}
and~\ref{tab:beir-recall} in the appendix. We first compare \Nfive with \Nzero, which differ only in normalization, and then with the \ettin references, to assess whether a much larger pretraining budget on raw text brings the same benefit. Since \Nfive and \Nzero do not see the same amount of raw text, we also report ablations that match the text seen and the masking ratio. We then examine the contribution of each normalization step and report results on additional out-of-domain benchmarks (Table~\ref{tab:domains}). Finally, we measure the effect of normalization on serving cost for each paradigm: encoding latency, late-interaction index size and retrieval time, and sparse retrieval time.

\subsection{Does Normalization Improve Effectiveness?}
\label{sec:main-results}
\begin{figure}[ht!]
    \centering
    \includegraphics[width=1.0\linewidth]{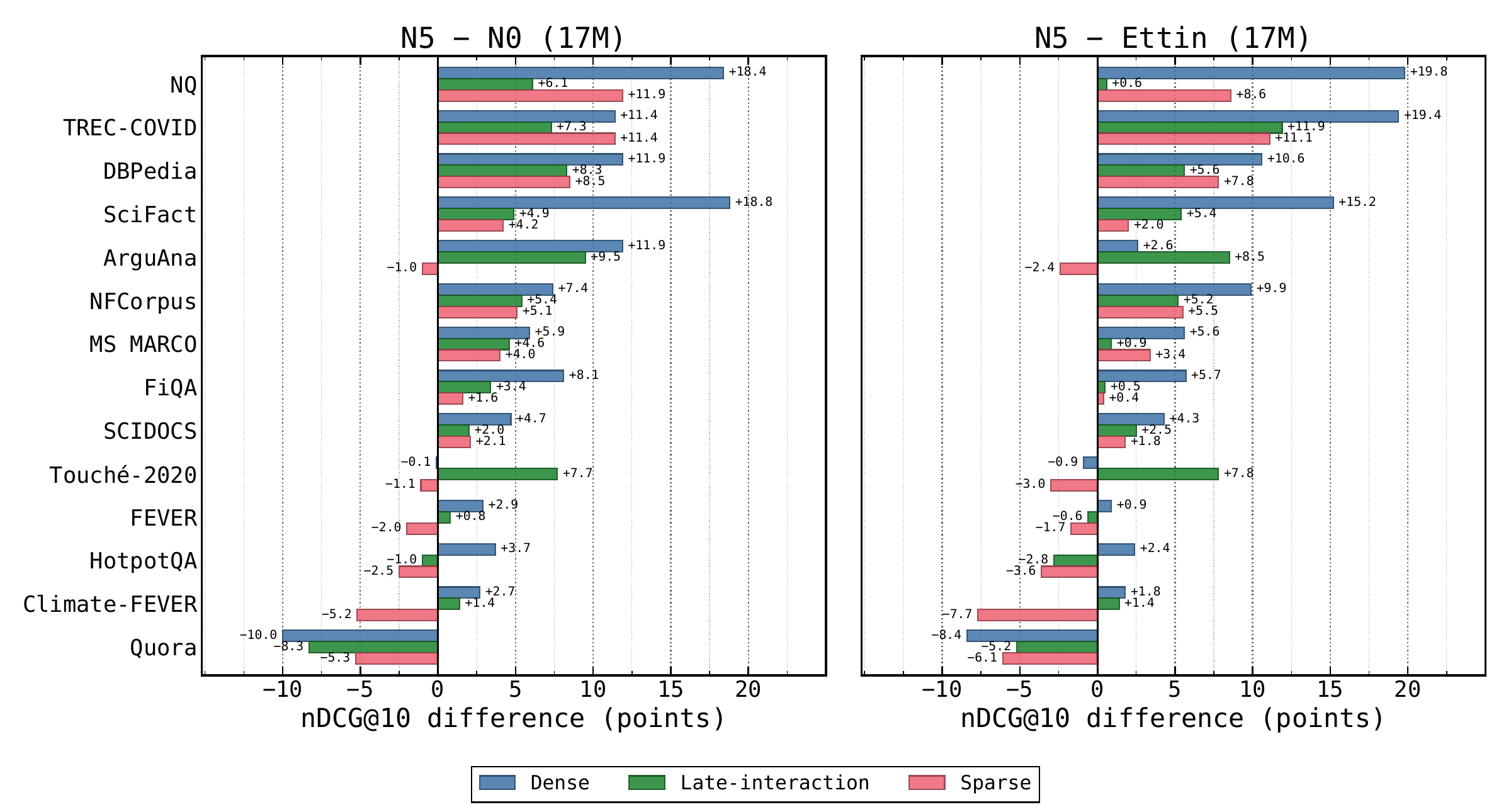}
    \caption{Performance gains on \beir's datasets against \Nzero and \ettin model on 17M parameter models.}
    \label{fig:per_dataset_beir}
\end{figure}

\begin{table}[t]
\centering
\caption{Controlled comparison of retrieval effectiveness on \beirthirteen and \msmarco for dense, late-interaction, and sparse retrievers. \ettin: public checkpoints ($\approx$2T pretraining tokens). \Nzero/\Nfive: our encoders pretrained on raw or normalized text (20B, 40B, and 96B tokens at 17M, 68M, and 150M parameters). Sparse document vectors are pruned to their top 256 terms. nDCG: nDCG@10; R@100: Recall@100. \orangetextbf{Green}: best backbone for each scale and paradigm.}
\label{tab:main}
\small
\setlength{\tabcolsep}{3.5pt}
\begin{adjustbox}{max width=\textwidth}
\begin{tabular}{ll rrrr rrrr rrrr}
\toprule
 & & \multicolumn{4}{c}{Dense} & \multicolumn{4}{c}{Late interaction} & \multicolumn{4}{c}{Sparse} \\
\cmidrule(lr){3-6} \cmidrule(lr){7-10} \cmidrule(lr){11-14}
 & & \multicolumn{2}{c}{\beirthirteen} & \multicolumn{2}{c}{\msmarco} & \multicolumn{2}{c}{\beirthirteen} & \multicolumn{2}{c}{\msmarco} & \multicolumn{2}{c}{\beirthirteen} & \multicolumn{2}{c}{\msmarco} \\
\cmidrule(lr){3-4} \cmidrule(lr){5-6} \cmidrule(lr){7-8} \cmidrule(lr){9-10} \cmidrule(lr){11-12} \cmidrule(lr){13-14}
Size & Model & nDCG & R@100 & nDCG & R@100 & nDCG & R@100 & nDCG & R@100 & nDCG & R@100 & nDCG & R@100 \\
\midrule
\multirow{3}{*}{17M} & \ettin & 38.8 & 55.4 & 29.2 & 70.8 & 49.9 & 64.5 & 38.9 & 83.9 & 47.4 & 63.1 & 34.0 & 78.6 \\
 & \Nzero & 38.1 & 55.5 & 28.9 & 70.7 & 49.1 & 64.5 & 35.2 & 79.3 & 46.2 & 62.1 & 33.4 & 77.0 \\
 & \Nfive & \orangetextbf{45.2} & \orangetextbf{62.3} & \orangetextbf{34.8} & \orangetextbf{81.3} & \orangetextbf{51.8} & \orangetextbf{67.0} & \orangetextbf{39.8} & \orangetextbf{86.4} & \orangetextbf{48.3} & \orangetextbf{64.6} & \orangetextbf{37.4} & \orangetextbf{84.3} \\
\cmidrule(lr){1-14}
\multirow{3}{*}{68M} & \ettin & 48.2 & 62.5 & 39.8 & 85.8 & 52.8 & 66.4 & \orangetextbf{43.8} & \orangetextbf{89.8} & 51.7 & 65.9 & \orangetextbf{41.7} & \orangetextbf{87.1} \\
 & \Nzero & 45.9 & 61.2 & 36.9 & 82.8 & 52.9 & 66.5 & 43.5 & 89.3 & 49.4 & 64.6 & 39.1 & 85.2 \\
 & \Nfive & \orangetextbf{48.8} & \orangetextbf{65.1} & \orangetextbf{40.1} & \orangetextbf{86.8} & \orangetextbf{53.0} & \orangetextbf{67.9} & 43.0 & 88.9 & 51.3 & \orangetextbf{66.3} & 40.2 & 86.9 \\
\cmidrule(lr){1-14}
\multirow{3}{*}{150M} & \ettin & 51.3 & 66.0 & 41.7 & 88.8 & 53.8 & 67.3 & 43.0 & 89.1 & \orangetextbf{54.1} & 67.6 & \orangetextbf{43.2} & \orangetextbf{89.8} \\
 & \Nzero & 50.0 & 64.9 & 40.8 & 87.0 & 55.6 & 68.6 & \orangetextbf{45.6} & \orangetextbf{91.3} & 54.0 & 67.7 & 42.6 & 88.7 \\
 & \Nfive & \orangetextbf{52.6} & \orangetextbf{67.8} & \orangetextbf{42.2} & \orangetextbf{89.1} & \orangetextbf{55.7} & \orangetextbf{69.4} & 44.1 & 90.6 & 53.0 & \orangetextbf{68.2} & 41.7 & 88.6 \\
\bottomrule
\end{tabular}
\end{adjustbox}
\end{table}
\paragraph{At Equal Compute Budget.}
% The most consistent effect of normalization is on recall: on \beirthirteen, \Nfive has a higher Recall@100 than \Nzero in all nine combinations of size and paradigm, by 0.5 to 6.8 points. Its nDCG@10 is higher in eight of the nine.
% Dense retrieval gains 7.1, 2.9 and 2.6 points at 17M, 68M and 150M.
% Multi-vector retrieval gains 3.7 points at 17M and 0.1 at the two larger sizes, and sparse retrieval gains 2.1 and 1.9 points at 17M and 68M and loses 1.1 at 150M, while having very similar recall.
% \msmarco follows very similar pattern:
% At 17M, \Nfive gains 4.0 to 5.9 points of nDCG@10 and 7.1 to 10.6 points of Recall@100 in the three paradigms, and it remains ahead on both metrics for dense retrieval at 68M and 150M and for sparse retrieval at 68M.
% It is lower than \Nzero for multi-vector retrieval at 68M and 150M and for sparse retrieval at 150M, by 0.5 to 1.5 points of nDCG@10 and 0.1 to 0.7 points of Recall@100.
% Dense retrieval is also the most regular on individual datasets: over the 14 \beir datasets and the three sizes, \Nfive has a higher Recall@100 in 38 of the 42 comparisons and a higher nDCG@10 in 34.
% Tables \ref{tab:beir-ndcg}, \ref{tab:beir-recall} show the detailed results on \beir, while figure \ref{fig:per_dataset_beir} shows the improvement of normalized models compared to the \Nzero and \ettin models for 17M sizes. Table \ref{tab:domains} (in Appendix) report results for additional benchmarks covering more diverse domains, we comment these results in Section \ref{sec:benchmarks}.
The most consistent effect of normalization is on recall: on \beirthirteen, \Nfive achieves a higher Recall@100 than \Nzero in all nine combinations of scale and paradigm, by 0.5 to 6.8 points, and a higher nDCG@10 in eight of the nine. Gains are largest at 17M and shrink with scale, at a rate that depends on model type. Dense retrieval benefits most and most steadily, gaining 7.1, 2.9, and 2.6 points of nDCG@10 at 17M, 68M, and 150M. Late interaction gains 2.7 points at 17M but only 0.1 at the two larger scales. Sparse retrieval gains 2.1 and 1.9 points at 17M and 68M and loses 1.0 at 150M, despite a slightly higher recall. \msmarco follows the same pattern. At 17M, \Nfive gains 4.0 to 5.9 points of nDCG@10 and 7.1 to 10.6 points of Recall@100 across the three paradigms. At larger scales, it remains ahead on both metrics for dense retrieval and for sparse retrieval at 68M, but falls behind \Nzero for late interaction at 68M and 150M and for sparse retrieval at 150M, by 0.5 to 1.5 points of nDCG@10 and 0.1 to 0.7 points of Recall@100. Dense retrieval is also the most consistent across individual datasets: over the 14 \beir
datasets and three scales, \Nfive has a higher Recall@100 in 38 of 42 comparisons and a higher nDCG@10 in 34. Per-dataset results are given in Tables~\ref{tab:beir-ndcg} and~\ref{tab:beir-recall}, and Figure~\ref{fig:per_dataset_beir} shows the gains of \Nfive over \Nzero and \ettin at 17M. We discuss results on additional domains (Table~\ref{tab:domains}) later on.

\paragraph{Is It Just More Text? Matching the Amount of Pretraining Tokens.}
Encoders in both settings are pretrained on the same number of tokens, but since
\Nfive sequences are shorter, the \Nfive encoder reads about 1.8 times more raw text. We test whether this explains the gains at 17M by pretraining an \Nzero encoder on 36B tokens instead of 20B, roughly matching the raw text read by the \Nfive encoder, and fine-tuning it as a dense retriever. On \beirthirteen, it reaches 38.4 nDCG@10 and 55.8 Recall@100, against 38.1 and 55.5 for the 20B \Nzero encoder and 45.2 and 62.3 for \Nfive. Matching the raw text thus adds only 0.3 points on both metrics, leaving a gap of 6.8 and 6.5 points in favor of normalization.

\paragraph{Larger Pretraining Budget.}
Our pretraining budget is small compared with those of public encoders, which raises the question of whether much longer pretraining on raw text would close the gap. The
\ettin encoders, pretrained on 20 to 100 times more tokens than ours, allow us to examine this. On \beirthirteen, our \Nzero encoders are within 2.3 points of \ettin in nDCG@10 in all nine settings: a much larger pretraining budget brings little to raw-text encoders on this benchmark, which also suggests that our \Nzero baselines are not undertrained. \Nfive encoders, in contrast, outperform \ettin in Recall@100 in all nine settings and in nDCG@10 in seven, by 0.6 to 6.4 points for dense retrieval and
0.2 to 1.9 points for late interaction. For sparse retrieval, \Nfive is ahead at 17M (+0.9) but behind at 68M and 150M ($-0.4$ and $-1.1$). The pattern holds on most other benchmarks (Table~\ref{tab:domains}). Together with the text-matched ablation above, these results show that the extra raw text \Nfive reads at an equal token budget does not explain its advantage over \Nzero.

\paragraph{Is It Just a Higher Masking Ratio? Matching the Masked Ratio of Text.}\label{sec:masking}
Both \Nzero and \Nfive encoders are pretrained with a masking ratio of 30\%. Since an \Nfive token covers about 1.8 times more raw text than an \Nzero token, however, the \Nfive encoder masks about 1.8 times more raw text per sequence. Recent work reports that higher masking ratios yield better backbones for retrieval, possibly by reducing anisotropy~\citep{wettig2023mask,park2026ultrabertlimitbertpretraining,ethayarajh2019contextual}. To test whether this explains the advantage of \Nfive, we pretrain a 17M \Nzero encoder with a masking ratio of 54\% ($1.8 \times 30\%$), matching the amount of raw text masked by \Nfive, and fine-tune it as a dense retriever with the same pipeline. On \beirthirteen, it reaches 38.8 nDCG@10 and 55.5 Recall@100: 0.7 points of nDCG@10 above the \Nzero encoder with 30\% masking, with no change in recall, but 6.4 points below \Nfive. Masking more text thus does not account for the advantage of normalization. 

\paragraph{Which Normalization Step Matters?}
We ablate the contribution of each normalization step on \beirthirteen, using the setup of Section~\ref{sec:setup}. We consider five cumulative normalization levels: \Nzero (raw text), \None (+ lowercasing), \Nthree (+ stemming), \Nfour (+ stopword removal), and \Nfive (+ punctuation removal). For each level, we pretrain and fine-tune \emph{dense} retrievers at 17M and 150M parameters (Table~\ref{tab:ablation-levels}). Lowercasing alone is particularly effective, adding 5.4 and 2.3 points of nDCG@10 at 17M and 150M, respectively. Stemming and stopword removal bring further clear gains in both nDCG@10 and Recall@100. Removing punctuation slightly lowers both metrics at 150M ($-0.8$ nDCG@10), but shortens sequences further: we experimentally verify that \Nfive encoding is 20\% faster than \Nfour.

\begin{table}[t]
\centering
\caption{Which Normalization Step Matters? 17M and 150M dense retrievers pretrained and fine-tuned at five levels of the normalization ladder, with the same recipe and token budget, averaged over the 13 \beir datasets other than \msmarco (nDCG@10 and Recall@100, $\times 100$). \Nzero: raw text; \None: surface normalization; \Nthree: \None with lexical rules and stemming; \Nfour: \Nthree without stopwords; \Nfive: \Nthree without punctuation and stopwords. \emph{Doc.\ tokens}: mean attended encoder tokens per document on \beirthirteen (512-token limit), with reduction relative to \Nzero. Shaded green: best level per row.}
\label{tab:ablation-levels}
\small
\setlength{\tabcolsep}{5pt}
\begin{NiceTabular}{ll rrrrr}
\CodeBefore
  % Optional: add \lknumband{2}{5}{7} (or col 6) to band one level across all 4 metric rows.
  \lkcolbest{2}{6}\lkcolbest{2}{7}
  \lkcolbest{3}{7}
  \lkcolbest{4}{6}
  \lkcolbest{5}{6}
  % Row 6 has text wider than 00.0, so fill the full cell instead of \lkcolbest{6}{7}:
  \tikz \fill[linkup-green!70, rounded corners=2pt]
        ([xshift=2pt,yshift=-1pt]6-|7) rectangle ([xshift=-2pt,yshift=1pt]7-|8);
\Body
\toprule
Size & Metric & \Nzero & \None & \Nthree & \Nfour & \Nfive \\
\midrule
\Block{2-1}{17M}  & nDCG@10    & 38.1 & 43.5 & 43.9 & 45.2 & 45.2 \\
                  & Recall@100 & 55.5 & 60.1 & 60.5 & 61.7 & 62.3 \\
\cmidrule(lr){1-7}
\Block{2-1}{150M} & nDCG@10    & 50.0 & 52.3 & 52.8 & 53.4 & 52.6 \\
                  & Recall@100 & 64.9 & 67.0 & 67.6 & 68.1 & 67.8 \\
\midrule
\Block[l]{1-2}{Doc.\ tokens (\beirthirteen)} & & 166.9 & 162.8\,($-2\%$) & 156.8\,($-6\%$) & 122.1\,($-27\%$) & 102.7\,($-38\%$) \\
\bottomrule
\end{NiceTabular}
\end{table}

\paragraph{Additional Benchmarks.}
\label{sec:benchmarks}
On the additional benchmarks of Table~\ref{tab:domains}, \Nfive achieves a higher recall than \Nzero in most comparisons, with \legalpincite as the main exception. On \brightpro, dense recall improves at every scale, but nDCG@10 differences have no consistent sign ($-0.7$, $+2.7$, and $-1.4$). On \cure, recall improves in all nine settings, and nDCG@10 increases by 4.0 to 9.4 points for dense retrieval and 1.1 to 3.5 for sparse retrieval, while it is about half a point lower for late interaction. The largest differences are on \ttragbench, with gains of 21.6
to 26.0 points for dense retrieval, 12.4 to 23.9 for late interaction, and 8.8 to 9.3 for sparse retrieval. Its financial reports have a median length of about 880 tokens with the \Nzero and \ettin tokenizers, well above the 512 token limit, whereas \Nfive sequences are 45\% shorter on average (Section~\ref{sec:intrinsic-results}). An \Nzero model thus encodes only slightly more than half of a typical report, while an \Nfive model encodes nearly all of it. We therefore attribute most of this gain to greater coverage rather than better representations.

\subsection{Efficiency Evaluation}
\label{sec:cost}

By construction, normalization shortens the encoder's input, which affects retrieval efficiency in several ways. We examine three. First, encoding: every paradigm runs the encoder on each document at indexing time and on each query at search time, so shorter inputs reduce this cost regardless of the representation produced. Second, late interaction, where the representation consists of one vector per token: fewer tokens also mean a smaller index and fewer vector pairs to score. Third, learned sparse retrieval, where the size of the representation is not tied to the number of input tokens but is determined by training; we therefore compare sparse models at an equal number of non-zero terms.

\begin{figure}[t]
  \centering
  \includegraphics[width=\textwidth]{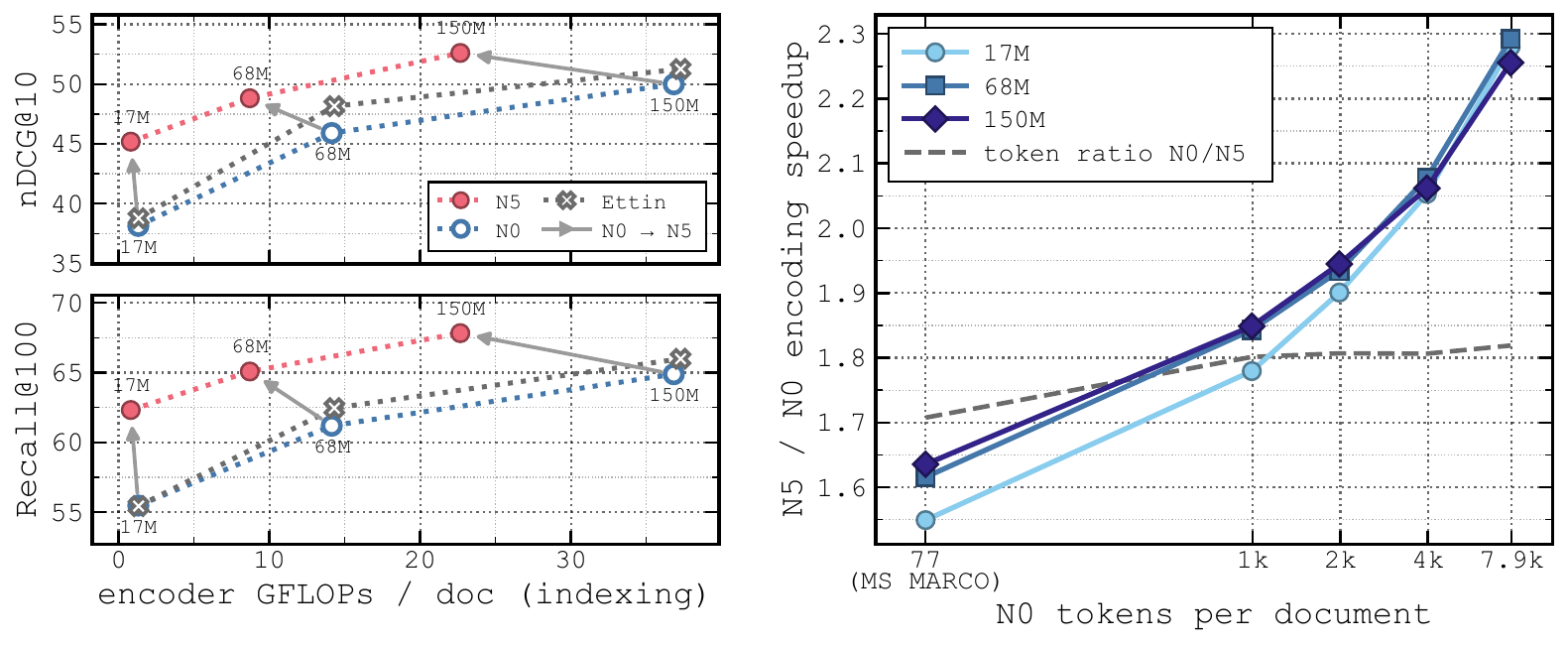}
  \caption{Encoding efficiency of normalized models. \textit{(Left)} nDCG@10 \textit{(Top)} and Recall@100 \textit{(Bottom)} of dense retrievers on \beirthirteen against encoder GFLOPs per document at indexing time. Arrows go from \Nzero to \Nfive at each scale; crosses denote \ettin. \textit{(Right)} Document encoding speedup of \Nfive over \Nzero for dense models as a function of document length, on \msmarco passages and truncated \mldren documents (H100, \texttt{bfloat16}, \texttt{torch.compile}, FlashAttention-2,
$\approx 2^{18}$ \Nzero tokens per batch, tokenization excluded). The dashed line shows the \Nzero/\Nfive token ratio, i.e., the speedup expected if cost were linear in length.}
  \label{fig:cost}
\end{figure}

\paragraph{Encoding Efficiency.}
Figure~\ref{fig:cost} (left) reports retrieval effectiveness on \beirthirteen against encoding cost, measured in encoder GFLOPs per document and estimated as
$2 \times \text{non-embedding parameters} \times \text{input tokens}$. At every scale, \Nfive strictly Pareto-dominates both \Nzero and \ettin: shorter sequences reduce indexing FLOPs by 38\% while raising nDCG@10 by 2.6 to 7.1 points and Recall@100 by 2.9 to 6.8 points. Normalization thus shifts the quality--compute Pareto frontier upward and to the left.

This FLOPs estimate is, however, a linear proxy: it ignores hardware overheads (memory bandwidth, kernel launches) and the quadratic attention term, which is negligible on short \beir passages but grows rapidly with document length. We therefore also measure wall-clock document encoding throughput on GPU across input lengths (Figure~\ref{fig:cost}, right). We time the dense encoders at all three scales on a single H100 (80\,GB) in \texttt{bfloat16}, with \texttt{torch.compile} and padding-free FlashAttention-2, excluding tokenization and host-to-device transfers. To cover short to long inputs, we use untruncated \msmarco passages (77 \Nzero tokens on average against 45 for \Nfive, a $1.71\times$ reduction) and English \mldr documents cut at word boundaries to about 1K, 2K, 4K, and 7.9K \Nzero tokens
(a $1.80$--$1.82\times$ reduction at \Nfive). At each length, both models encode the same texts in length-sorted batches of about $2^{18}$ \Nzero tokens (from 4{,}096 documents on \msmarco down to 32 at 7.9K tokens); each point uses 16 batches, and we report the median over 5 interleaved runs.

On \msmarco passages, \Nfive encodes about $1.6\times$ more documents per second than \Nzero at every scale. The speedup grows with length, matching the token reduction at 1K tokens ($1.8\times$) and exceeding it beyond, up to $2.3\times$ at 7.9K tokens. This super-linear gain comes from the global attention layers, whose quadratic cost accounts for a growing share of runtime as sequences lengthen. The three scales follow the same trend: the 17M encoder gains slightly less on short inputs and catches up with the larger ones on long documents. Normalization thus substantially speeds up the indexing of large collections, whereas query encoding gains little, as queries are already very short (7.7 \Nfive tokens against 10.0 for \Nzero on \msmarco).

\begin{figure}[t]
  \centering
  \includegraphics[width=\textwidth]{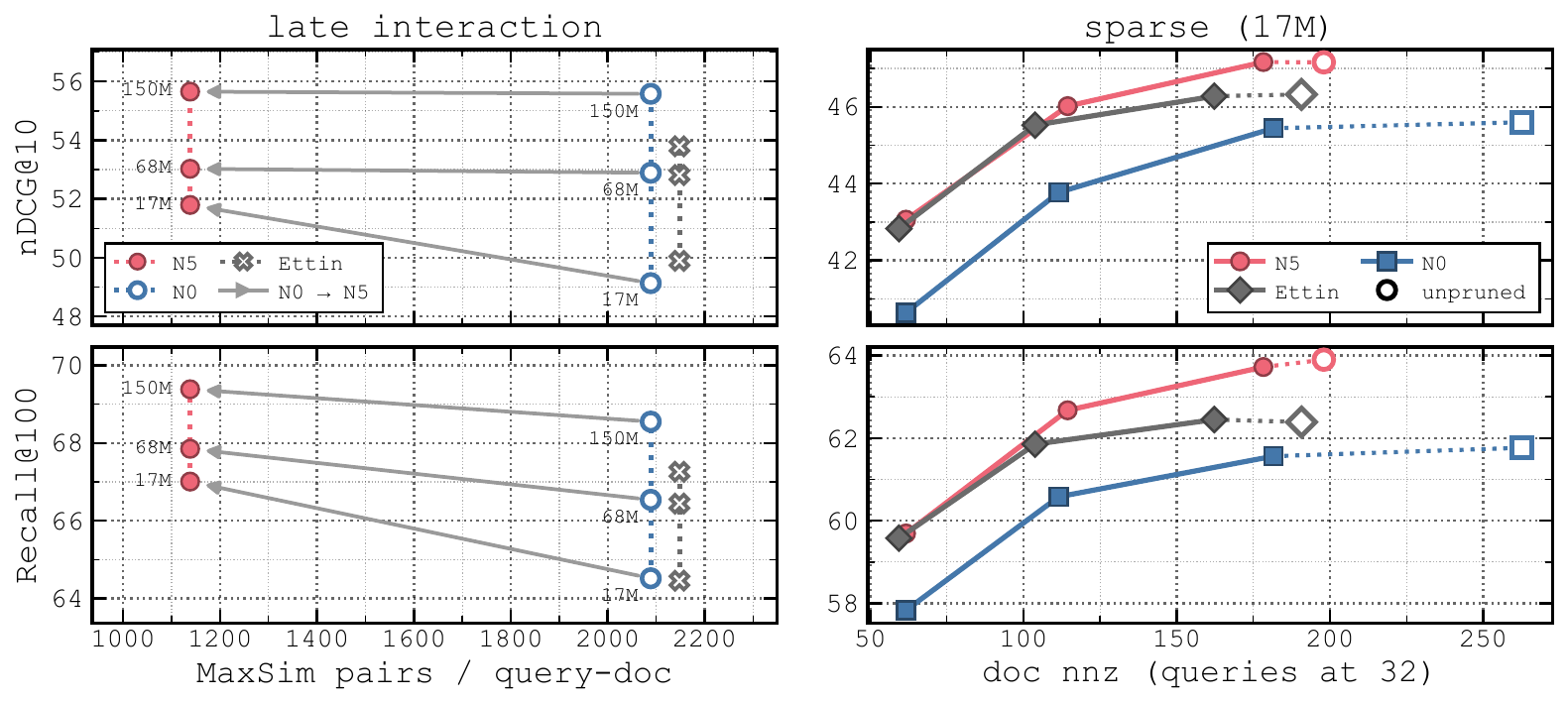}
  \caption{Retrieval efficiency on \beirthirteen: nDCG@10 \textit{(Top)} and Recall@100 \textit{(Bottom)}. \textit{(Left)} Late-interaction retrievers against the number of MaxSim vector pairs scored per query--document pair. Arrows go from \Nzero to \Nfive at each scale; crosses denote \ettin. \textit{(Right)} 17M sparse retrievers against the number of non-zero terms per document, averaged over the 13 datasets. All sparse models are trained with a FLOPS regularization weight of $3\times10^{-2}$ (with output folding for \ettin, its best configuration). Query vectors are pruned to their 32 largest weights, and retrieval is exact.}
  \label{fig:sparse-pareto}
\end{figure}

\paragraph{Fewer Tokens Make Late Interaction Retrieval Cheaper.}
A late-interaction encoder keeps one vector per input token, so the length of the input also sets the size of the index and the cost of vector retrieval.
An \Nfive index stores 25\% fewer vectors than an \Nzero one (97 against 130 per document at 68M and 150M); the reduction is smaller than for encoder tokens because punctuation vectors are already dropped for every backbone and because documents are truncated to 300 tokens.
With fewer vectors on both sides, MaxSim scores 45\% fewer query--document vector pairs.
Here too the saving comes with better quality: at every size, \Nfive is at least as accurate as \Nzero and \ettin, and the gap is largest at 17M, where \Nfive is ahead of \Nzero by 2.7 points of nDCG@10 and 2.5 points of Recall@100 (Figure~\ref{fig:sparse-pareto}, left).

\begin{figure}[t]
  \centering
  \includegraphics[width=\textwidth]{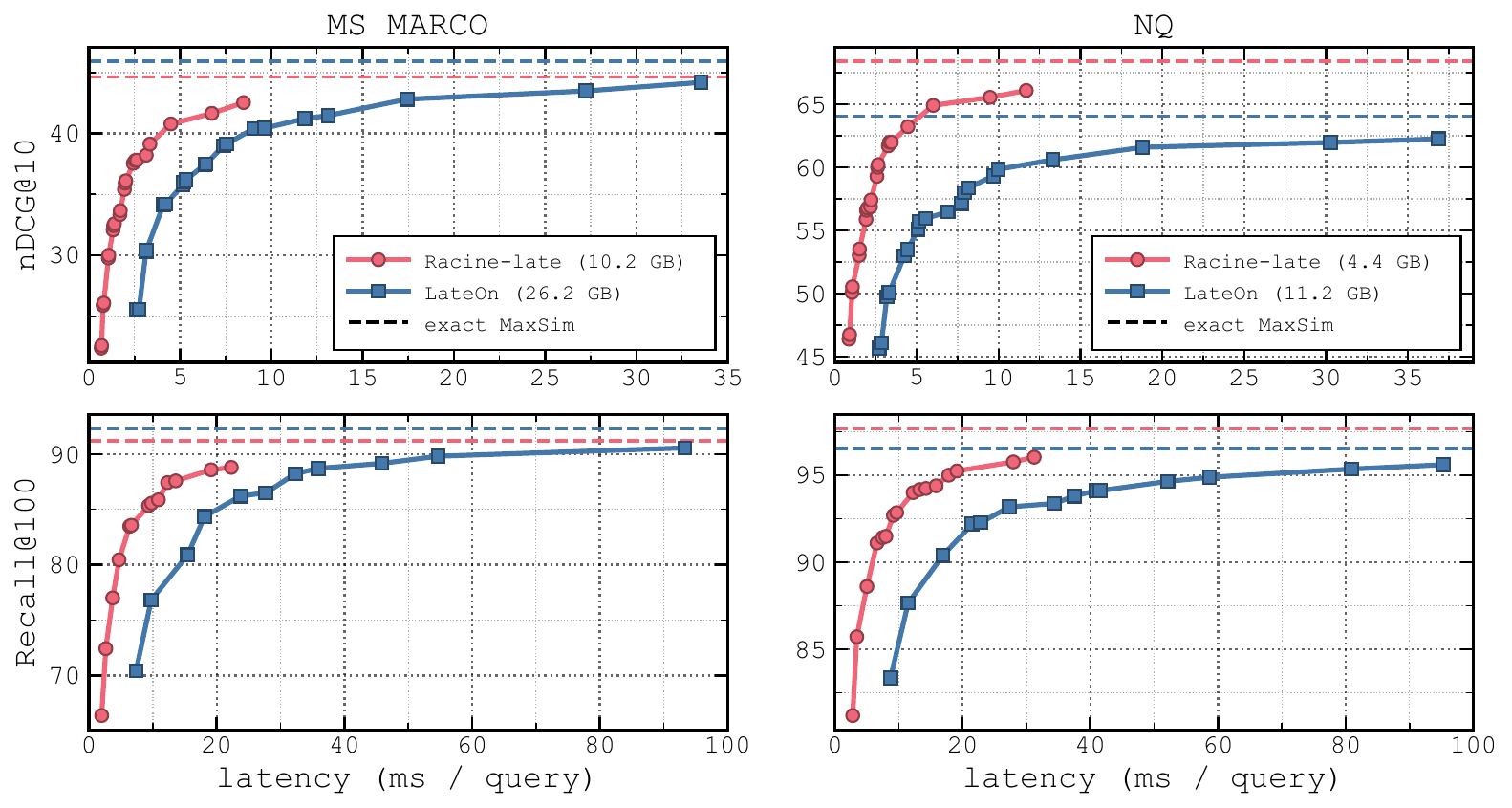}
  \caption{End-to-end late-interaction retrieval efficiency with Tachiom (single-thread CPU latency per query) for \racinelate (64-dim) and \lateon (128-dim) on \msmarco \textit{(Left)} and \nq \textit{(Right)}, for nDCG@10 at $k=10$ \textit{(Top)} and Recall@100 at $k=100$ \textit{(Bottom)}.
  Solid curves trace the latency--quality Pareto frontier over the search grid; dashed lines show exact MaxSim on the same stored vectors; legend reports index size on disk.}
  \label{fig:tachiom}
\end{figure}

To measure how these savings translate to end-to-end approximate retrieval latency and index footprint on CPU, Figure~\ref{fig:tachiom} benchmarks our final scaled-up late-interaction model \racinelate (64-dim, see Section~\ref{sec::scaling}) against \lateon (128-dim) using Tachiom~\citep{martinico2026tachiom} on \msmarco and \nq at $k=10$ (nDCG@10) and $k=100$ (Recall@100).
All searches run single-threaded on an exclusive dual-socket Intel Xeon node (2.80\,GHz, 16 physical cores / 32 threads, AVX-512, 125\,GiB RAM), with queries truncated to 32 tokens and documents to 300.
Combining shorter normalized token sequences with 64-dimensional vectors shrinks the index on disk by 61\% on both collections ($10.2$ vs.\ $26.2$\,GB on \msmarco; $4.4$ vs.\ $11.2$\,GB on \nq).
Crucially, \racinelate remains markedly faster even on \msmarco---where \lateon attains a slightly higher exact-MaxSim ceiling ($45.9$ vs.\ $44.6$ nDCG@10)---running $2.0$--$2.3\times$ faster at $k=10$ and $1.9$--$3.1\times$ faster at $k=100$ across the shared effectiveness range.
On \nq, \racinelate dominates on both axes, achieving $2.9$--$8.8\times$ lower latency at $k=10$ and $2.7$--$3.9\times$ at $k=100$ while raising exact-MaxSim nDCG@10 from $64.0$ to $68.4$.

\paragraph{Learned Sparse Retrieval at Matched Sparsity.}
In learned sparse retrieval, efficiency depends on the number of non-zero entries per vector, typically controlled via regularization terms in the training loss~\citep{formal2021splade}.
A model can achieve strong retrieval accuracy simply by activating many terms---for example, Lion-SP-1B~\citep{zeng2025lion} averages over 1{,}800 non-zero entries per document on \beir~\citep{xie2026adasparse}---at the cost of much larger inverted indexes and higher search latency.
To ensure a proper efficiency-effectiveness comparison between sparse models, we compare \Nfive, \Nzero, and \ettin at different document pruning ratios. We report the results of our comparison in Figure~\ref{fig:sparse-pareto} (right). At every cap, \Nfive is ahead of \ettin by 0.6 to 1.0 points of nDCG@10 and 0.6 to 1.1 points of Recall@100, and ahead of \Nzero by 1.8 to 2.5 and 1.9 to 2.1 points. Without pruning, \Nfive is also the sparsest model, with 198 non-zeros per document against 228 for \ettin and 262 for \Nzero.

\begin{figure}[t]
  \centering
  \includegraphics[width=\textwidth]{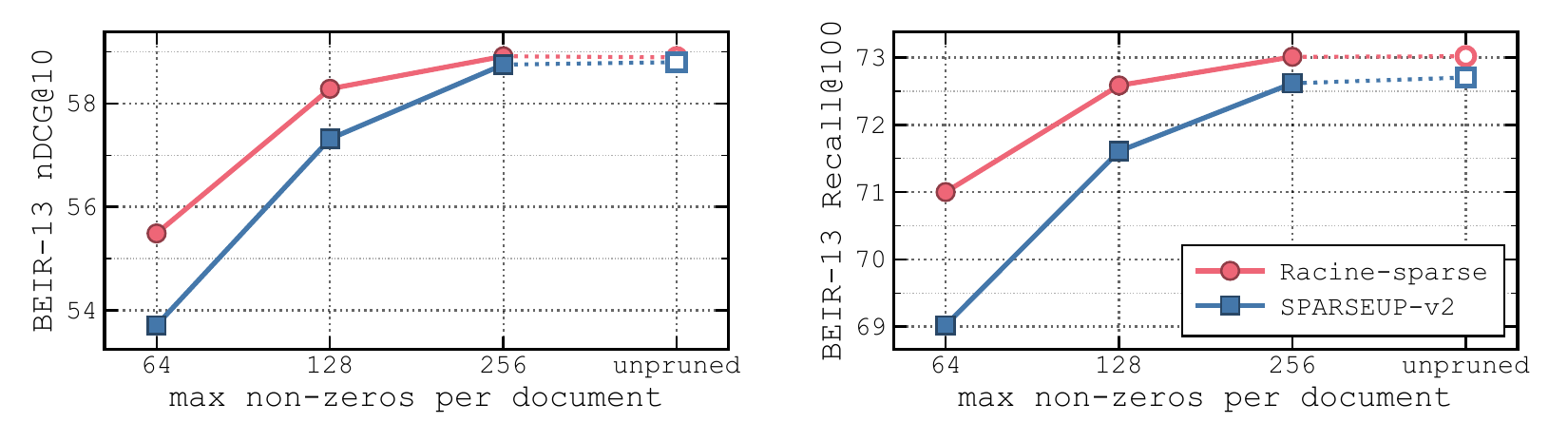}
  \caption{\racinesparse and \sparseupvtwo on \beirthirteen under document pruning: nDCG@10 \textit{(Left)} and Recall@100 \textit{(Right)} against the maximum number of non-zero terms kept per document. Hollow markers denote unpruned document vectors. Query vectors are pruned to their 64 largest weights.}
  \label{fig:racine-sparseup-pruning}
\end{figure}

Finally, we compare our final scaled-up \racinesparse model (Section~\ref{sec::scaling}) with \sparseupvtwo~\citep{formal2026sparseupbetterrecipestraining}, a state-of-the-art 150M-parameter learned sparse model that is also trained with Matryoshka-style training~\citep{kusupati2022matryoshka}. Figure~\ref{fig:racine-sparseup-pruning} shows the same Pareto-front comparison on \beirthirteen, where \racinesparse outperforms \sparseupvtwo at every document pruning level. Interestingly, \racinesparse yields remarkable effectiveness (55.5/58.3 nDCG@10) at 64/128, which are operating points particularly suited for very large-scale collections. 

\subsection{Qualitative Analysis}
\label{sec:qualitative}

To see what drives the aggregate gains and regressions of \Nfive, we compare per-query nDCG@10 between \Nzero and \Nfive for the 150M dense and late-interaction models across the 33{,}234 queries of \beirthirteen. Counting queries that shift by at least 0.50 nDCG@10, \Nfive yields 1{,}596 large gains against 1{,}437 large losses for dense retrieval, and 784 against 1{,}071 for late-interaction retrieval; 239 gains and 332 losses occur on the same queries in both paradigms (Appendix~\ref{app:qualitative}, Figure~\ref{fig:qual-flips} and Table~\ref{tab:qual-examples}).
Inspecting these joint flips reveals two symmetric mechanisms.

\paragraph{Where \Nfive Helps: Surface Mismatches.}
The clearest gains occur when case, diacritics, punctuation, or morphology split a query term under \Nzero so that it shares few or no tokens with the relevant document.
All-caps queries illustrate the cost of case sensitivity: \Nzero splits common words
into short pieces, turning \textit{SUCCESSFUL} into \tok{SU}\tok{CC}\tok{ES}\tok{SF}\tok{UL}
on Quora, and encoding a 26-word all-caps HotpotQA query into 55 tokens against 18 at \Nfive. In both cases, the \Nzero models miss the relevant document, while \Nfive
ranks it first.
The same mechanism explains the large dense gain on \nq (+13.6 points of nDCG@10, with 18.5\% of queries gaining at least 0.50). \nq queries are lowercase, so \Nzero fragments proper nouns that appear capitalized in Wikipedia, such as \textit{kremlin}
(\tok{k}\tok{rem}\tok{lin}) or \textit{habsburg} (\tok{hab}\tok{s}\tok{burg}). Late interaction often recovers from these splits through token-level MaxSim, with only 6.2\% of \nq queries gaining at least 0.50, whereas single-vector dense retrieval does
not. The remaining gains shared by both paradigms come from accent folding (\textit{Edouard Seguin} matching \textit{\'Edouard S\'eguin} on FEVER), punctuation and hyphen normalization (\textit{shelf life} matching \textit{shelf-life} on \nfcorpus), and stemming (\textit{autoimmune} and \textit{autoimmunity} both mapping to
\tok{autoimmun} on \scifact).

\paragraph{Where \Nfive Fails: Loss of Lexical Cues.}
Regressions shared by both paradigms fall into three failure modes, each a direct consequence of lossy normalization:
\begin{itemize}[leftmargin=*,itemsep=2pt,topsep=2pt,label=\textbullet]
  \item {\bf Stopwords that are content words.} Removing stopwords deletes the target entity or noun itself: \textit{``when did the second it movie come out''} loses \textit{it} on \nq (rank~$1 \rightarrow {>}1000$ in both paradigms), \textit{``creation of my will''} loses \textit{will} on \fiqa (rank~$1/2 \rightarrow 80/72$), and hyphen splitting combined with stopword removal reduces the nightclub name \textit{G-A-Y} to \texttt{g y} on HotpotQA.
  \item {\bf Erased title and proper-noun markers.} Dropping articles, quotation marks, and capitalization turns named works into generic phrases, driving losses on FEVER and HotpotQA: \textit{``The Office (US) is about science''} becomes \texttt{offic us about scienc} and retrieves the Department of Energy's \textit{Office of Science} in both paradigms; \textit{``The Hit stopped shooting in 1985''} retrieves anti-violence campaigns; \textit{``The Parasite''} collapses into \texttt{parasit} and retrieves \textit{Parasitic number}.
  \item {\bf Conflated syntax and word senses.} On Quora (231 joint large losses), removing function words and stemming blurs duplicate-question phrasing: \textit{``How useful are Khan Academy's courses?''} becomes \texttt{how use khan academi cours}, conflating \textit{useful} with \textit{use}, and \textit{``What does it feel like to be a criminal?''} drops \textit{to be a} and stems \textit{criminal}\normto\texttt{crimin}, retrieving questions about being murdered or serving on a jury.
\end{itemize}
Because late-interaction models already resolve many \Nzero subword splits via MaxSim, they gain less from casefolding than dense models while paying the full cost of these discarded surface cues, which explains why \Nfive lags \Nzero for 150M late-interaction retrieval on HotpotQA ($-3.4$) and \fiqa ($-2.5$)---while still gaining on other datasets.

\paragraph{Natural Questions: The Case for Lowercasing.}
Natural Questions shows one of the largest per-dataset gains from normalization, and it also has a pronounced casing asymmetry: its queries are lowercase, whereas its Wikipedia corpus is cased. To separate this test-time mismatch from the benefit of training on normalized text, we re-evaluate our 150M dense \Nzero retriever on \nq with queries and documents lowercased at inference, and compare it with a 150M dense \None retriever trained end to end on lowercased text. Lowercasing the inputs of \Nzero at test time alone raises  nDCG@10 from 43.4 to 52.5 (+9.1) and Recall@100 from 81.5 to 89.7 (+8.2), about two-thirds of the nDCG@10 gap between \Nzero and \None. \None still adds a further 4.9 points of nDCG@10 (57.4) and 2.1 points of Recall@100 (91.8) over lowercased \Nzero. Test-time lowercasing removes the mismatch between queries and documents, but it feeds a cased encoder all-lowercase text it rarely saw during training, and it leaves its vocabulary split across case variants. Building
normalization into the tokenizer and pretraining recovers the remaining third of the gain.

\begin{takeaway}

On \beirthirteen, \Nfive improves Recall@100 over both \Nzero and \ettin in all nine settings (17M, 68M, and 150M parameters, each with dense, late-interaction, and sparse retrievers), and improves nDCG@10 in most of them. The gap narrows as the backbone grows, likely because larger models have the capacity to absorb surface variation in raw text. Normalization also makes encoders more efficient by construction: they encode the same documents with 1.8 times fewer tokens, which reduces indexing cost, index size for late interaction, and latency. More broadly, our results suggest that design debt is real and can be paid off. Normalization is only one of the choices that retrieval inherits from general-purpose encoders, and we hope this work encourages revisiting the others, from pretraining data and objectives to architecture, with retrieval in mind.
\end{takeaway}

\section{What If We Apply the Full Training Recipe?}\label{sec::scaling}

The pipeline of Section~\ref{sec:results} enables controlled comparisons at a modest compute budget, but it omits several stages that state-of-the-art retrievers such as \denseon, \lateon, and \sparseupvtwo rely on: extended MLM pretraining, large-scale contrastive pretraining, and fine-tuning with cross-encoder distillation. In this section, we apply this full recipe to two normalized encoders, which we call \racine, and evaluate whether the gains of normalization hold for strong, production-grade retrievers.

\subsection{Final Training Recipe}

We first extend the MLM pretraining of our 17M and 150M backbones on the same data mixture to 520B tokens and extend the context window to 2048 tokens---which corresponds to around 3800 \modernbert tokens---then fine-tune them as dense, late-interaction, and sparse retrievers with the two-stage pipeline of \denseon, \lateon, and \sparseupvtwo.

\paragraph{Contrastive Pretraining.} We train on 665M weakly supervised English
pairs,\footnote{\url{https://huggingface.co/datasets/lightonai/embeddings-pre-training-curated}} mostly document titles paired with their passages, using an InfoNCE loss \citep{oord2018cpc} with in-batch negatives. We rely on GradCache~\cite{gao-etal-2021-scaling} with a batch size of 16K. We report hyperparameters in Table~\ref{tab:cpt-hparams}.

\paragraph{Supervised Fine-Tuning.}  We build and release\footnote{\url{https://huggingface.co/datasets/Linkup-Platform/racine-fine-tuning-filtered}} a fine-tuning set of 1.87M pairs from 10
public retrieval datasets, following \citet{sourty2026denseonlateonfullyopen}. We mine 2{,}048 hard negatives per query with a 150M \racine late-interaction model fine-tuned only on the English \denseon/\lateon
data\footnote{\url{https://huggingface.co/datasets/lightonai/embeddings-fine-tuning}} (second row in Table~\ref{tab:racine-late-ablation}). Following NV-Retriever~\citep{moreira2025nvretriever}, we filter likely false
negatives by keeping the top-15 negative passages $d^-$ such that $s(q, d^-) < 0.999\times s(q, d^+)$, where $s$ is the MaxSim score normalized by query length. We then score the remaining pairs with the zerank-2
cross-encoder~\citep{pipitone2025zeloeloinspiredtrainingmethod}\footnote{\url{https://huggingface.co/zeroentropy/zerank-2-reranker}} and train with a combination of InfoNCE, using in-batch negatives and 7 hard
negatives sampled from the top-15, and KL distillation from the cross-encoder scores. To support long documents and long queries, we extend the fine-tuning context to 8{,}192 tokens and add 20K long-query \stackexchange pairs selected from the contrastive pretraining data. We call the resulting models \racine and compare them with state-of-the-art
retrievers of similar size.

\paragraph{Recipe Ablation.} Table~\ref{tab:racine-late-ablation} ablates each component of our fine-tuning recipe
for \racinelate on five benchmarks covering distinct retrieval regimes: broad
generalization (\beirfifteen), lexical and factoid matching (\miraclen),
reasoning-intensive retrieval (\brightpro), long technical queries (\freshstack), and
long-document retrieval (\mldren). All variants are fine-tuned from the same
contrastively pretrained checkpoint.

Trained on the \lateon fine-tuning data, \racinelate already outperforms \lateon on \beirfifteen (+0.7 nDCG@10) but trails it on the other four benchmarks. This is not unexpected: although both models have the same number of parameters,
\racinelate uses 64-dimensional token vectors, half the dimension of \lateon, and about 25\% fewer vectors per document, which substantially reduces the representation budget for late interaction. Re-mining hard negatives with this checkpoint and adding \miracl and \mldr training pairs improves \beirfifteen (+0.4), \miraclen (+1.9), \freshstack (+2.5), and especially \mldren (+5.7, to 73.1), at the cost of a slight drop on \brightpro (39.4). Adding KL distillation from zerank-2 brings the largest gain on \brightpro (+5.7, to 45.1), likely because soft cross-encoder scores offer finer-grained supervision for complex relevance judgments. It also improves \beirfifteen (+0.6, to 58.8), \miraclen (+1.7, to 65.1), and \mldren (+1.8, to 74.9), possibly by mitigating remaining false negatives, but leaves \freshstack unchanged (23.9). Finally, adding the 20K \stackexchange long-query pairs raises \freshstack by 6.1 points to 30.0, 5.0 points above \lateon, while keeping the other benchmarks stable. The full recipe thus outperforms \lateon on all five benchmarks despite a much smaller token-vector footprint. 

\begin{table}[h]
\centering
\caption{Ablation of the fine-tuning recipe for \racinelate. The \lateon results differ from those in Table~\ref{tab:offshelf} because we
re-evaluate it with the full 8K-token context. Each row adds one component to the previous one. \emph{Base}: contrastive pretraining and fine-tuning
on the \lateon data. \emph{LI-mined negatives}: hard negatives re-mined with the base
checkpoint, plus \miracl and \mldr training pairs. \emph{KL distillation}: distillation
from the zerank-2 cross-encoder. \emph{Long-query extension}: 20K additional
StackExchange long-query pairs. All models are evaluated with a maximum input length
of 8{,}192 tokens. Scores are nDCG@10, except for \freshstack ($\alpha$-nDCG@10,
averaged over 5 topics). \brightpro scores are averaged over 7 domains.}
\label{tab:racine-late-ablation}
\small
\setlength{\tabcolsep}{3.5pt}
\begin{NiceTabular}{l r r r r r r}
\toprule
Model & \beirfifteen & \miraclen & \brightpro & \freshstack & \mldren &  \\
\midrule
\lateon                            & 57.1 & 64.3 & 42.9 & 25.0 & 71.6 &  \\
\midrule
\racinelate base             & 57.8 & 61.5 & 40.0 & 21.4 & 67.4 &  \\
\quad +\,LI-mined negatives                & 58.2 & 63.4 & 39.4 & 23.9 & 73.1 &  \\
\quad +\,KL distillation                   & 58.8 & 65.1 & 45.1 & 23.9 & 74.9 &  \\
\quad +\,Long query extension   & 58.7 & 65.2 & 44.3 & 30.0 & 74.4 &  \\
\bottomrule
\end{NiceTabular}
\end{table}

\subsection{Retrieval Quality vs.\ Encoding Compute}

\begin{figure}
    \centering
    \includegraphics[width=1.0\linewidth]{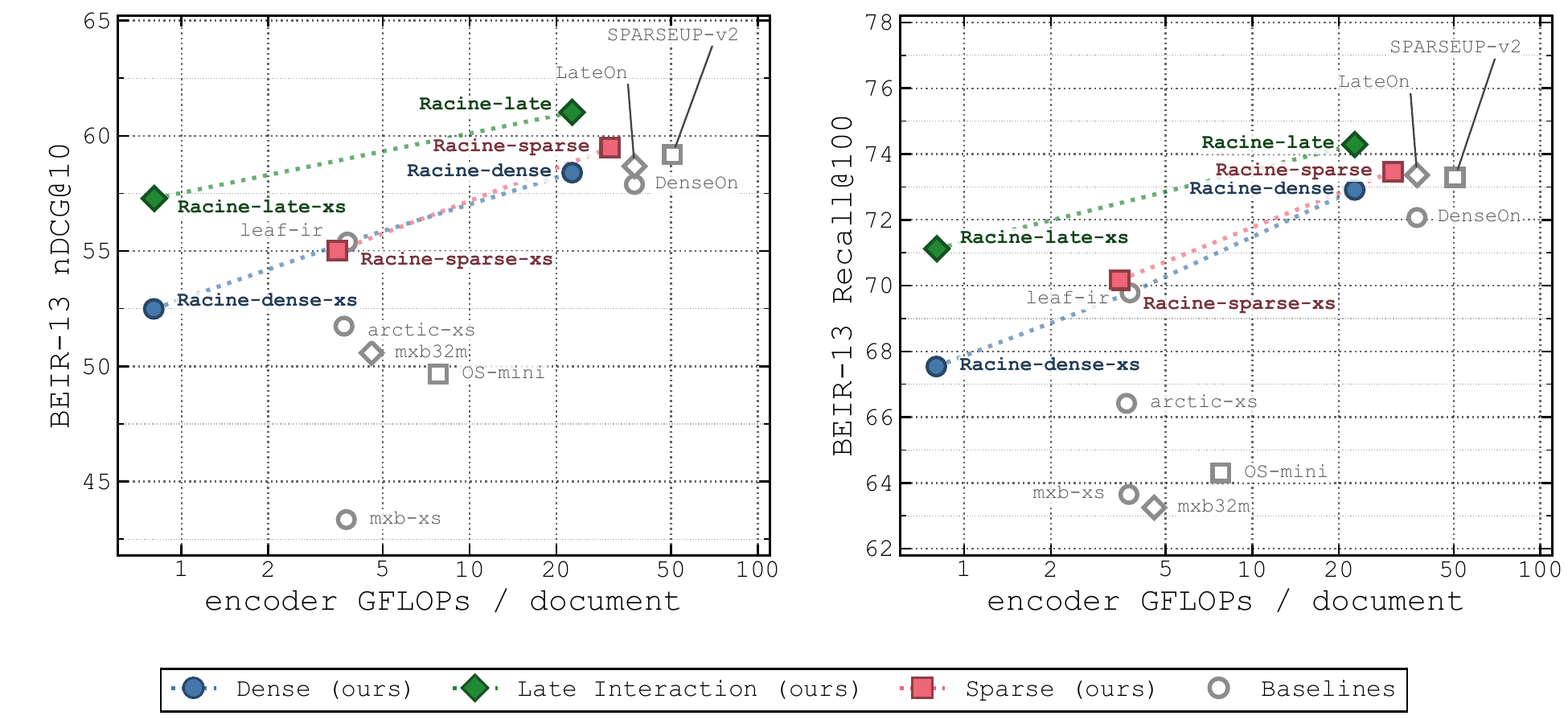}
    \caption{nDCG@10 \textit{(Left)} and Recall@100 \textit{(Right)} on \beirthirteen against document
encoding compute (GFLOPs per document, log scale), estimated as
$2 \cdot P_{\mathrm{eff}} \cdot \bar{L}_{\mathrm{doc}}$, where $P_{\mathrm{eff}}$
includes the MLM head for sparse models and $\bar{L}_{\mathrm{doc}}$ is the average
\beirthirteen document length after truncation to 512 tokens. Colored filled markers are
\racine models (17M and 150M), gray hollow markers are baselines, and dotted lines
show the Pareto frontier of each paradigm. At equal architecture (150M), shorter
normalized sequences reduce encoding compute by $1.66\times$ while matching or
improving effectiveness across dense, sparse, and late-interaction retrieval.}
    \label{fig:pareto}
\end{figure}

Figure~\ref{fig:pareto} compares retrieval effectiveness with encoding compute on
\beirthirteen. Rather than plotting effectiveness against the number of active
parameters, we measure encoding cost in forward GFLOPs per document, averaged over
the benchmark. Active parameters reflect compute \emph{per token}, which is a
reasonable proxy for encoding cost only when models use similar tokenizers; it
therefore underestimates the efficiency of models whose tokenizers compress text
more. Since our tokenizers produce about 40\% fewer tokens than the \modernbert
tokenizer on \beirthirteen documents (Section~\ref{sec:cost}), models with the same number of
active parameters can differ substantially in per-document compute. GFLOPs per
document jointly account for sequence length, attention variants (full vs.\
sliding-window), and paradigm-specific output layers, such as the $d \times V$
vocabulary projection of learned sparse models. This places dense, late-interaction,
and sparse models on a single, hardware-independent compute axis.

\paragraph{Beyond \beir.}
We compare our \racine models with state-of-the-art open-weight retrievers on a broad
set of benchmarks beyond \beir, covering medical retrieval
(\cureen~\citep{sheikh2025cure}), legal retrieval
(\legalpincite~\citep{rampisela-etal-2026-legalpincite}), financial retrieval
(\finqa~\citep{chen2021finqa} and \financebench~\citep{islam2023financebench}), long
documents (\mldr~\citep{chen2024m3}), technical documentation
(\freshstack~\citep{thakur2026freshstack}), community forums (\lotte Forum and
Search~\citep{santhanam2022colbertv2}), factoid matching
(\miracl~\citep{zhang2023miracl}), lexical matching (\limitbench~\citep{weller2025limit}),
reasoning-intensive retrieval (\brightpro~\citep{zhao2026brightpro}, built on
\bright~\citep{su2025bright}), and entity-set retrieval
(\relever~\citep{stolov2026similarassertedreleverbenchmark}).
    
At the 150M scale (Table~\ref{tab:offshelf}), we compare \racinedense, \racinelate,
and \racinesparse with leading models of at most 150M parameters in each paradigm: \denseon,\footnote{\url{https://huggingface.co/lightonai/DenseOn}}
\lateon,\footnote{\url{https://huggingface.co/lightonai/LateOn}} and
\sparseupvtwo.\footnote{\url{https://huggingface.co/Linkup-Platform/linkup-sparseup-embed-v2}}
We report effectiveness along with non-embedding parameter count and output dimension. At the 17M scale (Table~\ref{tab:offshelf-small}), we compare our compact
\racine models with public small retrievers: the dense \textsc{mdbr-leaf-ir},\footnote{\url{https://huggingface.co/MongoDB/mdbr-leaf-ir}} \textsc{snowflake-arctic-embed-xs},\footnote{\url{https://huggingface.co/Snowflake/snowflake-arctic-embed-xs}} and \textsc{mxbai-embed-xsmall-v1},\footnote{\url{https://huggingface.co/mixedbread-ai/mxbai-embed-xsmall-v1}}
the sparse \textsc{opensearch-sparse-v2-mini},\footnote{\url{https://huggingface.co/opensearch-project/opensearch-neural-sparse-encoding-doc-v2-mini}}
and the late-interaction \textsc{mxbai-edge-colbert-v0-32m}.\footnote{\url{https://huggingface.co/mixedbread-ai/mxbai-edge-colbert-v0-32m}}

\paragraph{Results.}
% Across the full evaluation suite, \textsc{Racine} models consistently outperform comparably sized baselines across paradigms despite using less tokens (Tables~\ref{tab:offshelf} and~\ref{tab:offshelf-small}).

% At the 150M scale, \textsc{Racine-late} achieves the best score on 17 of 26 metrics despite using half the token embedding dimension of \textsc{LateOn} (64 vs.\ 128), with especially large gains on domain-specific, long-context, and relation-evidence retrieval---including CURE-en (+6.6 nDCG@10 over \textsc{LateOn}), Finance (+20.5), RELEVER (+15.4), FreshStack (+5.5 $\alpha$-nDCG@10), and MLDR-en (+2.8). Within dense, \textsc{Racine-dense} matches \textsc{DenseOn} on BEIR-15 (56.2) while achieving a better recall@100 and substantially improving on CURE-en (+6.9), Finance (+11.3), RELEVER (+8.8), BRIGHT-Pro (+10.4), and MLDR-en (+7.4)

% The same pattern holds in the smallest models (\ref{tab:offshelf-small}): despite having only 4.0M active parameters (roughly $3\times$ fewer than the 10.6--13.5M baselines), the \textsc{Racine-xs} family leads on 19 of 26 metrics, with \textsc{Racine-late-xs} leading on BEIR-15 (54.8), CURE-en (59.7), Legal (56.2), Finance (76.3), RELEVER (36.1), MIRACL-en (60.6), and MLDR-en (72.7), and \textsc{Racine-sparse-xs} achieving the strongest results on FreshStack (23.3 $\alpha$-nDCG@10) and BRIGHT-Pro R@100 (68.5); only LoTTE (\textsc{leaf-ir}/\textsc{mxb-xs}). 

Across the full evaluation suite, \textsc{Racine} models outperform comparably sized baselines on most benchmarks and in all three paradigms, despite processing fewer tokens (Tables~\ref{tab:offshelf} and~\ref{tab:offshelf-small}).

At the 150M scale, \racinelate outperforms \lateon on 18 of 25 metrics despite using token vectors of half the dimension (64 vs.\ 128). Its largest gains are on domain-specific, long-context, and entity-set retrieval: \cure (+6.6 nDCG@10), Finance (+20.5), \relever (+15.4), \freshstack (+5.5 $\alpha$-nDCG@10),
and \mldr (+2.8). Among dense models, \racinedense matches \denseon on
\beirfifteen nDCG@10 (56.2) with a higher Recall@100, and substantially improves on \cure (+6.9), Finance (+11.3), \relever (+8.8), \brightpro (+10.4), and \mldr (+7.4). \racinesparse shows a similar but weaker pattern. Compared with \sparseupvtwo, it improves on \freshstack (+3.5) and \relever (+7.3), but trails on \brightpro ($-7.5$) and \mldr ($-9.1$). As normalization changes which surface distinctions a model can represent, some tasks benefit substantially while others lose. Moreover,
\racinesparse is more efficient by construction, requiring around $2.1\times$ fewer retrieval FLOPS than \sparseupvtwo at a comparable number of non-zero terms. 

The same pattern holds at the smallest scale (Table~\ref{tab:offshelf-small}). With only 4.0M non-embedding parameters, about $3\times$ fewer than the baselines
(10.6--13.5M), the \textsc{Racine}-xs models lead on 18 of 25 metrics.
\racinelate-xs is best on \beirfifteen (54.8), \cure (59.7), \legalpincite (56.2), Finance (76.3), \relever (36.1), \miracl (60.6), and \mldr (72.7), and
\racinesparse-xs on \freshstack (23.3 $\alpha$-nDCG@10) and \brightpro Recall@100 (68.5). The baselines lead only on three of the four \lotte metrics (\textsc{mdbr-leaf-ir} and
\textsc{mxbai-embed-xsmall-v1}), and on \brightpro nDCG@10 and \limitbench (\textsc{mxbai-edge-colbert-v0-32m}).

\begin{table}[t]
\centering
\caption{Retrieval results of the \racine 150M-parameter models, compared with state-of-the-art baselines ($\le$150M parameters). \beirfifteen: mean of the 15 public \beir datasets. \cureen: mean of the 10 English CUREv1 splits. Legal: \legalpincitepar~\cite{rampisela-etal-2026-legalpincite}, paragraph-level retrieval on CJEU data. Finance: mean of \finqa and \financebench (\mteb). \relever: relation evidence retrieval~\cite{stolov2026similarassertedreleverbenchmark}. \brightpro: mean of its 7 StackExchange domains. \lotte-F/S: Forum and Search query sets. \freshstack: mean of its 5 domains. \miraclen: English subset of MIRACLRetrievalHardNegatives (\mteb). \mldren: English test set of MultiLongDocRetrieval (\mteb). \limitbench: full corpus. For sparse models we report $\texttt{FLOPS} = \sum_j P(q_j \neq 0)\,P(d_j \neq 0)$ as a proxy for sparse retrieval efficiency, computed on 6,000 documents and 1,271 queries sampled from \scifact, \nfcorpus, and \fiqa. Within each class, the best value per row is in bold; \racine columns are marked in green. R@$k$: Recall@$k$.}
\label{tab:offshelf}
\small
\setlength{\tabcolsep}{4pt}
\begin{NiceTabular}{ll rr rr rr}
\CodeBefore
  \lknumband{5}{29}{4}
  \lknumband{5}{29}{6}
  \lknumband{5}{29}{8}
  \lkcolbest{5}{4}\lkcolbest{5}{6}
  \lkcolbest{6}{4}\lkcolbest{6}{6}
  \lkcolbest{7}{4}\lkcolbest{7}{6}\lkcolbest{7}{8}
  \lkcolbest{8}{4}\lkcolbest{8}{6}\lkcolbest{8}{8}
  \lkcolbest{9}{6}
  \lkcolbest{10}{4}\lkcolbest{10}{6}
  \lkcolbest{11}{4}\lkcolbest{11}{6}\lkcolbest{11}{8}
  \lkcolbest{12}{4}\lkcolbest{12}{6}\lkcolbest{12}{8}
  \lkcolbest{13}{4}\lkcolbest{13}{6}\lkcolbest{13}{8}
  \lkcolbest{14}{4}\lkcolbest{14}{6}
  \lkcolbest{15}{4}\lkcolbest{15}{6}
  \lkcolbest{19}{6}
  \lkcolbest{20}{4}\lkcolbest{20}{6}\lkcolbest{20}{8}
  \lkcolbest{21}{4}\lkcolbest{21}{6}\lkcolbest{21}{8}
  \lkcolbest{22}{4}\lkcolbest{22}{6}\lkcolbest{22}{8}
  \lkcolbest{23}{4}\lkcolbest{23}{6}\lkcolbest{23}{8}
  \lkcolbest{24}{4}\lkcolbest{24}{6}
  \lkcolbest{25}{4}\lkcolbest{25}{6}
  \lkcolbest{26}{4}\lkcolbest{26}{6}
  \lkcolbest{27}{4}\lkcolbest{27}{8}
  \lkcolbest{28}{4}\lkcolbest{28}{8}
  \lkcolbest{29}{4}
\Body
\toprule
& & \multicolumn{2}{c}{Dense} & \multicolumn{2}{c}{Late Interaction} & \multicolumn{2}{c}{Sparse} \\
\cmidrule(lr){3-4}\cmidrule(lr){5-6}\cmidrule(lr){7-8}
\textbf{Dataset} & \textbf{Metric} & \href{https://huggingface.co/lightonai/DenseOn}{\denseon} & \href{https://huggingface.co/Linkup-Platform/linkup-racine-dense}{\racine} & \href{https://huggingface.co/lightonai/LateOn}{\lateon} & \href{https://huggingface.co/Linkup-Platform/linkup-racine-late}{\racine} & \href{https://huggingface.co/Linkup-Platform/linkup-sparseup-embed-v2}{\sparseupvtwo} & \href{https://huggingface.co/Linkup-Platform/linkup-racine-sparse}{\racine} \\
\multicolumn{2}{l}{\textit{Non-embed params}} & 110M & 110M & 115M & 110M & 111M & 111M \\
\multicolumn{2}{l}{\textit{Vector dim / FLOPS}} & 768 & 768 & 128 & 64 & 4.19 & 2.00 \\

\midrule
\multirow{2}{*}{\beirfifteen}    & nDCG@10 & \textbf{56.2} & \textbf{56.2} & 57.2 & \textbf{58.7} & \textbf{57.3} & 56.7 \\
                            & R@100   & 74.0 & \textbf{74.4} & 74.2 & \textbf{75.7} & \textbf{74.8} & 74.6 \\

\midrule
\multirow{2}{*}{\cureen}       & nDCG@10 & 56.5 & \textbf{63.4} & 61.3 & \textbf{67.9} & 62.1 & \textbf{64.3} \\
                               & R@100   & 75.6 & \textbf{78.4} & 77.8 & \textbf{82.0} & 78.1 & \textbf{79.6} \\
\midrule
\multirow{2}{*}{Legal} & nDCG@10 & \textbf{46.3} & 45.5 & 54.7 & \textbf{55.6} & \textbf{52.3} & 49.6 \\
                               & R@100   & 77.2 & \textbf{77.5} & 79.9 & \textbf{83.0} & \textbf{81.5} & 80.2 \\
\midrule
Finance & nDCG@10 & 59.8 & \textbf{71.1} & 59.2 & \textbf{79.7} & 72.0 & \textbf{74.2} \\
\midrule
\multirow{2}{*}{\relever}  & nDCG@10 & 26.5 & \textbf{35.3} & 28.9 & \textbf{44.3} & 29.5 & \textbf{36.8} \\
                            & R@100   & 23.3 & \textbf{30.3} & 26.0 & \textbf{40.5} & 30.1 & \textbf{32.2} \\
\midrule
\multirow{2}{*}{\brightpro}    & nDCG@10 & 29.6 & \textbf{40.0} & 36.1 & \textbf{44.3} & \textbf{49.4} & 41.9 \\
                               & R@100   & 62.9 & \textbf{71.7} & 70.7 & \textbf{77.5} & \textbf{80.0} & 75.6 \\
\midrule
\multirow{2}{*}{\lotte-F}   & S@5     & \textbf{82.7} & 79.5 & \textbf{81.5} & 80.3 & \textbf{80.6} & 78.7 \\
                               & R@100   & \textbf{78.1} & 74.6 & \textbf{75.4} & 74.1 & \textbf{73.3} & 72.6 \\
\midrule
\multirow{2}{*}{\lotte-S}  & S@5     & \textbf{83.4} & 81.1  & \textbf{83.9} & 82.2 & \textbf{82.1} & 79.9 \\
                               & R@100   & \textbf{88.4} & 87.1 & \textbf{87.3} & \textbf{87.3} & \textbf{86.5} & 86.2 \\
\midrule
\multirow{3}{*}{\freshstack}    & $\alpha$-nDCG@10 & 19.6 & \textbf{24.7} & 24.5 & \textbf{30.0} & 22.8 & \textbf{26.3} \\
                               & C@20    & 45.4 & \textbf{53.0} & 51.7 & \textbf{59.7} & 51.6 & \textbf{54.3} \\
                               & R@50    & 31.1 & \textbf{37.0} & 35.5 & \textbf{43.6} & 36.3 & \textbf{38.4} \\
\midrule
\multirow{2}{*}{\miraclen}    & nDCG@10 & 55.4 & \textbf{58.8} & 64.3 & \textbf{65.2} & 60.5 & \textbf{61.7} \\
                               & R@100   & 96.6 & \textbf{96.9} & 96.6 & \textbf{98.5} & \textbf{97.4} & 97.3  \\
\midrule
\multirow{2}{*}{\mldren}  & nDCG@10 & 41.7 & \textbf{49.1} & 71.6 & \textbf{74.4} & \textbf{62.0} & 52.9 \\
                          & R@100   & 65.8 & \textbf{74.6} & 92.6 & \textbf{94.0} & \textbf{87.3} & 78.9 \\
\midrule
\multirow{3}{*}{\limitbench} & R@2   & 0.8 & \textbf{1.5} & \textbf{74.2} & 69.7 & 28.2 & \textbf{31.0} \\
                       & R@10  & 2.1 & \textbf{4.4} & \textbf{89.7} & 84.1 & 48.5 & \textbf{49.1} \\
                       & R@100 & 6.8 & \textbf{13.8} & \textbf{96.2} & 93.7 & \textbf{74.1} & 68.1\\

\bottomrule
\end{NiceTabular}
\end{table}

\begin{table}[t]
\centering
\caption{Retrieval results of the \racine-xs 17M-parameter models, compared with state-of-the-art small baselines ($\le$33M parameters). \beirfifteen: mean of the 15 public \beir datasets. \cureen: mean of the 10 English CUREv1 splits. Legal: \legalpincitepar~\cite{rampisela-etal-2026-legalpincite}, paragraph-level retrieval on CJEU data. Finance: mean of \finqa and \financebench (\mteb). \relever: relation evidence retrieval~\cite{stolov2026similarassertedreleverbenchmark}. \brightpro: mean of its 7 StackExchange domains. \lotte-F/S: Forum and Search query sets. \freshstack: mean of its 5 domains. \miraclen: English subset of MIRACLRetrievalHardNegatives (\mteb). \mldren: English test set of MultiLongDocRetrieval (\mteb). \limitbench: full corpus. For sparse models we report $\texttt{FLOPS} = \sum_j P(q_j \neq 0)\,P(d_j \neq 0)$ as a proxy for sparse retrieval efficiency, computed on 6,000 documents and 1,271 queries sampled from \scifact, \nfcorpus, and \fiqa. Note that \textsc{OS-mini} is a document-only encoder, so it is naturally less expressive than \racinesparsexs. Within each class, the best value per row is in bold; \racine columns are marked in green. R@$k$: Recall@$k$.}
\label{tab:offshelf-small}
\small
\setlength{\tabcolsep}{3pt}
\begin{NiceTabular}{ll rrrr rr rr}
\CodeBefore
  \lknumband{5}{29}{6}
  \lknumband{5}{29}{8}
  \lknumband{5}{29}{10}
  % Racine dense-xs best in class
  \lkcolbest{12}{6}\lkcolbest{13}{6}\lkcolbest{14}{6}
  \lkcolbest{20}{6}\lkcolbest{21}{6}\lkcolbest{22}{6}
  \lkcolbest{25}{6}\lkcolbest{26}{6}
  % Racine late-xs best in class
  \lkcolbest{5}{8}\lkcolbest{6}{8}\lkcolbest{7}{8}\lkcolbest{8}{8}
  \lkcolbest{9}{8}\lkcolbest{10}{8}\lkcolbest{11}{8}
  \lkcolbest{12}{8}\lkcolbest{13}{8}\lkcolbest{16}{8}\lkcolbest{17}{8}
  \lkcolbest{20}{8}\lkcolbest{21}{8}\lkcolbest{22}{8}
  \lkcolbest{23}{8}\lkcolbest{24}{8}\lkcolbest{25}{8}\lkcolbest{26}{8}
  % Racine sparse-xs best in class
  \lkcolbest{5}{10}\lkcolbest{6}{10}\lkcolbest{7}{10}\lkcolbest{8}{10}
  \lkcolbest{11}{10}\lkcolbest{12}{10}\lkcolbest{13}{10}
  \lkcolbest{14}{10}\lkcolbest{15}{10}\lkcolbest{16}{10}\lkcolbest{17}{10}
  \lkcolbest{18}{10}\lkcolbest{19}{10}
  \lkcolbest{20}{10}\lkcolbest{21}{10}\lkcolbest{22}{10}
  \lkcolbest{23}{10}\lkcolbest{24}{10}\lkcolbest{25}{10}\lkcolbest{26}{10}
  \lkcolbest{27}{10}\lkcolbest{28}{10}\lkcolbest{29}{10}
\Body
& & \multicolumn{4}{c}{Dense} & \multicolumn{2}{c}{Late Interaction} & \multicolumn{2}{c}{Sparse} \\
\cmidrule(lr){3-6}\cmidrule(lr){7-8}\cmidrule(lr){9-10}
\textbf{Dataset} & \textbf{Metric} & \textsc{\href{https://huggingface.co/MongoDB/mdbr-leaf-ir}{leaf-ir}} & \textsc{\href{https://huggingface.co/Snowflake/snowflake-arctic-embed-xs}{arctic-xs}} & \textsc{\href{https://huggingface.co/mixedbread-ai/mxbai-embed-xsmall-v1}{mxb-xs}} & \href{https://huggingface.co/Linkup-Platform/linkup-racine-dense-xs}{\racine-xs} & \textsc{\href{https://huggingface.co/mixedbread-ai/mxbai-edge-colbert-v0-32m}{mxb32m}} & \href{https://huggingface.co/Linkup-Platform/linkup-racine-late-xs}{\racine-xs} & \textsc{\href{https://huggingface.co/opensearch-project/opensearch-neural-sparse-encoding-doc-v2-mini}{OS-mini}} & \href{https://huggingface.co/Linkup-Platform/linkup-racine-sparse-xs}{\racine-xs} \\
\multicolumn{2}{l}{\textit{Non-embed params}} & 10.9M & 10.6M & 10.8M & 3.9M & 13.5M & 3.9M & 10.8M & 4.0M \\
% TODO the two sparse cells still hold l0, replace with FLOPS on the BEIR-3 sample
\multicolumn{2}{l}{\textit{Vector dim / FLOPS}} & 768 & 384 & 384 & 256 & 64 & 64 & 0.85 & 2.77 \\
\midrule
\multirow{2}{*}{\beirfifteen}     & nDCG@10 & \textbf{53.5} & 50.1 & 42.8 & 50.1 & 49.3 & \textbf{54.8} & 48.1 & \textbf{52.7} \\
                                  & R@100   & \textbf{71.5}  & 68.2 & 66.0 & 68.7 & 65.5 & \textbf{72.3} & 65.8 & \textbf{71.4} \\
\midrule
\multirow{2}{*}{\cureen}          & nDCG@10 & \textbf{55.5} & 49.1 & 35.8 & 52.3 & 54.8 & \textbf{59.7} & 47.3 & \textbf{56.3} \\
                                  & R@100   & \textbf{72.1} & 66.2 & 60.4 & 70.6 & 72.6 & \textbf{76.8} & 63.6 & \textbf{73.9} \\
\midrule
\multirow{2}{*}{Legal}            & nDCG@10 & \textbf{47.6} & 44.5 & 38.1 & 40.3 & 39.8 & \textbf{56.2} & \textbf{53.8} & 52.4 \\
                                  & R@100   & \textbf{76.7} & 72.6 & 66.1 & 69.9 & 57.9 & \textbf{81.9} & \textbf{81.6} & 80.2 \\
\midrule
Finance                           & nDCG@10 & \textbf{61.3} & 55.9 & 47.8 & 58.8 & 63.0 & \textbf{76.3} & 60.2 & \textbf{70.0} \\
\midrule
\multirow{2}{*}{\relever}         & nDCG@10 & 24.4 & 21.5 & 14.6 & \textbf{26.0} & 32.8 & \textbf{36.1} & 23.7 & \textbf{31.0} \\
                                  & R@100   & 21.0 & 18.3 & 14.0 & \textbf{22.0} & 30.8 & \textbf{33.1} & 20.5 & \textbf{27.7} \\
\midrule
\multirow{2}{*}{\brightpro}       & nDCG@10 & 26.6 & 23.1 & 18.8 & \textbf{27.0} & \textbf{35.2} & 29.4 & 25.4 & \textbf{33.5} \\
                                  & R@100   & \textbf{53.9} & 50.6 & 52.8 & 53.7 & \textbf{62.1} & 60.8 & 56.1 & \textbf{68.5} \\
\midrule
\multirow{2}{*}{\lotte-F}         & S@5     & \textbf{70.5} & 65.3 & 68.0 & 64.5 & 68.9 & \textbf{71.0} & 60.6 & \textbf{66.9} \\
                                  & R@100   & 65.0 & 59.9 & \textbf{65.8} & 59.2 & 62.0 & \textbf{64.3} & 54.3 & \textbf{61.3} \\
\midrule
\multirow{2}{*}{\lotte-S}         & S@5     & \textbf{76.6} & 73.2 & 72.0 & 68.0 & \textbf{76.1} & 74.5 & 69.2 & \textbf{70.7} \\
                                  & R@100   & \textbf{82.4} & 80.2 & 81.9 & 77.4 & \textbf{81.4} & 80.4 & 75.9 & \textbf{79.4} \\
\midrule
\multirow{3}{*}{\freshstack}      & $\alpha$-nDCG@10 & 16.5 & 14.1 & 14.1 & \textbf{16.6} & 16.5 & \textbf{19.8} & 15.1 & \textbf{23.3} \\
                                  & C@20    & 36.8 & 34.7 & 37.0 & \textbf{39.6} & 38.5 & \textbf{43.7} & 37.9 & \textbf{49.6} \\
                                  & R@50    & 21.7 & 20.0 & 24.3 & \textbf{27.1} & 24.5 & \textbf{31.4} & 24.0 & \textbf{34.5} \\
\midrule
\multirow{2}{*}{\miraclen}        & nDCG@10 & \textbf{55.7} & 52.3 & 34.9 & 51.2 & 57.8 & \textbf{60.6} & 52.7 & \textbf{55.4} \\
                                  & R@100   & \textbf{96.7} & 95.1 & 90.4 & 94.2 & 97.2 & \textbf{97.6} & 95.4 & \textbf{96.5} \\
\midrule
\multirow{2}{*}{\mldren}          & nDCG@10 & 33.6 & 30.0 & 24.3 & \textbf{40.3} & 58.4 & \textbf{72.7} & 30.1 & \textbf{49.2} \\
                                  & R@100   & 57.5 & 53.2 & 50.9 & \textbf{64.4} & 85.6 & \textbf{93.3} & 53.0 & \textbf{74.4} \\
\midrule
\multirow{3}{*}{\limitbench}      & R@2     & \textbf{1.4} & 0.3 & 0.1 & 0.8 & \textbf{85.5} & 54.1 & 27.9 & \textbf{42.7} \\
                                  & R@10    & \textbf{3.7} & 0.9 & 0.4 & 2.1 & \textbf{92.7} & 72.6 & 49.3 & \textbf{63.3} \\
                                  & R@100   & \textbf{10.2} & 4.0 & 1.6 & 6.8 & \textbf{96.2} & 87.9 & 77.2 & \textbf{80.3} \\
\bottomrule
\end{NiceTabular}
\end{table}

\paragraph{Late Interaction.}
To better understand the advantage of \racinelate over \lateon on \relever, we examine one example qualitatively. Table~\ref{tab:logistics-ranks} shows the \relever query~\citep{stolov2026similarassertedreleverbenchmark} \emph{``Logistics companies
operating in the global e-commerce supply chain''}, which has 56 relevant passages.
\racinelate reaches 68.5 nDCG@10 on this query, against 17.7 for \lateon. The
query asks for a set of \emph{entities} (logistics companies), but most of its words describe a \emph{topic} (global supply chains, e-commerce). \lateon ranks two copies of the encyclopedic article \emph{Global supply chain management} first and second,
and \emph{E-commerce} third, none of which is relevant. \racinelate instead ranks three passages about actual logistics companies at the top (two about \emph{KLN} and one about \emph{GXO} Logistics).

\begin{figure*}[t]
  \centering
  \includegraphics[width=\textwidth]{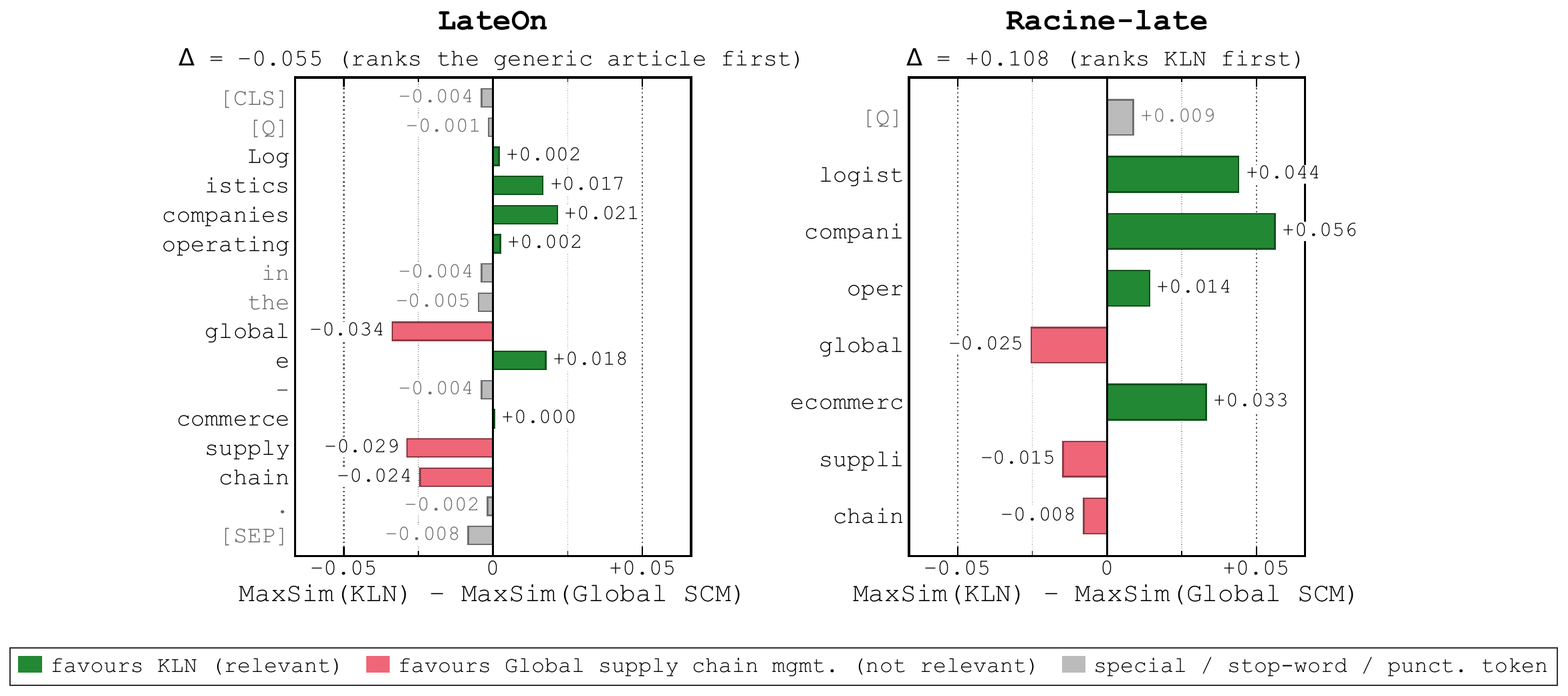}
  \caption{Per-query-token contributions to the score gap between \emph{KLN} (relevant; ranked 1st by \racinelate and 9th by \lateon) and \emph{Global supply chain management} (not relevant; ranked 1st by \lateon and 24th by \racinelate). Each bar is $\max_j s(q_i, d^{\mathrm{KLN}}_j) - \max_j s(q_i, d^{\mathrm{GSCM}}_j)$, so
positive values favor KLN, and bars sum to the total gap $\Delta$. Query tokens are shown as each model sees them: \lateon tokenizes the raw query, and \racinelate its normalized form. Both panels share the same $x$-axis scale.}
  \label{fig:logistics-contrib}
\end{figure*}

Figure~\ref{fig:logistics-contrib} breaks down the score gap between the top passage
of \lateon (\emph{Global supply chain management}) and that of \racinelate
(\emph{KLN}) into per-query-token MaxSim differences. Since the MaxSim score is a sum
over query tokens, these differences add up exactly to the score gap. In both models,
the topic tokens (\emph{global}, \emph{supply}, \emph{chain}) favor the generic
article, which repeats them throughout. The models differ on the tokens naming the
entity type. For \racinelate, \tok{logist} and \tok{compani} favor KLN by $+0.044$ and
$+0.056$, together outweighing the topic tokens ($-0.048$), and KLN ranks first
overall ($\Delta=+0.108$). For \lateon, the same words favor KLN by only $+0.019$
(\tok{Log}+\tok{istics}) and $+0.021$ (\tok{companies}), less than the pull of the
topic tokens ($-0.087$), and the generic article ranks first ($\Delta=-0.055$).

\begin{figure*}[p]
  \centering
  \includegraphics[width=\textwidth]{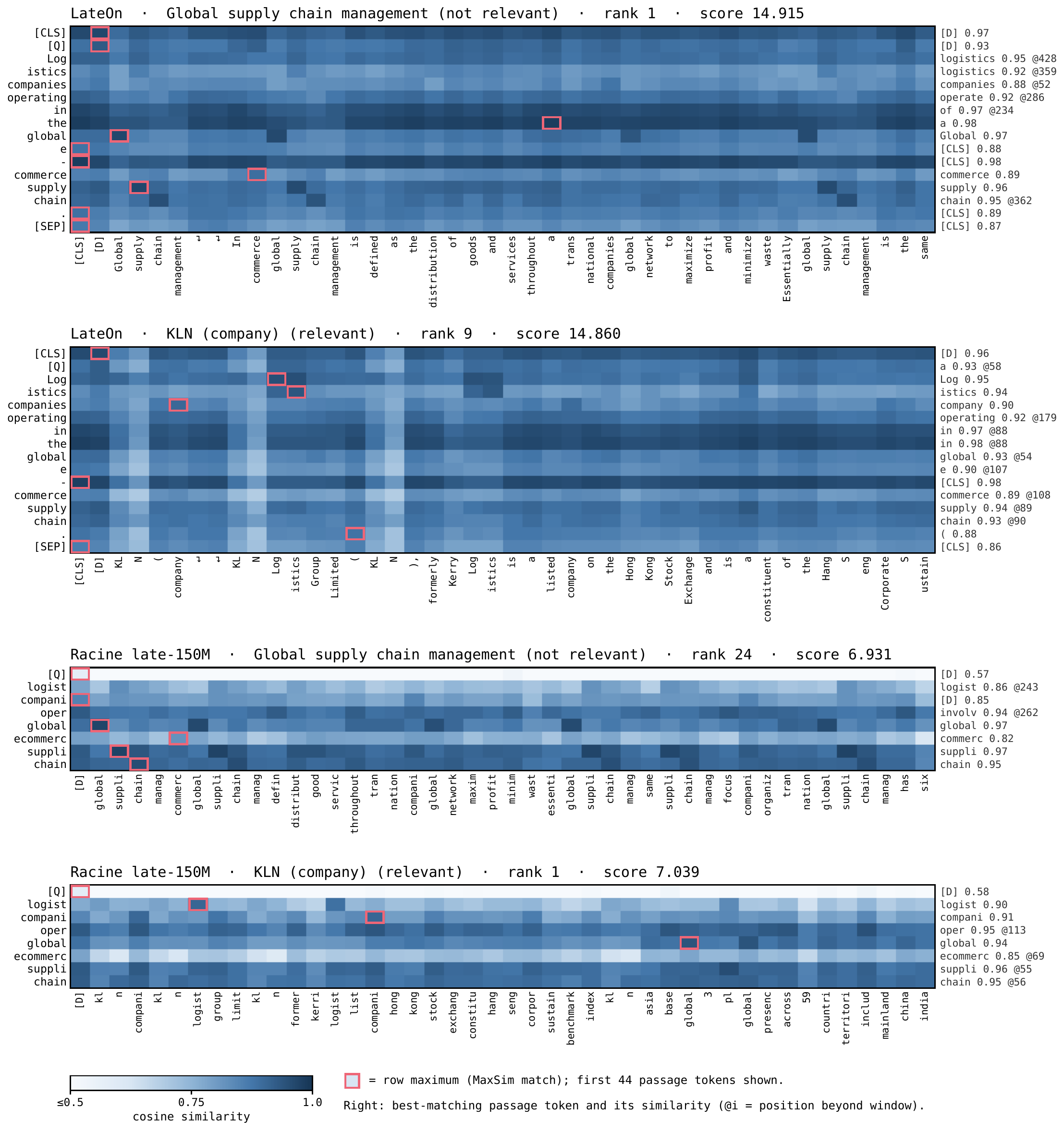}
  \caption{Token-level similarity matrices for the query \emph{``Logistics
  companies operating in the global e-commerce supply chain.''} Rows are query
  tokens and columns are the first 44 passage tokens; outlined cells mark each row's
  MaxSim match when it lies in the window. The labels on the right give every
  row's best match and its similarity, with its position when it lies beyond
  the window. Both models use the same color scale.}
  \label{fig:logistics-matrices}
\end{figure*}

The \tok{compani} row of Figure~\ref{fig:logistics-matrices} shows how \racinelate
separates the two passages. The generic article mentions companies six times, in
phrases such as \emph{``trans-national companies' global network''}, yet \racinelate
scores every one of these occurrences below the document marker \tok{[D]} ($\le 0.847$
vs.\ $0.849$), so the best match for \tok{compani} in this article is the marker
itself. In KLN, where \emph{company} refers to the subject of the passage, the match
scores $0.905$. \lateon, by contrast, matches \emph{companies} in the generic article
at $0.882$, close to its $0.903$ match in KLN. This suggests that the token
representations of \racinelate encode whether a word refers to the entity a passage
is about, rather than only its surface form.

Three further effects contribute to the gap. First, \lateon spends 7 of its 16 query
tokens on special tokens, stopwords, and punctuation (\tok{[CLS]}, \tok{[Q]},
\tok{in}, \tok{the}, \tok{-}, \tok{.}, \tok{[SEP]}). Each finds a near-perfect match
in almost any passage, together accounting for $6.59$ of the generic article's score
of $14.92$. Although these tokens carry no information about relevance, their small
differences add up to half of \lateon's deficit ($-0.028$ of $-0.055$). The query of
\racinelate, in contrast, has 8 tokens: one marker and seven stemmed content words.
Second, \lateon splits \emph{e-commerce} into \tok{e}, \tok{-}, and \tok{commerce}, and
\tok{commerce} matches the generic article and KLN equally ($0.89$ each), whereas the
single token \tok{ecommerc} of \racinelate favors KLN by $+0.033$. Third, the
similarities of \lateon for this query fall in a narrow band ($0.80$--$0.97$ between
the 5th and 95th percentiles) compared with $0.44$--$0.93$ for \racinelate. As
Figure~\ref{fig:logistics-matrices} shows, the matrices of \lateon are almost
uniformly dark, so each individual match carries less weight in the ranking.

% ---------------------------------------------------------------------------
\begin{table}[t]
  \centering
  \small
  \caption{Ranks of selected passages for the query \emph{``Logistics companies
  operating in the global e-commerce supply chain.''} Rel.\ = judged relevant.}
  \label{tab:logistics-ranks}
  \begin{tabular}{@{}llrr@{}}
    \toprule
    Passage & Rel. & \racinelate & \lateon \\
    \midrule
    \emph{KLN (company)}                          & \textcolor{linkup-green}{\checkmark} & 1   & 9    \\
    \emph{GXO Logistics}                          & \textcolor{linkup-green}{\checkmark} & 2   & 24   \\
    \emph{KLN (company)} (second passage)          & \textcolor{linkup-green}{\checkmark} & 3   & 15   \\
    \emph{Agility Logistics}                      & \textcolor{linkup-green}{\checkmark} & 15  & 23   \\
    \emph{Global supply chain management}        & --         & 24  & 1    \\
    \emph{Global supply chain management} (copy)  & --         & 69  & 2    \\
    \emph{E-commerce}                             & --         & 154 & 3    \\
    \midrule
    nDCG@10                                &            & 68.5 & 17.7 \\
    \bottomrule
  \end{tabular}
\end{table}

% ---------------------------------------------------------------------------

\section{Conclusion}
\label{sec:conclusion}

\subsection{Summary of Findings}

Neural retrievers are usually built on general-purpose pretrained encoders and inherit design decisions that were not made with retrieval in mind. In particular, these encoders process raw text and are trained to reproduce it exactly, whereas a retriever only has to match queries to relevant documents. In this work, we use this freedom to rethink what input a retriever should process and, more broadly, to question how foundation models for retrieval are built.

We focus on one aspect of this \emph{design debt}: text normalization, which we study at two levels. At the tokenizer level, we analyze how each normalization step changes the way the vocabulary is built. At the model level, we pretrain encoders at several normalization levels and compare them on downstream retrieval. We then go further and apply a full training recipe on top of these encoders, from \textsc{MLM} pretraining to retrieval fine-tuning. The result is a family of retrievers that reaches state-of-the-art performance and pushes the effectiveness--efficiency Pareto front.

Our results suggest that the input representation, which retrievers usually inherit from general-purpose models, should be chosen deliberately when a model is built for retrieval.

\subsection{Discussion and Limitations}
\label{sec:discussion}

\paragraph{Limitations and Future Work.}

This study covers one point of a larger design space. The normalized vocabulary holds 2.2 times more terms at 50K entries, and we have not tested whether larger vocabularies widen this gap; under normalization, they keep adding new terms, whereas without it they mostly add variants. Our models are not trained or evaluated on code or math, which we leave for future work. We also plan to analyze some of the failures of \racine in more detail, in order to find the most suitable level of normalization for training retrieval-oriented encoders.

Finally, the tokenizer is only one of the decisions that retrievers inherit: the pretraining objective, the data mixture and the model architecture were also chosen for general-purpose models, and the same question applies to them.

\clearpage

\bibliographystyle{plainnat}
\bibliography{references}

\clearpage
\beginappendix

\section{Related Work}
\label{sec:related-work}

\paragraph{Pretraining Encoders for Retrieval.}
Several works bring pretraining closer to retrieval by changing the objective or the architecture, such as Condenser~\citep{gao2021condenser}, coCondenser~\citep{gao-callan-2022-unsupervised}, and RetroMAE~\citep{xiao2022retromae}.
More recently, UltraBERT~\citep{park2026ultrabertlimitbertpretraining} studies how MLM pretraining choices affect downstream retrieval, and shows that higher masking ratios help. The closest work to ours is \citet{lassance2023scratch}, who pretrain encoders from scratch on the target collection (\msmarco), with a tokenizer trained on that collection, and obtain first-stage retrievers that compete with those built on general-purpose checkpoints. They vary the pretraining corpus; we keep the corpus fixed and vary its normalization. Our encoders follow \modernbert~\citep{warner2024modernbert} and \ettin~\citep{weller2025ettin}, which modernize the architecture and training recipe of BERT; \ettin releases encoders from 17M to 1B parameters trained on open data. Both use a BPE tokenizer trained on raw, cased text, which makes \ettin a natural reference for our raw-text setting.

\paragraph{Text Normalization in Lexical Retrieval.}
The normalization we study has a long history in lexical retrieval.
Stemmers go back to \citet{lovins1968} and \citet{porter1980}, and the Snowball English stemmer~\citep{porter2001snowball}, also known as Porter2, is the one most toolkits use today.
Its effect on retrieval was debated early on: \citet{harman1991} found little benefit on average, while \citet{krovetz1993} and \citet{hull1996} showed consistent gains, especially for short queries and at high recall.
In practice, casefolding, stopword removal, and stemming became part of the standard indexing pipeline~\citep{manning2008ir} and of the default configuration of BM25~\citep{robertson1994okapi,robertson2009bm25}, in Lucene-based toolkits~\citep{yang2017anserini} as in recent implementations such as \texttt{bm25s}~\citep{lu2024bm25s}, and BM25 configured this way remains a strong zero-shot baseline~\citep{thakur2021beir}.
Our most aggressive normalization level reproduces this preprocessing and applies it before a neural pipeline instead of an inverted index.

\paragraph{Lexical Matching in Neural Retrievers.}
Several studies show that neural retrievers do not always match terms reliably. \citet{formal2022match} find that dense models poorly estimate the importance of terms unseen during training, and \citet{sciavolino2021simple} that
dense retrievers fail on simple questions about rare entities. Surface variation is a related weakness: \citet{zhuang2021typos,zhuang2022characterbert} show that a single typo can change the WordPiece segmentation of a query and degrade retrieval, and address this with typo-aware training and character-level encoders. Learned sparse retrievers make the vocabulary explicit, since their index terms are the backbone's tokens. \citet{mackenzie2021wacky} observe that their weights are distributed unlike those of a BM25 index, DeepImpact~\citep{mallia2021deepimpact} scores whole words instead of subwords, and DyVo~\citep{nguyen2024dyvo} extends the vocabulary of a sparse retriever with entities. All of these works start from an already pretrained
model and adapt its vocabulary or training; we instead change the text on which the tokenizer and the encoder are trained.

\paragraph{Tokenizer Design and Evaluation.}
Subword vocabularies are learned with BPE~\citep{sennrich2016bpe}, WordPiece~\citep{Schuster2012,wu2016gnmt}, or unigram language models~\citep{kudo2018subword}; see \citet{mielke2021between} for a survey. Tokenizers are usually compared through intrinsic statistics, such as fertility, the number of tokens per word~\citep{rust2021tokenizer}, or the R\'enyi efficiency of the token distribution~\citep{zouhar2023tokenization}, and through their effect on language model quality~\citep{bostrom2020bpe}. \citet{schmidt2024tokenization} show that better compression alone does not yield better models, and SuperBPE~\citep{liu2025superbpe} improves encoding efficiency with tokens spanning several words. All of these studies assume a lossless tokenizer, as required by generation and by general-purpose encoders. Retrieval does not require the model to reproduce its input, which makes lossy normalization an option and calls for metrics that target matching rather than
compression; we propose such metrics in Section~\ref{sec:normalization}.

\paragraph{Efficiency of Late Interaction and Sparse Retrieval.}
The cost of late interaction grows with the number of stored vectors, and several
methods aim to reduce it. ColBERT already drops punctuation vectors on the document side~\citep{khattab2020colbert}, and later work prunes or pools document tokens after encoding~\citep{lassance2021tokenpruning,BenjaminClavié2026} or compresses the index~\citep{santhanam2022colbertv2,santhanam2022plaid}. ColBERTer~\cite{10.1145/3511808.3557367} also learns unique whole-word representations to reduce storage cost of late interaction.

For learned sparse retrieval, the FLOPS regularizer~\citep{paria2020flops,formal2021splade} trades effectiveness for sparser vectors, and other regularizers~\citep{10.1145/3726302.3730192} and post-hoc pruning~\citep{10.1145/3539618.3591941,lassance2022efficiency} have also proven effective. Normalizing the input instead removes tokens before encoding, so the savings extend to the encoder itself, and it can be combined with any of these methods.

\section{Normalization Levels}
\label{app:details}

\section{Additional Results}
% Generated by tables/scripts/make_tables.py -- do not edit by hand.
\begin{table}[t]
\centering
\caption{Retrieval quality on general-purpose and domain-specific benchmarks beyond \beirthirteen and \msmarco (Table~\ref{tab:main}). \lotte: mean over 5 domains, Forum and Search queries; \brightpro: mean over 7 domains; \cureen: clinical, mean over 10 specialties; \chemteb: chemistry subsets of \hotpotqa and \nq (45 queries); \aila: Indian case law; \legalpincite: European case law, paragraph-to-paragraph citations; \freshstack: technical documentation, mean over 5 topics; Finance: mean of \finqa and \financebench; \ttragbench: mean of \finqa, \convfinqa and \tatdqa over long financial reports. \brightpro, \legalpincite, \freshstack and \ttragbench are truncated to 512 tokens (queries only for \brightpro). R@10 is reported for \aila and Finance, whose corpora are small (145--380 documents). \ettin: public checkpoint ($\approx$2T tokens); \Nzero / \Nfive: ours, pretrained on raw / normalized text (20B / 40B / 96B tokens at 17M / 68M / 150M). Sparse vectors are pruned to the top 256 terms. nDCG = nDCG@10, $\alpha$-nDCG = $\alpha$-nDCG@10, S@5 = Success@5, R@$k$ = Recall@$k$; all $\times 100$. \orangetextbf{Green}: best backbone per size and paradigm.}
\label{tab:domains}
\small
\setlength{\tabcolsep}{3.5pt}
\begin{adjustbox}{max width=\textwidth}
\begin{tabular}{llrrrrrrrrrrrrrrrrrrrr}
\toprule
 & & \multicolumn{6}{c}{General-purpose} & \multicolumn{14}{c}{Specialized domains} \\
\cmidrule(lr){3-8} \cmidrule(lr){9-22}
 & & \multicolumn{2}{c}{\lotte Forum} & \multicolumn{2}{c}{\lotte Search} & \multicolumn{2}{c}{\brightpro} & \multicolumn{2}{c}{\cureen} & \multicolumn{2}{c}{\chemteb} & \multicolumn{2}{c}{\aila} & \multicolumn{2}{c}{\legalpincite} & \multicolumn{2}{c}{\freshstack} & \multicolumn{2}{c}{Finance} & \multicolumn{2}{c}{\ttragbench} \\
\cmidrule(lr){3-4} \cmidrule(lr){5-6} \cmidrule(lr){7-8} \cmidrule(lr){9-10} \cmidrule(lr){11-12} \cmidrule(lr){13-14} \cmidrule(lr){15-16} \cmidrule(lr){17-18} \cmidrule(lr){19-20} \cmidrule(lr){21-22}
Size & Model & S@5 & R@100 & S@5 & R@100 & nDCG & R@100 & nDCG & R@100 & nDCG & R@100 & nDCG & R@10 & nDCG & R@100 & $\alpha$-nDCG & R@50 & nDCG & R@10 & nDCG & R@100 \\
\midrule
\multicolumn{22}{l}{\textit{Dense}} \\
\multirow{3}{*}{17M} & \ettin & 42.7 & 38.3 & 48.8 & 57.9 & 22.4 & 46.9 & 32.7 & 49.9 & 47.0 & 87.7 & 13.0 & 14.5 & 29.7 & 56.5 & 11.0 & 17.0 & 34.5 & 52.8 & 9.5 & 32.1 \\
 & \Nzero & 39.8 & 36.5 & 46.9 & 56.1 & \orangetextbf{24.4} & 47.9 & 33.6 & 51.2 & \orangetextbf{56.6} & 94.1 & 14.2 & 17.0 & 23.6 & 49.0 & 8.2 & 13.3 & 31.5 & 48.1 & 6.9 & 24.2 \\
 & \Nfive & \orangetextbf{47.9} & \orangetextbf{43.6} & \orangetextbf{57.4} & \orangetextbf{65.2} & 23.7 & \orangetextbf{54.0} & \orangetextbf{43.0} & \orangetextbf{62.0} & 56.0 & \orangetextbf{95.4} & \orangetextbf{18.5} & \orangetextbf{22.2} & \orangetextbf{32.3} & \orangetextbf{59.8} & \orangetextbf{14.0} & \orangetextbf{21.0} & \orangetextbf{49.5} & \orangetextbf{70.5} & \orangetextbf{29.2} & \orangetextbf{71.7} \\
\cmidrule(lr){1-22}
\multirow{3}{*}{68M} & \ettin & \orangetextbf{60.4} & \orangetextbf{53.6} & \orangetextbf{68.1} & \orangetextbf{74.2} & 26.2 & 53.6 & 45.4 & 62.1 & 62.5 & 90.1 & 14.8 & 16.2 & \orangetextbf{42.6} & \orangetextbf{71.2} & \orangetextbf{15.9} & 22.4 & 45.4 & 65.0 & 14.4 & 45.4 \\
 & \Nzero & 53.9 & 48.1 & 63.0 & 69.2 & 25.0 & 50.5 & 43.7 & 61.5 & \orangetextbf{65.1} & \orangetextbf{98.1} & 16.1 & 21.6 & 35.1 & 64.4 & 14.7 & 18.1 & 40.7 & 57.5 & 11.6 & 36.7 \\
 & \Nfive & 57.5 & 51.9 & 65.5 & 72.1 & \orangetextbf{27.7} & \orangetextbf{59.0} & \orangetextbf{49.7} & \orangetextbf{67.5} & 64.1 & 90.1 & \orangetextbf{22.6} & \orangetextbf{25.3} & 38.0 & 67.0 & 15.8 & \orangetextbf{23.6} & \orangetextbf{56.7} & \orangetextbf{77.0} & \orangetextbf{37.6} & \orangetextbf{81.0} \\
\cmidrule(lr){1-22}
\multirow{3}{*}{150M} & \ettin & \orangetextbf{66.9} & \orangetextbf{60.4} & \orangetextbf{72.6} & \orangetextbf{78.6} & \orangetextbf{30.7} & \orangetextbf{60.5} & 51.1 & 67.2 & 65.0 & \orangetextbf{98.1} & 15.1 & 20.0 & 39.3 & 69.9 & \orangetextbf{16.9} & 22.5 & 48.9 & 67.6 & 22.7 & 61.0 \\
 & \Nzero & 63.4 & 57.1 & 69.6 & 76.2 & 28.4 & 56.5 & 50.2 & 66.8 & 67.6 & 95.7 & 17.0 & 20.8 & \orangetextbf{40.6} & \orangetextbf{70.2} & 14.5 & 20.4 & 48.2 & 67.1 & 17.4 & 52.9 \\
 & \Nfive & 63.6 & 58.0 & 70.1 & 77.3 & 27.0 & 59.9 & \orangetextbf{54.2} & \orangetextbf{71.4} & \orangetextbf{72.0} & 94.4 & \orangetextbf{22.5} & \orangetextbf{28.2} & 39.0 & 70.1 & 16.8 & \orangetextbf{25.0} & \orangetextbf{58.1} & \orangetextbf{77.8} & \orangetextbf{39.0} & \orangetextbf{81.7} \\
\midrule
\multicolumn{22}{l}{\textit{Late Interaction}} \\
\multirow{3}{*}{17M} & \ettin & \orangetextbf{60.9} & 53.1 & \orangetextbf{65.8} & \orangetextbf{72.9} & 28.0 & 53.5 & \orangetextbf{50.4} & 67.1 & \orangetextbf{67.8} & \orangetextbf{98.1} & 15.8 & 19.5 & \orangetextbf{54.6} & 76.4 & 14.3 & 19.2 & 47.7 & 65.4 & 38.0 & 75.5 \\
 & \Nzero & 57.2 & 50.7 & 61.3 & 69.6 & 31.5 & 59.9 & \orangetextbf{50.4} & 67.3 & 64.1 & 96.6 & 16.1 & 20.5 & 54.0 & \orangetextbf{77.2} & 14.6 & 21.0 & 44.7 & 60.3 & 35.0 & 72.8 \\
 & \Nfive & 59.8 & \orangetextbf{53.2} & 64.4 & \orangetextbf{72.9} & \orangetextbf{34.7} & \orangetextbf{63.9} & 49.9 & \orangetextbf{69.2} & 65.8 & 94.4 & \orangetextbf{22.3} & \orangetextbf{27.7} & 47.6 & 69.9 & \orangetextbf{17.8} & \orangetextbf{24.4} & \orangetextbf{61.8} & \orangetextbf{78.3} & \orangetextbf{58.9} & \orangetextbf{95.2} \\
\cmidrule(lr){1-22}
\multirow{3}{*}{68M} & \ettin & \orangetextbf{66.9} & \orangetextbf{59.6} & \orangetextbf{72.9} & \orangetextbf{78.6} & 33.6 & 65.0 & \orangetextbf{56.6} & 71.4 & \orangetextbf{73.6} & \orangetextbf{100.0} & 16.0 & 17.5 & 46.9 & 72.8 & 15.3 & 22.8 & 52.9 & 69.0 & 29.5 & 65.1 \\
 & \Nzero & 65.4 & 57.6 & 72.1 & 77.8 & \orangetextbf{37.2} & \orangetextbf{66.2} & 56.2 & 72.1 & 73.3 & 98.1 & 18.0 & 23.7 & \orangetextbf{56.2} & \orangetextbf{79.4} & 15.2 & 22.2 & 52.5 & 67.2 & 41.9 & 82.2 \\
 & \Nfive & 64.4 & 57.4 & 70.5 & 77.0 & 34.0 & 64.3 & 55.8 & \orangetextbf{72.5} & 67.6 & 98.1 & \orangetextbf{21.1} & \orangetextbf{31.9} & 53.3 & 77.6 & \orangetextbf{17.4} & \orangetextbf{26.0} & \orangetextbf{59.7} & \orangetextbf{75.9} & \orangetextbf{54.3} & \orangetextbf{93.1} \\
\cmidrule(lr){1-22}
\multirow{3}{*}{150M} & \ettin & 69.8 & 62.0 & 74.4 & 79.1 & 32.3 & 63.9 & 57.8 & 73.1 & 71.9 & 98.1 & 17.5 & 21.6 & 55.0 & 79.5 & 16.3 & 23.9 & 53.5 & 69.5 & 32.7 & 67.4 \\
 & \Nzero & \orangetextbf{71.1} & \orangetextbf{63.1} & \orangetextbf{77.2} & \orangetextbf{81.0} & \orangetextbf{38.0} & \orangetextbf{68.6} & \orangetextbf{59.6} & 74.7 & \orangetextbf{78.3} & 98.1 & 17.5 & 23.9 & \orangetextbf{56.5} & \orangetextbf{81.1} & 15.5 & 23.0 & 53.0 & 70.5 & 32.2 & 70.0 \\
 & \Nfive & 67.6 & 60.7 & 72.9 & 79.5 & 36.8 & 68.1 & 59.1 & \orangetextbf{75.5} & 68.3 & \orangetextbf{100.0} & \orangetextbf{23.9} & \orangetextbf{32.0} & 53.7 & 79.2 & \orangetextbf{18.4} & \orangetextbf{27.4} & \orangetextbf{65.9} & \orangetextbf{81.0} & \orangetextbf{55.9} & \orangetextbf{94.2} \\
\midrule
\multicolumn{22}{l}{\textit{Sparse}} \\
\multirow{3}{*}{17M} & \ettin & \orangetextbf{55.2} & \orangetextbf{49.7} & 59.5 & 68.5 & 25.0 & 55.4 & 45.5 & 63.0 & 61.9 & \orangetextbf{96.9} & 21.0 & 27.7 & \orangetextbf{52.9} & \orangetextbf{79.5} & 14.6 & 23.0 & 55.0 & 74.0 & 39.6 & 80.5 \\
 & \Nzero & 53.3 & 47.8 & 55.4 & 66.4 & 25.4 & 54.2 & 44.4 & 63.0 & 62.0 & 92.3 & 25.1 & \orangetextbf{34.9} & 51.3 & 77.4 & 13.9 & 21.7 & 49.6 & 66.3 & 35.8 & 78.4 \\
 & \Nfive & 53.9 & 49.2 & \orangetextbf{60.1} & \orangetextbf{71.0} & \orangetextbf{28.5} & \orangetextbf{60.1} & \orangetextbf{46.9} & \orangetextbf{65.6} & \orangetextbf{67.7} & 93.8 & \orangetextbf{25.7} & 32.7 & 50.7 & 78.1 & \orangetextbf{16.3} & \orangetextbf{27.1} & \orangetextbf{60.4} & \orangetextbf{79.5} & \orangetextbf{45.1} & \orangetextbf{87.9} \\
\cmidrule(lr){1-22}
\multirow{3}{*}{68M} & \ettin & \orangetextbf{63.6} & \orangetextbf{56.3} & \orangetextbf{70.2} & \orangetextbf{76.4} & 27.7 & 57.8 & 48.6 & 65.8 & \orangetextbf{69.4} & \orangetextbf{97.5} & 20.8 & 28.4 & \orangetextbf{51.8} & \orangetextbf{80.2} & \orangetextbf{17.3} & 25.7 & 57.7 & 77.5 & 37.3 & 79.1 \\
 & \Nzero & 58.7 & 52.8 & 65.7 & 72.5 & 26.4 & 56.4 & 47.6 & 64.9 & 64.6 & 96.9 & 20.8 & 29.6 & 51.3 & 79.5 & 16.0 & 24.6 & 51.3 & 69.6 & 37.7 & 80.3 \\
 & \Nfive & 58.5 & 53.5 & 65.5 & 74.1 & \orangetextbf{29.2} & \orangetextbf{61.1} & \orangetextbf{51.1} & \orangetextbf{68.7} & 64.2 & 94.8 & \orangetextbf{26.7} & \orangetextbf{30.6} & 49.8 & 77.5 & 17.2 & \orangetextbf{27.6} & \orangetextbf{62.7} & \orangetextbf{81.5} & \orangetextbf{46.5} & \orangetextbf{89.5} \\
\cmidrule(lr){1-22}
\multirow{3}{*}{150M} & \ettin & \orangetextbf{68.6} & \orangetextbf{61.5} & \orangetextbf{74.3} & \orangetextbf{80.1} & 28.8 & 59.9 & 51.9 & 68.6 & \orangetextbf{73.5} & 97.5 & 24.9 & 35.9 & \orangetextbf{54.6} & \orangetextbf{81.9} & 18.7 & 26.7 & 59.9 & 77.6 & 39.3 & 81.2 \\
 & \Nzero & 67.1 & 59.8 & 72.6 & 78.3 & 29.8 & 61.3 & 53.9 & 70.7 & 66.6 & 99.4 & 20.5 & 27.7 & 53.0 & 80.5 & \orangetextbf{18.8} & 25.8 & 57.9 & 75.4 & 39.1 & 81.1 \\
 & \Nfive & 63.7 & 57.5 & 69.5 & 77.1 & \orangetextbf{30.0} & \orangetextbf{63.7} & \orangetextbf{55.0} & \orangetextbf{71.5} & 69.6 & \orangetextbf{100.0} & \orangetextbf{29.0} & \orangetextbf{38.3} & 52.1 & 79.8 & 17.7 & \orangetextbf{28.7} & \orangetextbf{66.0} & \orangetextbf{84.1} & \orangetextbf{47.9} & \orangetextbf{89.7} \\
\bottomrule
\end{tabular}
\end{adjustbox}
\end{table}

% Generated by tables/scripts/make_tables.py -- do not edit by hand.
\begin{table}[t]
\centering
\caption{nDCG@10 ($\times 100$) on each \beir dataset. Avg.: mean over \beirthirteen (all datasets except \msmarco). Sparse document vectors are pruned to their top 256 terms. \orangetextbf{Green}: best backbone per size and paradigm.}
\label{tab:beir-ndcg}
\small
\setlength{\tabcolsep}{3.5pt}
\begin{adjustbox}{max width=\textwidth}
\begin{tabular}{llrrrrrrrrrrrrrrr}
\toprule
Size & Model & Avg. & NFC & SciFact & ArguAna & SCIDOCS & FiQA & Covid & Touch\'e & Quora & NQ & DBPedia & HotpotQA & FEVER & C-FEVER & \msmarco \\
\midrule
\multicolumn{17}{l}{\textit{Dense}} \\
\multirow{3}{*}{17M} & \ettin & 49.9 & 30.9 & 69.6 & 41.6 & 14.1 & 31.4 & 70.4 & 28.7 & 80.9 & 49.9 & 37.3 & \orangetextbf{76.9} & \orangetextbf{89.6} & \orangetextbf{27.6} & 29.2 \\
 & \Nzero & 49.1 & 32.1 & 70.3 & 38.2 & 14.5 & 30.1 & 67.3 & 28.4 & \orangetextbf{81.1} & 48.8 & 35.6 & 76.7 & 89.0 & 26.7 & 28.9 \\
 & \Nfive & \orangetextbf{51.8} & \orangetextbf{36.2} & \orangetextbf{74.4} & \orangetextbf{46.7} & \orangetextbf{16.3} & \orangetextbf{32.8} & \orangetextbf{78.3} & \orangetextbf{31.7} & 74.7 & \orangetextbf{53.0} & \orangetextbf{39.0} & 74.0 & 89.0 & 27.3 & 34.8 \\
\cmidrule(lr){1-17}
\multirow{3}{*}{68M} & \ettin & 48.2 & 27.1 & 58.0 & 44.0 & 11.9 & \orangetextbf{35.2} & 75.9 & 26.2 & \orangetextbf{83.2} & 43.0 & 31.1 & \orangetextbf{67.6} & \orangetextbf{87.2} & 35.7 & 39.8 \\
 & \Nzero & 45.9 & 25.9 & 60.6 & 41.6 & 11.5 & 29.8 & 70.4 & \orangetextbf{28.5} & 78.4 & 38.6 & 26.7 & 63.8 & 85.1 & \orangetextbf{36.0} & 36.9 \\
 & \Nfive & \orangetextbf{48.8} & \orangetextbf{33.4} & \orangetextbf{66.0} & \orangetextbf{44.4} & \orangetextbf{15.0} & 32.4 & \orangetextbf{76.7} & 23.6 & 67.2 & \orangetextbf{53.1} & \orangetextbf{37.8} & 65.5 & 86.3 & 33.3 & \orangetextbf{40.1} \\
\cmidrule(lr){1-17}
\multirow{3}{*}{150M} & \ettin & 51.3 & 29.3 & 63.0 & 43.6 & 13.7 & \orangetextbf{40.1} & 78.8 & 26.4 & \orangetextbf{85.6} & 49.1 & 35.4 & \orangetextbf{70.7} & \orangetextbf{89.2} & \orangetextbf{41.5} & 41.7 \\
 & \Nzero & 50.0 & 30.2 & 64.4 & 44.7 & 14.2 & 36.7 & 76.5 & \orangetextbf{32.4} & 82.1 & 43.4 & 33.0 & 68.2 & 86.2 & 38.1 & 40.8 \\
 & \Nfive & \orangetextbf{52.6} & \orangetextbf{35.7} & \orangetextbf{69.3} & \orangetextbf{48.2} & \orangetextbf{17.0} & 37.4 & \orangetextbf{83.8} & 27.5 & 76.3 & \orangetextbf{57.0} & \orangetextbf{40.2} & 68.4 & 87.2 & 36.0 & \orangetextbf{42.2} \\
\midrule
\multicolumn{17}{l}{\textit{Late Interaction}} \\
\multirow{3}{*}{17M} & \ettin & 48.4 & 30.1 & 68.4 & 36.6 & 13.9 & 32.0 & 65.2 & 27.2 & 77.9 & 50.7 & 35.0 & \orangetextbf{76.9} & \orangetextbf{89.7} & 25.8 & 38.9 \\
 & \Nzero & 47.9 & 29.9 & 68.9 & 35.6 & 14.4 & 29.1 & 69.8 & 27.3 & \orangetextbf{81.0} & 45.2 & 32.3 & 75.1 & 88.3 & 25.8 & 35.2 \\
 & \Nfive & \orangetextbf{51.6} & \orangetextbf{35.3} & \orangetextbf{73.8} & \orangetextbf{45.1} & \orangetextbf{16.4} & \orangetextbf{32.5} & \orangetextbf{77.1} & \orangetextbf{35.0} & 72.7 & \orangetextbf{51.3} & \orangetextbf{40.6} & 74.1 & 89.1 & \orangetextbf{27.2} & \orangetextbf{39.8} \\
\cmidrule(lr){1-17}
\multirow{3}{*}{68M} & \ettin & 52.8 & 34.4 & 70.8 & 39.3 & 16.1 & \orangetextbf{38.0} & 81.0 & \orangetextbf{31.5} & 81.5 & 56.5 & 40.9 & 78.3 & 90.6 & 27.7 & \orangetextbf{43.8} \\
 & \Nzero & 52.9 & 33.1 & 72.0 & 38.3 & 15.9 & 36.5 & 77.2 & 29.9 & \orangetextbf{82.7} & \orangetextbf{57.6} & 39.9 & \orangetextbf{79.2} & \orangetextbf{90.9} & \orangetextbf{34.5} & 43.5 \\
 & \Nfive & \orangetextbf{53.0} & \orangetextbf{37.7} & \orangetextbf{73.6} & \orangetextbf{47.1} & \orangetextbf{17.6} & 37.0 & \orangetextbf{82.1} & 28.2 & 71.7 & 57.1 & \orangetextbf{42.1} & 75.7 & \orangetextbf{90.9} & 28.5 & 43.0 \\
\cmidrule(lr){1-17}
\multirow{3}{*}{150M} & \ettin & 53.8 & 34.3 & 69.2 & 41.4 & 15.8 & 40.9 & 80.4 & 28.0 & \orangetextbf{84.3} & 59.2 & 41.0 & 79.8 & 90.5 & \orangetextbf{34.5} & 43.0 \\
 & \Nzero & 55.6 & 35.9 & 76.8 & 44.9 & 17.2 & \orangetextbf{42.6} & 83.2 & \orangetextbf{32.0} & 84.0 & 59.7 & 43.6 & \orangetextbf{80.4} & \orangetextbf{91.8} & 30.5 & \orangetextbf{45.6} \\
 & \Nfive & \orangetextbf{55.7} & \orangetextbf{37.1} & \orangetextbf{77.5} & \orangetextbf{49.7} & \orangetextbf{17.5} & 40.1 & \orangetextbf{83.9} & 31.7 & 79.6 & \orangetextbf{60.7} & \orangetextbf{43.8} & 77.0 & 91.5 & 33.4 & 44.1 \\
\midrule
\multicolumn{17}{l}{\textit{Sparse}} \\
\multirow{3}{*}{17M} & \ettin & 47.4 & 30.1 & 68.2 & \orangetextbf{49.2} & 13.3 & 29.3 & 57.6 & \orangetextbf{28.0} & \orangetextbf{80.1} & 39.9 & 31.1 & \orangetextbf{73.9} & 86.6 & \orangetextbf{28.4} & 34.0 \\
 & \Nzero & 46.2 & 30.5 & 66.0 & 47.8 & 13.0 & 28.1 & 57.3 & 26.1 & 79.3 & 36.6 & 30.4 & 72.8 & \orangetextbf{86.9} & 25.9 & 33.4 \\
 & \Nfive & \orangetextbf{48.3} & \orangetextbf{35.6} & \orangetextbf{70.2} & 46.8 & \orangetextbf{15.1} & \orangetextbf{29.7} & \orangetextbf{68.7} & 25.0 & 74.0 & \orangetextbf{48.5} & \orangetextbf{38.9} & 70.3 & 84.9 & 20.7 & \orangetextbf{37.4} \\
\cmidrule(lr){1-17}
\multirow{3}{*}{68M} & \ettin & \orangetextbf{51.7} & 33.2 & 68.9 & \orangetextbf{52.2} & 14.5 & \orangetextbf{35.6} & 69.7 & \orangetextbf{28.4} & \orangetextbf{81.4} & 50.2 & 37.8 & \orangetextbf{76.2} & \orangetextbf{89.6} & \orangetextbf{34.4} & \orangetextbf{41.7} \\
 & \Nzero & 49.4 & 32.7 & \orangetextbf{71.6} & 51.1 & 14.1 & 33.1 & 64.5 & 22.4 & 80.9 & 42.0 & 33.8 & 74.5 & 88.7 & 33.4 & 39.1 \\
 & \Nfive & 51.3 & \orangetextbf{36.4} & \orangetextbf{71.6} & 51.9 & \orangetextbf{16.1} & 33.2 & \orangetextbf{72.2} & 26.7 & 78.3 & \orangetextbf{52.7} & \orangetextbf{40.5} & 72.4 & 87.0 & 27.9 & 40.2 \\
\cmidrule(lr){1-17}
\multirow{3}{*}{150M} & \ettin & \orangetextbf{54.1} & 35.2 & 70.4 & \orangetextbf{56.7} & 15.5 & \orangetextbf{41.0} & 72.1 & 28.3 & \orangetextbf{84.6} & 55.1 & \orangetextbf{40.7} & \orangetextbf{77.2} & \orangetextbf{90.2} & 36.7 & \orangetextbf{43.2} \\
 & \Nzero & 54.0 & 35.3 & \orangetextbf{73.9} & 53.8 & 16.3 & 38.6 & 76.6 & \orangetextbf{30.8} & 83.3 & 50.0 & 39.5 & 76.9 & 89.8 & \orangetextbf{37.0} & 42.6 \\
 & \Nfive & 53.0 & \orangetextbf{36.5} & 71.1 & 54.0 & \orangetextbf{16.8} & 37.1 & \orangetextbf{80.3} & 24.6 & 79.3 & \orangetextbf{55.9} & \orangetextbf{40.7} & 73.7 & 87.3 & 31.5 & 41.7 \\
\bottomrule
\end{tabular}
\end{adjustbox}
\end{table}

% Generated by tables/scripts/make_tables.py -- do not edit by hand.
\begin{table}[t]
\centering
\caption{Recall@100 ($\times 100$) on each \beir dataset. Avg.: mean over the 13 datasets other than \msmarco. Sparse document vectors are pruned to their top 256 terms. \orangetextbf{Green}: best backbone for a given size and paradigm.}
\label{tab:beir-recall}
\small
\setlength{\tabcolsep}{3.5pt}
\begin{adjustbox}{max width=\textwidth}
\begin{tabular}{llrrrrrrrrrrrrrrr}
\toprule
Size & Model & Avg. & NFC & SciFact & ArguAna & SCIDOCS & FiQA & Covid & Touch\'e & Quora & NQ & DBPedia & HotpotQA & FEVER & C-FEVER & \msmarco \\
\midrule
\multicolumn{17}{l}{\textit{Dense}} \\
\multirow{3}{*}{17M} & \ettin & 64.5 & 26.1 & 93.6 & 90.7 & 32.2 & 60.1 & 12.5 & 48.2 & \orangetextbf{98.1} & 88.2 & 49.0 & \orangetextbf{88.4} & \orangetextbf{97.2} & 53.4 & 70.8 \\
 & \Nzero & 64.5 & 28.0 & 92.4 & 88.9 & 34.6 & 60.4 & 12.8 & 48.4 & 98.0 & 88.7 & 48.3 & 88.3 & 97.0 & 53.0 & 70.7 \\
 & \Nfive & \orangetextbf{67.0} & \orangetextbf{32.1} & \orangetextbf{96.3} & \orangetextbf{93.2} & \orangetextbf{37.3} & \orangetextbf{63.0} & \orangetextbf{13.9} & \orangetextbf{51.6} & 96.6 & \orangetextbf{91.7} & \orangetextbf{53.4} & 86.3 & 97.0 & \orangetextbf{58.7} & \orangetextbf{81.3} \\
\cmidrule(lr){1-17}
\multirow{3}{*}{68M} & \ettin & 62.5 & 23.7 & 87.7 & 94.7 & 28.8 & \orangetextbf{63.4} & 12.1 & 45.8 & \orangetextbf{98.7} & 78.2 & 38.8 & \orangetextbf{80.8} & \orangetextbf{96.5} & 62.8 & 85.8 \\
 & \Nzero & 61.2 & 24.9 & 88.5 & 94.5 & 28.3 & 58.5 & 11.7 & 45.8 & 97.8 & 75.2 & 34.6 & 78.0 & 95.7 & 62.0 & 82.8 \\
 & \Nfive & \orangetextbf{65.1} & \orangetextbf{30.5} & \orangetextbf{93.6} & \orangetextbf{95.0} & \orangetextbf{34.6} & 61.5 & \orangetextbf{13.1} & \orangetextbf{47.2} & 94.4 & \orangetextbf{89.9} & \orangetextbf{47.7} & 79.2 & \orangetextbf{96.5} & \orangetextbf{62.9} & \orangetextbf{86.8} \\
\cmidrule(lr){1-17}
\multirow{3}{*}{150M} & \ettin & 66.0 & 26.6 & 89.8 & 96.0 & 31.3 & \orangetextbf{71.7} & 13.9 & \orangetextbf{48.9} & \orangetextbf{99.2} & 86.2 & 45.2 & \orangetextbf{83.4} & \orangetextbf{97.1} & \orangetextbf{68.5} & 88.8 \\
 & \Nzero & 64.9 & 27.4 & 93.6 & 95.2 & 33.0 & 67.3 & 13.5 & 48.2 & 98.7 & 81.5 & 40.3 & 81.6 & 96.7 & 66.5 & 87.0 \\
 & \Nfive & \orangetextbf{67.8} & \orangetextbf{32.1} & \orangetextbf{95.0} & \orangetextbf{96.8} & \orangetextbf{39.0} & 69.0 & \orangetextbf{14.7} & 47.8 & 98.0 & \orangetextbf{92.9} & \orangetextbf{50.4} & 81.9 & 97.0 & 67.1 & \orangetextbf{89.1} \\
\midrule
\multicolumn{17}{l}{\textit{Late interaction}} \\
\multirow{3}{*}{17M} & \ettin & 63.5 & 26.0 & 92.4 & 85.5 & 32.4 & 60.8 & 12.1 & 47.2 & 97.6 & 88.6 & 47.2 & \orangetextbf{88.1} & \orangetextbf{97.1} & 50.8 & 83.9 \\
 & \Nzero & 63.3 & 26.6 & 92.7 & 84.7 & 33.6 & 58.5 & 12.6 & 48.8 & \orangetextbf{97.9} & 85.5 & 45.0 & 87.2 & 96.8 & 53.3 & 79.3 \\
 & \Nfive & \orangetextbf{66.7} & \orangetextbf{32.2} & \orangetextbf{94.9} & \orangetextbf{92.0} & \orangetextbf{37.8} & \orangetextbf{62.2} & \orangetextbf{14.1} & \orangetextbf{51.4} & 96.3 & \orangetextbf{90.4} & \orangetextbf{55.4} & 86.5 & 97.0 & \orangetextbf{56.9} & \orangetextbf{86.4} \\
\cmidrule(lr){1-17}
\multirow{3}{*}{68M} & \ettin & 66.4 & 27.8 & 93.8 & 88.5 & 36.5 & 65.9 & 14.1 & 49.8 & 98.5 & 92.7 & 53.8 & 89.1 & \orangetextbf{97.6} & 55.8 & \orangetextbf{89.8} \\
 & \Nzero & 66.5 & 27.5 & 92.4 & 87.9 & 36.1 & \orangetextbf{66.6} & 13.8 & 49.1 & \orangetextbf{98.7} & 92.8 & 51.6 & \orangetextbf{89.5} & \orangetextbf{97.6} & \orangetextbf{61.4} & 89.3 \\
 & \Nfive & \orangetextbf{67.9} & \orangetextbf{33.0} & \orangetextbf{95.0} & \orangetextbf{93.9} & \orangetextbf{39.4} & 65.8 & \orangetextbf{14.6} & \orangetextbf{50.3} & 96.7 & \orangetextbf{93.3} & \orangetextbf{56.0} & 87.4 & 97.5 & 59.3 & 88.9 \\
\cmidrule(lr){1-17}
\multirow{3}{*}{150M} & \ettin & 67.3 & 27.9 & 92.4 & 90.5 & 36.1 & 70.3 & 14.1 & 48.1 & 98.6 & 93.5 & 52.3 & 90.4 & 97.7 & 62.4 & 89.1 \\
 & \Nzero & 68.6 & 29.7 & 95.2 & 92.7 & 39.2 & \orangetextbf{70.9} & 15.9 & \orangetextbf{50.8} & \orangetextbf{99.0} & 94.3 & 54.0 & \orangetextbf{90.8} & \orangetextbf{97.8} & 61.1 & \orangetextbf{91.3} \\
 & \Nfive & \orangetextbf{69.4} & \orangetextbf{33.4} & \orangetextbf{96.0} & \orangetextbf{95.4} & \orangetextbf{39.8} & 69.3 & \orangetextbf{16.3} & 50.1 & 98.5 & \orangetextbf{94.6} & \orangetextbf{57.2} & 88.4 & \orangetextbf{97.8} & \orangetextbf{65.3} & 90.6 \\
\midrule
\multicolumn{17}{l}{\textit{Sparse}} \\
\multirow{3}{*}{17M} & \ettin & 63.1 & 26.2 & 94.1 & 95.7 & 31.9 & 59.1 & 10.4 & \orangetextbf{47.4} & \orangetextbf{97.9} & 79.3 & 43.2 & \orangetextbf{86.0} & \orangetextbf{96.7} & \orangetextbf{52.7} & 78.6 \\
 & \Nzero & 62.1 & 26.8 & 93.0 & 96.2 & 32.1 & 57.6 & 10.6 & 45.4 & 97.4 & 76.1 & 41.4 & 85.6 & 96.6 & 48.2 & 77.0 \\
 & \Nfive & \orangetextbf{64.6} & \orangetextbf{31.7} & \orangetextbf{95.1} & \orangetextbf{96.8} & \orangetextbf{35.8} & \orangetextbf{60.0} & \orangetextbf{12.4} & 43.6 & 96.9 & \orangetextbf{88.0} & \orangetextbf{52.4} & 83.7 & 96.4 & 47.6 & \orangetextbf{84.3} \\
\cmidrule(lr){1-17}
\multirow{3}{*}{68M} & \ettin & 65.9 & 27.4 & 92.6 & 96.9 & 34.0 & \orangetextbf{65.7} & 12.5 & \orangetextbf{49.4} & \orangetextbf{98.4} & 88.2 & 49.2 & \orangetextbf{87.9} & \orangetextbf{97.4} & \orangetextbf{57.6} & \orangetextbf{87.1} \\
 & \Nzero & 64.6 & 27.7 & \orangetextbf{94.2} & 96.2 & 34.4 & 63.1 & 11.9 & 45.9 & 98.3 & 81.5 & 45.7 & 86.5 & 97.1 & 56.9 & 85.2 \\
 & \Nfive & \orangetextbf{66.3} & \orangetextbf{33.2} & 93.9 & \orangetextbf{97.4} & \orangetextbf{36.6} & 61.6 & \orangetextbf{13.6} & 48.0 & 97.8 & \orangetextbf{90.7} & \orangetextbf{53.3} & 84.5 & 97.1 & 53.9 & 86.9 \\
\cmidrule(lr){1-17}
\multirow{3}{*}{150M} & \ettin & 67.6 & 29.0 & 92.3 & 97.7 & 36.4 & \orangetextbf{69.4} & 13.6 & 49.1 & \orangetextbf{99.0} & 91.8 & 53.6 & \orangetextbf{88.8} & \orangetextbf{97.6} & 60.7 & \orangetextbf{89.8} \\
 & \Nzero & 67.7 & 29.1 & 94.9 & 97.4 & \orangetextbf{38.1} & 68.4 & 14.3 & \orangetextbf{49.9} & 98.9 & 89.4 & 50.6 & 88.6 & \orangetextbf{97.6} & \orangetextbf{62.5} & 88.7 \\
 & \Nfive & \orangetextbf{68.2} & \orangetextbf{33.1} & \orangetextbf{96.0} & \orangetextbf{98.2} & 37.6 & 68.5 & \orangetextbf{15.4} & 48.3 & 98.2 & \orangetextbf{92.6} & \orangetextbf{54.0} & 85.7 & 97.2 & 61.8 & 88.6 \\
\bottomrule
\end{tabular}
\end{adjustbox}
\end{table}

\section{Qualitative Analysis Details}
\label{app:qualitative}

\begin{figure}[ht!]
  \centering
  \includegraphics[width=\textwidth]{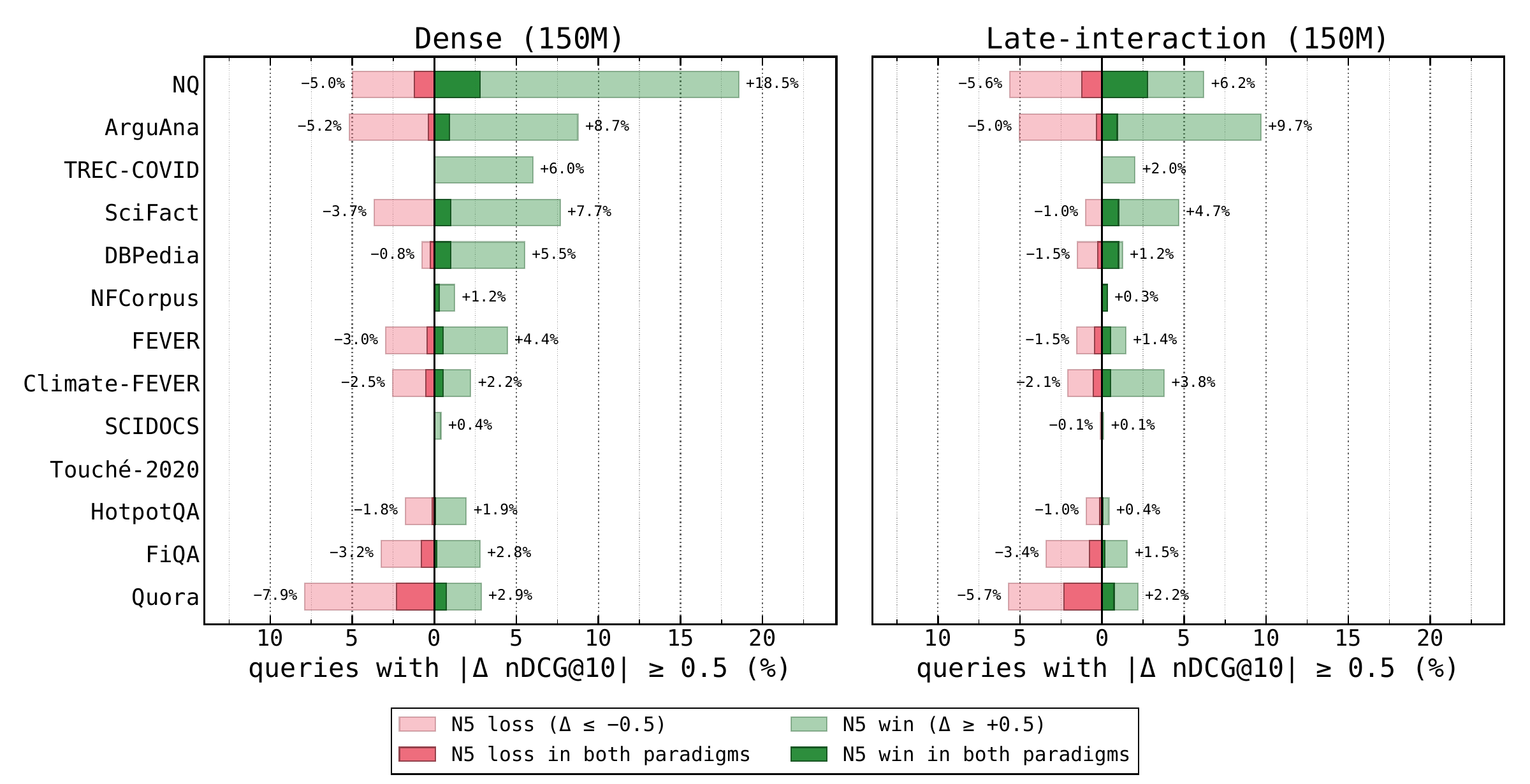}
  \caption{Share of \beirthirteen queries whose nDCG@10 changes substantially ($|\Delta| \ge 0.50$, where $\Delta = \mathrm{nDCG@10}_{\Nfive} - \mathrm{nDCG@10}_{\Nzero}$) for the 150M dense \textit{(Left)} and late-interaction \textit{(Right)} retrievers. Dark inner bars mark queries whose nDCG@10 changes by at least 0.50 in the same direction for both retrievers. Datasets are ordered by net rate of large changes (improvements minus degradations), averaged over the two retrievers.}
  \label{fig:qual-flips}
\end{figure}

Figure~\ref{fig:qual-flips} shows, for each \beirthirteen dataset, the share of queries whose nDCG@10 changes by at least 0.50 between the 150M \Nzero and \Nfive models. It also highlights the subset of these queries that change in the same direction for both dense and late-interaction retrieval.
Table~\ref{tab:qual-examples} lists representative queries that improve under both settings and representative failure cases, along with each query after \Nfive normalization and the rank of its highest-grade relevant document.

\begin{table}[ht!]
\centering
\caption{Representative large per-query changes for the 150M retrievers on \beirthirteen (\Nzero $\rightarrow$ \Nfive). Ranks give the position of the highest-grade relevant document in the top 1000 under each model ($>1K$: not in the top 1000).}
\label{tab:qual-examples}
\small
\setlength{\tabcolsep}{4pt}
\begin{adjustbox}{max width=\textwidth}
\begin{tabular}{ll p{0.34\textwidth} p{0.25\textwidth} rr}
\toprule
Dataset & Mechanism & Raw query (\Nzero) & \Nfive input & Dense rk & Late rk \\
\midrule
\multicolumn{6}{l}{\textit{\Nfive improvements}} \\
HotpotQA & All-caps split & \textit{WHICH GROUP OF PEOPLE NICKNAMED THE US ARMYS REGIMENT ``BUFFALO SOLDIERS'' \dots} & \texttt{which group peopl nicknam us armi regiment buffalo soldier \dots} & $>$1K $\rightarrow$ 1 & $>$1K $\rightarrow$ 1 \\
Quora & Mixed-case split & \textit{What does it actually means to be SUCCESSFUL?} & \texttt{what doe actual mean success} & 27 $\rightarrow$ 1 & 16 $\rightarrow$ 1 \\
NQ & Lowercase entity & \textit{what was the original purpose of the kremlin} & \texttt{what origin purpos kremlin} & $>$1K $\rightarrow$ 1 & 40 $\rightarrow$ 1 \\
FEVER & Diacritics & \textit{Edouard Seguin is remembered for his work with adults.} & \texttt{edouard seguin rememb his work adult} & 41 $\rightarrow$ 2 & 72 $\rightarrow$ 1 \\
FiQA & Punct.\ + stem & \textit{Can I calculate stock value with Williams\%R if I know the last set?} & \texttt{can i calcul stock valu william r i know last set} & 37 $\rightarrow$ 1 & 87 $\rightarrow$ 1 \\
SciFact & Stemming & \textit{The treatment of cancer patients with co-IR blockade precipitates adverse autoimmune events.} & \texttt{treatment cancer patient coir blockad precipit advers autoimmun event} & 26 $\rightarrow$ 1 & 4 $\rightarrow$ 1 \\
\midrule
\multicolumn{6}{l}{\textit{\Nfive failures}} \\
NQ & Stopword entity & \textit{when did the second it movie come out} & \texttt{when did second movi come out} & 1 $\rightarrow$ $>$1K & 1 $\rightarrow$ $>$1K \\
FiQA & Stopword entity & \textit{Am I required to have a lawyer create / oversee creation of my will?} & \texttt{am i requir have lawyer creat overse creation my} & 1 $\rightarrow$ 80 & 2 $\rightarrow$ 72 \\
HotpotQA & Hyphen + stopword & \textit{What location under Charing Cross railway station did G-A-Y move to?} & \texttt{what locat under chare cross railway station did g y move} & 1 $\rightarrow$ 26 & 1 $\rightarrow$ 9 \\
FEVER & Title / case lost & \textit{The Office (US) is about science.} & \texttt{offic us about scienc} & 1 $\rightarrow$ $>$1K & 1 $\rightarrow$ 40 \\
HotpotQA & Quotes / stem lost & \textit{``The Parasite'' is a kind of text that has how many words?} & \texttt{parasit kind text has how mani word} & 1 $\rightarrow$ 7 & 1 $\rightarrow$ 13 \\
Quora & Stem + syntax & \textit{How useful are Khan Academy's courses?} & \texttt{how use khan academi cours} & 1 $\rightarrow$ 29 & 1 $\rightarrow$ 15 \\
\bottomrule
\end{tabular}
\end{adjustbox}
\end{table}

\section{Training Details}
\label{app:hyper}
\begin{table}[ht!]
\centering
\caption{Composition of the 96B-token pretraining corpus (\Nfive arm), by source. Tokens are counted
with \texttt{bpe\_n5\_v50368} after level-5 normalization; characters are counted on the raw text.}
\small
\begin{tabular}{lrrrrrr}
\toprule
 & \multicolumn{2}{c}{Tokens} & \multicolumn{2}{c}{Raw characters} & \multicolumn{2}{c}{Documents} \\
\cmidrule(lr){2-3} \cmidrule(lr){4-5} \cmidrule(lr){6-7}
Source & (B) & (\%) & (B) & (\%) & (M) & (\%) \\
\midrule
DCLM (Dolmino) & 54.43 & 56.6 & 447.2 & 58.2 & 76.02 & 41.8 \\
peS2o          & 20.92 & 21.7 & 173.8 & 22.6 & 60.64 & 33.3 \\
arXiv          & 13.18 & 13.7 &  86.8 & 11.3 & 27.31 & 15.0 \\
CC-News        &  2.94 &  3.1 &  22.8 &  3.0 &  9.43 &  5.2 \\
Books          &  2.57 &  2.7 &  20.3 &  2.6 &  0.68 &  0.4 \\
Wikipedia      &  2.03 &  2.1 &  16.1 &  2.1 &  7.73 &  4.2 \\
Textbooks      &  0.13 &  0.1 &   1.0 &  0.1 &  0.03 & $<$0.1 \\
\midrule
Total          & 96.21 & 100  & 768.0 & 100  & 181.85 & 100 \\
\bottomrule
\end{tabular}
\label{tab:pretrain-corpus}
\end{table}

\begin{table}[ht!]
  \centering
  \caption{Pretraining hyperparameters. \Nzero and \Nfive models of the same size share every setting except the tokenizer and the input normalization.}
  \label{tab:pretrain-hparams}
  \small
  \begin{tabular}{lccc}
    \toprule
                              & 17M & 68M & 150M \\
    \midrule
    \multicolumn{4}{l}{\textit{Architecture}} \\
    Layers                    & 7    & 19   & 22   \\
    Hidden size               & 256  & 512  & 768  \\
    Intermediate size (GLU)   & 384  & 768  & 1152 \\
    Attention heads           & 4    & 8    & 12   \\
    Head dimension            & \multicolumn{3}{c}{64} \\
    Vocabulary size           & \multicolumn{3}{c}{50,368} \\
    Sequence length           & \multicolumn{3}{c}{512} \\
    Attention                 & \multicolumn{3}{c}{local (window 128), global every 3 layers} \\
    Positional encoding       & \multicolumn{3}{c}{RoPE ($\theta = 10^4$)} \\
    Activation / norm         & \multicolumn{3}{c}{GeGLU / pre-LayerNorm (no bias)} \\
    Dropout (attn.\ out / other) & \multicolumn{3}{c}{0.1 / 0.0} \\
    \midrule
    \multicolumn{4}{l}{\textit{Training}} \\
    Training tokens           & 20B  & 40B  & 96B \\
    Batch size (sequences)    & 1024 & 1024 & 4608 \\
    Batch size (tokens)       & 0.5M & 0.5M & 2.4M \\
    Batch-size warmup         & --   & --   & 3B tokens \\
    Masking rate              & 30\% & 30\% & 30\% \\
    Optimizer                 & \multicolumn{3}{c}{StableAdamW, $\beta = (0.9, 0.98)$, $\epsilon = 10^{-6}$} \\
    Peak learning rate        & $1\times10^{-3}$ & $1\times10^{-3}$ & $8\times10^{-4}$ \\
    Weight decay              & $3\times10^{-4}$ & $1\times10^{-5}$ & $1\times10^{-5}$ \\
    LR schedule               & \multicolumn{3}{c}{warmup--stable--decay} \\
    Warmup / decay            & \multicolumn{3}{c}{3\% / 20\% of tokens, linear decay to 0} \\
    Precision                 & \multicolumn{3}{c}{bf16 mixed} \\
    \bottomrule
  \end{tabular}
\end{table}

\begin{table}[ht!]
\centering
\caption{Contrastive pretraining (CPT) hyperparameters for the 17M and 150M \Nfive models (\racine).}
\label{tab:cpt-hparams}
\small
\begin{tabular}{lccc}
\toprule
 & \textbf{Dense} & \textbf{Late interaction} & \textbf{Sparse} \\
\midrule
Training data      & \multicolumn{3}{c}{lightonai/embeddings-pre-training-curated, 1 epoch (40{,}572 steps, $\alpha = 0.5$)} \\
Optimizer          & \multicolumn{3}{c}{AdamW, linear decay, 5\% warmup, no weight decay} \\
Precision          & \multicolumn{3}{c}{bf16} \\
Batch size         & \multicolumn{3}{c}{16{,}384 (4{,}096 $\times$ 4 GPUs, GradCache)} \\
Negatives          & \multicolumn{3}{c}{in-batch (gathered across GPUs), no hard negatives} \\
Learning rate      & \multicolumn{3}{c}{$2\cdot10^{-4}$} \\
Loss               & InfoNCE & InfoNCE & InfoNCE + FLOPS \\
Temperature        & 0.02 & 0.02 & 6 \\
Similarity         & cosine & MaxSim (cosine) & dot product \\
Pooling            & cls & -- & max \\
Output dim.        & hidden & 64 per token & $|V|$ \\
Max query / doc length & 128 / 256 & \begin{tabular}[c]{@{}c@{}}64 / 512 (17M)\\ 32 / 256 (150M)\end{tabular} & 128 / 256 \\
\midrule
\multicolumn{4}{l}{\emph{Sparse only}} \\
FLOPS weight (query / doc) & \multicolumn{3}{r}{\begin{tabular}[c]{@{}r@{}}$10^{-3}$ / $10^{-3}$ (17M), $3\cdot10^{-3}$ / $3\cdot10^{-3}$ (150M),\\ quadratic ramp-up over 30\% of steps\end{tabular}} \\
Logit shift                & \multicolumn{3}{r}{6 (17M) / 11 (150M)} \\
Per-position top-$k$       & \multicolumn{3}{r}{none (17M) / 32 (150M)} \\
Vocab folding              & \multicolumn{3}{r}{none (17M) / \texttt{case\_space} (150M)} \\
Inference pruning (query / doc) & \multicolumn{3}{r}{top-64 / top-512 dimensions} \\
\bottomrule
\end{tabular}
\end{table}

\begin{table}[ht!]
\centering
\caption{Fine-tuning hyperparameters. The same settings are used for the \Nzero, \Nfive, and \ettin backbones at each size.}
\label{tab:finetune-hparams}
\small
\begin{tabular}{lccc}
\toprule
 & \textbf{Dense} & \textbf{Late interaction} & \textbf{Sparse} \\
\midrule
Training data      & \multicolumn{3}{c}{lightonai/embeddings-fine-tuning, 1 epoch} \\
Optimizer          & \multicolumn{3}{c}{AdamW, linear decay, 5\% warmup, no weight decay} \\
Precision          & \multicolumn{3}{c}{bf16} \\
Batch size         & \multicolumn{3}{c}{64} \\
Negatives          & \multicolumn{3}{c}{7 hard (sampled from top-50) + in-batch} \\
Learning rate      & $6\cdot10^{-5}$ & \begin{tabular}[c]{@{}c@{}}$6\cdot10^{-5}$ (17M)\\ $4\cdot10^{-5}$ (68M, 150M)\end{tabular} & $6\cdot10^{-5}$ \\
Loss               & InfoNCE & InfoNCE & InfoNCE + FLOPS \\
Temperature        & 0.02 & 0.02 & 6 \\
Similarity         & cosine & MaxSim (cosine) & dot product \\
Pooling            & cls & -- & max \\
Output dim.        & hidden & 128 per token & $|V|$ \\
Max query / doc length & 128 / 512 & 32 / 300 & 128 / 512 \\
\midrule
\multicolumn{4}{l}{\emph{Sparse only}} \\
FLOPS weight (query / doc) & \multicolumn{3}{r}{$10^{-3}$ / $10^{-3}$, quadratic ramp-up over 30\% of steps} \\
Per-position top-$k$       & \multicolumn{3}{r}{12} \\
Inference pruning (query / doc) & \multicolumn{3}{r}{top-64 / top-512 dimensions} \\
\bottomrule
\end{tabular}
\end{table}

\begin{table}[ht!]
\centering
\caption{Hyperparameter search for the 17M sparse retrievers. Starting from the recipe of Table~\ref{tab:finetune-hparams} (learning rate $6\cdot10^{-5}$, per-position top-$k$ 12, FLOPS weight $10^{-3}$), we change one setting at a time, with one seed per run. Scores are \beirthirteen nDCG@10 with exact retrieval.
\emph{Full}: query / document vectors pruned to 64 / 256 terms. \emph{Pruned}: queries pruned to 32 terms and documents to 64, 128 and 256 terms, averaged over the three caps (Figure~\ref{fig:sparse-pareto}).
Output folding merges the output weights of the case and word-start variants of each token.
--: not run. Bold: best value per column.
The \ettin recipe row corresponds to the checkpoint in Table~\ref{tab:main}; the other runs use the logit shifts of Table~\ref{tab:logit-shift}, rounded up to integers (6 for \Nfive, 8 for \Nzero).}
\label{tab:sparse-search17m}
\small
\begin{tabular}{lcccccc}
\toprule
 & \multicolumn{2}{c}{\Nfive} & \multicolumn{2}{c}{\ettin} & \multicolumn{2}{c}{\Nzero} \\
\cmidrule(lr){2-3}\cmidrule(lr){4-5}\cmidrule(lr){6-7}
 & Full & Pruned & Full & Pruned & Full & Pruned \\
\midrule
Recipe                         & 48.2 & 44.2 & 47.3 & 43.5 & 46.9 & 42.5 \\
\midrule
Learning rate $3\cdot10^{-5}$    & 48.1 & --   & --   & --   & 46.7 & --   \\
Learning rate $1.2\cdot10^{-4}$  & 47.3 & --   & --   & --   & 45.7 & --   \\
Learning rate $3\cdot10^{-4}$    & 44.6 & --   & --   & --   & 42.8 & --   \\
\midrule
Per-position top-$k$ 4         & 45.7 & --   & --   & --   & 44.9 & --   \\
Per-position top-$k$ 8         & 47.7 & 44.8 & --   & --   & --   & --   \\
Per-position top-$k$ 16        & \textbf{48.5} & 43.9 & -- & -- & -- & -- \\
Per-position top-$k$ 24        & 47.8 & --   & 47.1 & --   & \textbf{47.1} & -- \\
\midrule
Output folding                 & 47.8 & --   & \textbf{47.7} & -- & 46.8 & -- \\
\midrule
FLOPS $3\cdot10^{-4}$          & 47.8 & 43.8 & --   & --   & 46.2 & 41.4 \\
FLOPS $3\cdot10^{-3}$          & 48.4 & 44.6 & 47.5 & 43.9 & \textbf{47.1} & 43.1 \\
FLOPS $10^{-2}$                & 48.0 & 44.8 & 47.0 & 44.4 & 46.6 & 43.0 \\
FLOPS $3\cdot10^{-2}$          & 47.9 & \textbf{45.4} & 47.0 & \textbf{44.7} & 45.9 & \textbf{43.3} \\
\bottomrule
\end{tabular}
\end{table}

\begin{table}[ht!]
\centering
\caption{Logit shift $\theta$ used by the sparse encoder, $w = \log(1 + \mathrm{ReLU}(\ell - \theta))$ --- computed as the 99.9$th$ quantile of the logit values.}
\label{tab:logit-shift}
\small
\begin{tabular}{lrrr}
\toprule
 & \textbf{17M} & \textbf{68M} & \textbf{150M} \\
\midrule
\Nzero    & 7.5 & 5.0    & 13.0   \\
\Nfive    & 5.5 & 5.0    & 10.0   \\
\ettin & 11.0  & 10.0   & 12.5 \\
\bottomrule
\end{tabular}
\end{table}
\begin{table}[t]
\centering
\small
\caption{Effect of pruning sparse document vectors to their top 256 terms (\beirthirteen means). Each cell gives the value without the cap (512) $\rightarrow$ with the 256 cap, followed by the change. The last column gives average document non-zeros before and after the cap.}
\label{tab:sparse-topkd256}
\begin{tabular}{lccc}
\toprule
Model & nDCG@10, 512 $\rightarrow$ 256 & R@100, 512 $\rightarrow$ 256 & Doc non-zeros \\
\midrule
17M-\Nzero     & 47.5 $\rightarrow$ 46.2 (\textminus1.3) & 63.2 $\rightarrow$ 62.1 (\textminus1.1) & 502 $\rightarrow$ 228 \\
17M-\Nfive     & 49.2 $\rightarrow$ 48.3 (\textminus0.9) & 65.6 $\rightarrow$ 64.6 (\textminus1.0) & 373 $\rightarrow$ 221 \\
\ettin-17M  & 48.1 $\rightarrow$ 47.4 (\textminus0.7) & 63.7 $\rightarrow$ 63.1 (\textminus0.6) & 447 $\rightarrow$ 221 \\
\midrule
68M-\Nzero     & 50.9 $\rightarrow$ 49.4 (\textminus1.5) & 65.5 $\rightarrow$ 64.6 (\textminus1.0) & 543 $\rightarrow$ 230 \\
68M-\Nfive     & 51.6 $\rightarrow$ 51.3 (\textminus0.3) & 66.8 $\rightarrow$ 66.3 (\textminus0.6) & 369 $\rightarrow$ 219 \\
\ettin-68M  & 52.6 $\rightarrow$ 51.7 (\textminus0.8) & 66.4 $\rightarrow$ 65.9 (\textminus0.5) & 392 $\rightarrow$ 214 \\
\midrule
150M-\Nzero    & 54.7 $\rightarrow$ 54.0 (\textminus0.8) & 68.2 $\rightarrow$ 67.7 (\textminus0.6) & 344 $\rightarrow$ 209 \\
150M-\Nfive    & 53.1 $\rightarrow$ 53.0 (\textminus0.1) & 68.2 $\rightarrow$ 68.2 (\textminus0.0) & 254 $\rightarrow$ 198 \\
\ettin-150M & 55.1 $\rightarrow$ 54.1 (\textminus1.0) & 68.2 $\rightarrow$ 67.6 (\textminus0.6) & 408 $\rightarrow$ 217 \\
\bottomrule
\end{tabular}
\end{table}

\FloatBarrier
\section{Compute Accounting and Environmental Footprint}
\label{app:compute}

To provide transparent reporting of the full experimental cost behind this work, we audit all SLURM jobs using Gemini-Neon and report values below.

\subsection{Compute Budget and Experimental Artifact Inventory}

All GPU experiments ran on NVIDIA H100 80GB SXM5 nodes on Google Cloud Platform---\texttt{a3-highgpu} slices with 26~vCPUs and 235\,GB RAM per GPU.
This work consumed \textbf{9,641.2 H100 GPU-hours} ($\approx 402$~GPU-days) and \textbf{203,120 CPU-hours} (196,329~vCPU-hours co-allocated on GPU nodes and 7,233~vCPU-hours on CPU-only jobs) across \textbf{3,079 SLURM jobs} (1,507 GPU and 1,572 CPU jobs).

In total, the study produced \textbf{207 trained tokenizers}, \textbf{527 trained neural models}, and \textbf{958 evaluation and analysis jobs}:
\begin{itemize}[leftmargin=*,itemsep=2pt,topsep=2pt,label=\textbullet]
  \item \textbf{207 tokenizers:} 23 pretraining BPE tokenizers spanning normalization levels and vocabulary sizes 16K--200K, plus 184 intrinsic tokenizer-study tokenizers.
  \item \textbf{83 pretrained MLM encoders:} \modernbert-style backbones trained from scratch across three scales---50$\times$17M, 23$\times$68M, and 10$\times$150M.
  \item \textbf{32 contrastive pretraining (CPT) checkpoints:} 17M and 150M Dense, Late-Interaction, and Sparse checkpoints trained up to 8,192-token context.
  \item \textbf{412 supervised fine-tuned (SFT) retrievers:} balanced three-paradigm coverage comprising \textbf{153 Dense}, \textbf{129 Late-Interaction}, and \textbf{130 Sparse} models (sweeps, ablations, distillation, and release candidates).
  \item \textbf{958 evaluation \& analysis jobs:} \beirfifteen, \mteb-8192, domain retrieval suites, Tachiom serving latency tests, plus 88 dedicated sparse FLOPS/pruning/Triton.
\end{itemize}

\begin{figure}[t]
\centering
\includegraphics[width=0.92\textwidth]{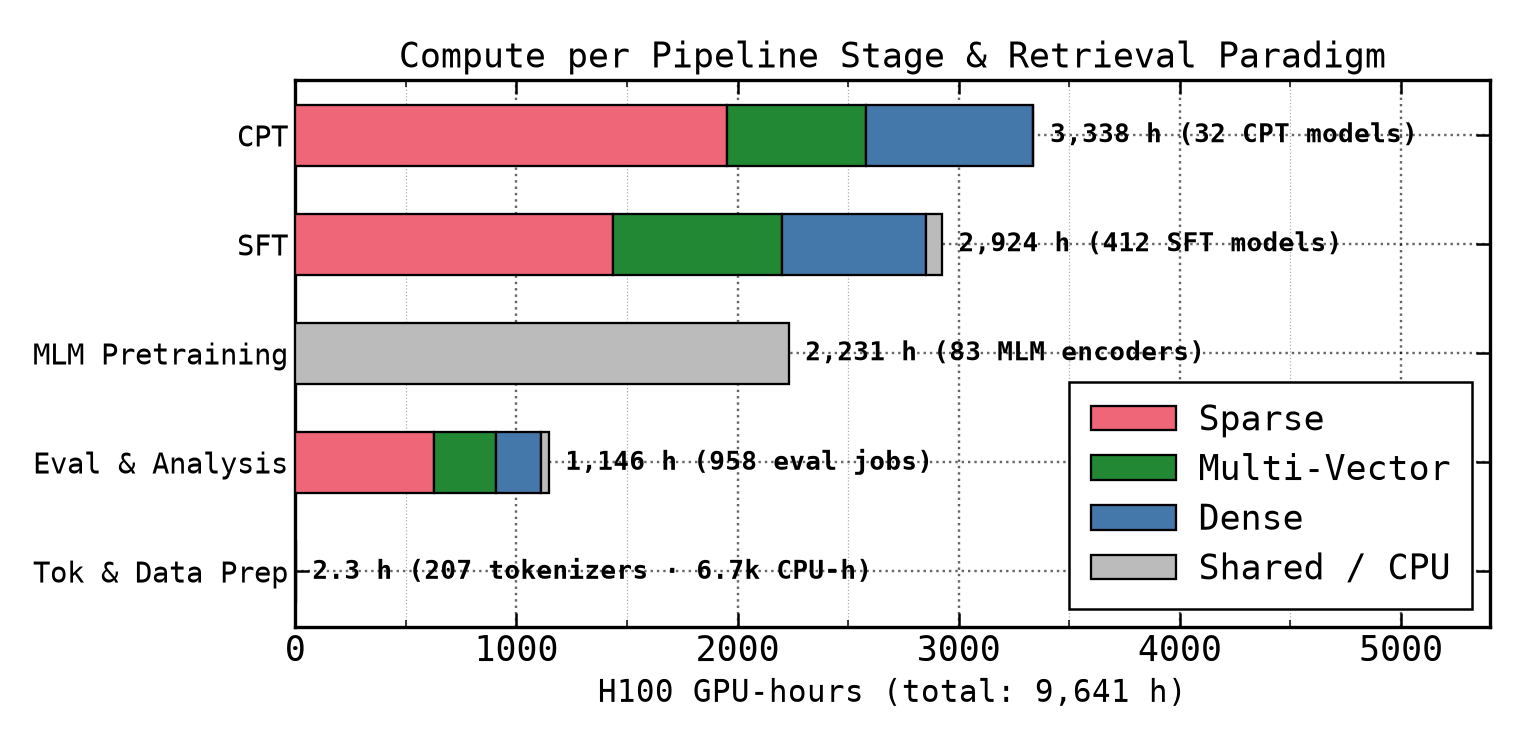}
\caption{Total H100 GPU-hours per pipeline stage decomposed by retrieval paradigm, annotated with total trained artifacts or evaluation jobs per stage (Oct~8 -- Dec~8, 2026; 9,641~H100 GPU-hours total).}
\label{fig:compute-stages}
\end{figure}

Table~\ref{tab:compute-stages} summarizes compute and artifact totals per stage, and Figure~\ref{fig:compute-stages} breaks down H100 GPU-hours by pipeline stage and retrieval paradigm.
Contrastive pretraining accounts for the largest compute share (34.6\%, 3,338~GPU-hours), followed by supervised fine-tuning (30.3\%, 2,924~GPU-hours), MLM pretraining from scratch (23.1\%, 2,231~GPU-hours), and evaluation and analysis (11.9\%, 1,146~GPU-hours at a 98.2\% completion rate), while tokenizer training was almost entirely CPU-bound (6,738~CPU-hours, 2.3~GPU-hours).

\begin{table}[t]
\centering
\caption{End-to-end compute and trained artifact audit across all five experimental stages.}
\label{tab:compute-stages}
\small
\setlength{\tabcolsep}{4.5pt}
\begin{adjustbox}{max width=\textwidth}
\begin{tabular}{l r rrr l}
\toprule
Stage & Artifacts & Jobs & GPU-hrs & CPU-hrs & Breakdown \\
\midrule
Tokenizer \& Data Prep  & \textbf{207} tok.   & 1,362 &     2.3 &   6,738 & 23 pretrain + 184 intrinsic study \\
MLM Pretraining         & \textbf{83} enc.    &   134 & 2,231.1 &  50,911 & 50$\times$17M, 23$\times$68M, 10$\times$150M  \\
Contrastive Pretraining & \textbf{32} ckpt.   &   109 & 3,338.1 &  40,710 & 17M \& 150M Dense/Late/Sparse (up to 8K) \\
Supervised Fine-Tuning  & \textbf{412} mod.   &   516 & 2,923.9 &  76,033 & 153 Dense, 129 Late-Interaction, 130 Sparse \\
Evaluation \& Analysis  & \textbf{958} runs   &   958 & 1,145.8 &  28,728 & \beir/\mteb/domain/serving + 88 ablations \\
\midrule
\textbf{Total}          & \textbf{527 models} & \textbf{3,079} & \textbf{9,641.2}  & \textbf{203,120} & \textbf{207 tok.\ $\cdot$ 83 PT $\cdot$ 32 CPT $\cdot$ 412 SFT} \\
\bottomrule
\end{tabular}
\end{adjustbox}
\end{table}

% Larger figure: suited to the appendix.

\subsection{Energy, Carbon, and Water Footprint}

Our SLURM cluster runs in Google Cloud Platform region \texttt{us-central1-b} (Council Bluffs, Iowa, USA; MISO electricity grid).
To avoid double-counting host server power, we separate GPU-node runtime (9,641~H100 GPU-hours) from CPU-only job runtime (7,233~vCPU-hours) and model total facility electricity as
\begin{equation}
E_{\text{facility}} = \mathrm{PUE} \times \Big( T_{\text{GPU}} \cdot (P_{\text{GPU}} + P_{\text{host}}) + T_{\text{CPU-only}} \cdot P_{\text{vCPU}} \Big),
\label{eq:energy}
\end{equation}
with average H100 SXM5 draw $P_{\text{GPU}} = 550\,\text{W}$ ($\approx 79\%$ of the 700\,W TDP; sensitivity range 450--700\,W), host overhead $P_{\text{host}} = 300\,\text{W}$ per H100 slice (26~vCPUs, 235\,GB DDR5, NVLink/NIC/NVMe), $P_{\text{vCPU}} = 10\,\text{W}$ for CPU-only jobs, and Google Cloud's fleet-wide Power Usage Effectiveness $\mathrm{PUE} = 1.09$.
This yields 5,303\,kWh for H100 GPUs, 2,892\,kWh for GPU-node host overhead, and 72\,kWh ($<1\%$) for CPU-only jobs, totaling \textbf{8,267\,kWh} of IT equipment energy and \textbf{9,011\,kWh $\approx$ 9.0\,MWh} of facility electricity (sensitivity range 7.4--11.1\,MWh; GPU-only with PUE: 5.8\,MWh).

Following GHG Protocol recommendations~\citep{ghgprotocol2015scope2} and the operational water framework of \citet{li2025thirsty}, Table~\ref{tab:carbon-summary} reports operational carbon and water footprints alongside single-model reproduction costs:
\begin{itemize}[leftmargin=*,itemsep=2pt,topsep=2pt,label=\textbullet]
  \item \textbf{Location-based Scope~2 carbon (primary):} Using GCP's published physical grid intensity for \texttt{us-central1} ($\approx 420$--$455\,\text{gCO}_2\text{e/kWh}$; central estimate $435\,\text{gCO}_2\text{e/kWh}$), the full program emitted \textbf{3.92\,tCO$_2$e} (range 3.1--5.0\,tCO$_2$e; GPU-only estimate: 2.5\,tCO$_2$e).
  \item \textbf{GCP 24/7 Carbon-Free Energy (CFE) adjusted:} Because \texttt{us-central1} operates at $\approx 89$--$92\%$ hourly CFE through local wind power purchase agreements, accounting for unmatched fossil hours yields \textbf{$\approx$0.35--0.45\,tCO$_2$e} ($\approx 0.4$\,tCO$_2$e). Under Google's 100\% annual market-based renewable matching, net operational Scope~2 is 0\,tCO$_2$e; we report the location-based figure as the conservative primary metric.
  \item \textbf{Embodied hardware carbon (Scope~3):} Amortizing an 8$\times$H100 server's manufacturing footprint (10--15\,tCO$_2$e over a 4-year lifetime, $\approx 35$--$55\,\text{gCO}_2\text{e}$/GPU-hour) adds \textbf{$\approx$0.35--0.55\,tCO$_2$e}, bringing the full lifecycle footprint of the entire research program to \textbf{$\approx$4.4\,tCO$_2$e}.
  \item \textbf{Operational water footprint (Scope~1 + Scope~2):} Google's 2026 Environmental Report \citep{google2026env} implies a fleet-wide data-center water consumption ratio of $0.94\,\text{L/kWh}$ of facility electricity ($1.21\,\text{L/kWh}$ withdrawn, equivalent to an IT-load WUE of $\approx 1.02\,\text{L/kWh}$), yielding \textbf{$\approx$8.5\,m$^3$ (8,500\,L)} of on-site evaporative cooling water consumed (\textbf{10.9\,m$^3$} withdrawn) across the full program. Including off-site electricity-generation water at Iowa's location-based Electricity Water Intensity Factor ($\mathrm{EWIF} = 3.104\,\text{L/kWh}$; \citet{li2025thirsty}) adds \textbf{$\approx$28.0\,m$^3$}, for a total operational footprint of \textbf{36.4\,m$^3$ (36,400\,L)} location-based---or \textbf{11.3\,m$^3$} when discounting the $\approx 90\%$ wind-backed CFE hours. Because the sprint ran in cool Iowa autumn/early winter (Oct--Dec), actual on-site evaporation is likely below the annual average.
\end{itemize}

\begin{table}[t]
\centering
\caption{Energy, carbon, and operational water footprint on GCP \texttt{us-central1} (PUE 1.09, grid intensity $435\,\text{gCO}_2\text{e/kWh}$, $\approx 90\%$ hourly CFE, on-site water $0.94\,\text{L/kWh}$ consumed, Iowa off-site $\mathrm{EWIF}=3.104\,\text{L/kWh}$), comparing the full research program against reproducing a single final model from scratch (MLM + CPT + SFT).}
\label{tab:carbon-summary}
\small
\setlength{\tabcolsep}{4.5pt}
\begin{adjustbox}{max width=\textwidth}
\begin{tabular}{l r r rr rr}
\toprule
Scope & GPU-hrs & Energy & Loc.\ CO$_2$e & CFE CO$_2$e & On-Site H$_2$O & Total H$_2$O (Loc.) \\
\midrule
Full program                & 9,641 & 9.01\,MWh & 3.92\,t & 0.39\,t & 8.5\,m$^3$ & 36.4\,m$^3$ \\
\quad\textit{incl. hardware (scope 3)} & 9,641 & 9.01\,MWh & $\approx$4.37\,t & $\approx$0.84\,t & --- & --- \\
\midrule
1$\times$ \racinelate    & $\approx$660 & 0.62\,MWh & 0.27\,t & 0.03\,t & 0.58\,m$^3$ & 2.5\,m$^3$ \\
1$\times$ \racinelatexs  & $\approx$320 & 0.30\,MWh & 0.13\,t & 0.01\,t & 0.28\,m$^3$ & 1.2\,m$^3$ \\
\bottomrule
\end{tabular}
\end{adjustbox}
\end{table}

Reproducing a single final \racinelate model end-to-end from scratch (MLM pretraining, 8K CPT, and 8K SFT; $\approx 660$~H100 GPU-hours) requires only \textbf{0.62\,MWh}, \textbf{0.27\,tCO$_2$e}, and \textbf{0.58\,m$^3$} of on-site cooling water (\textbf{2.5\,m$^3$} including off-site power generation), while \racinelatexs ($\approx 320$~GPU-hours) requires \textbf{0.30\,MWh}, \textbf{0.13\,tCO$_2$e}, and \textbf{0.28\,m$^3$} on-site (\textbf{1.2\,m$^3$} total)---a one-time training cost rapidly amortized by the $\approx 40\%$ per-document inference FLOPs reduction of N5 tokenization.

\end{document}